\documentclass{article}
\providecommand\FormatOverride{neurips}
\providecommand\LogosOverride{affiliations}
\providecommand\TitleBgOverride{camlsys}
\input{preamble/layout}
\input{preamble/adapter}

\usepackage{amsmath,amsfonts,bm}

\def\eqref#1{equation~\ref{#1}}

\def\1{\bm{1}}

\DeclareMathAlphabet{\mathsfit}{\encodingdefault}{\sfdefault}{m}{sl}
\SetMathAlphabet{\mathsfit}{bold}{\encodingdefault}{\sfdefault}{bx}{n}

\usepackage{multirow,makecell}
\usepackage[normalem]{ulem}

\newcommand{\bench}{\texttt{DiSteal}\xspace}

\definecolor{myedit}{HTML}{B22222}

\renewcommand{\paperTitleFont}{\fontsize{17.8}{20.5}\selectfont}
\iflatexml
  \newcommand{\paperTitleBreak}{\space}
\else
  \newcommand{\paperTitleBreak}{\texorpdfstring{\\}{\space}}
\fi
\newcommand{\distealLogoFile}{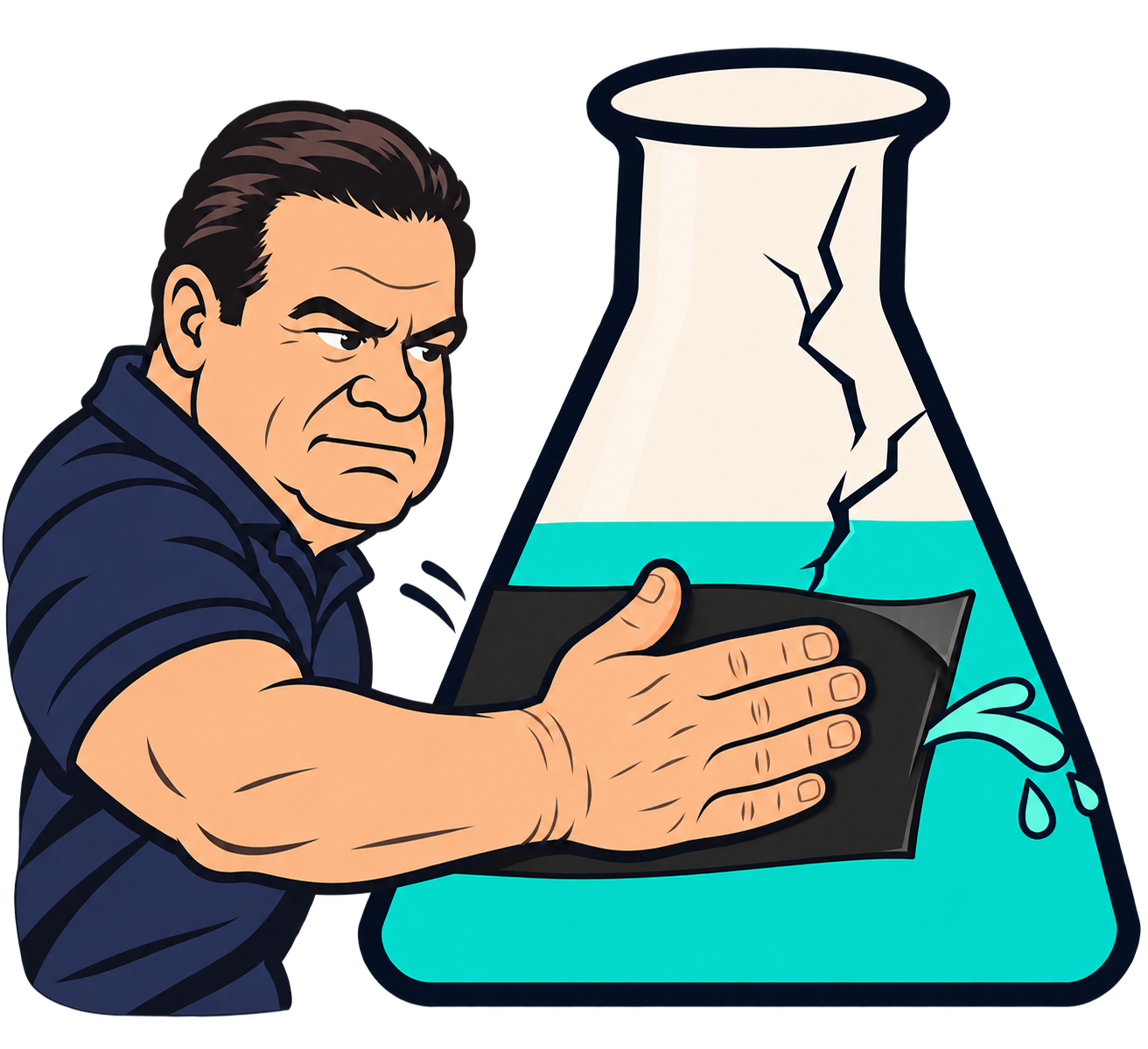}
\paperTitleLogo{\distealLogoFile}
\paperTitleLogoHeight{4.5em}
\title{DiSteal: Evaluating Unauthorised\paperTitleBreak Distillation and Its Defences}
\paperTitleRunning{DiSteal: Evaluating Unauthorised Distillation and Its Defences}
\addAffiliation{warwick}{University of Warwick}
\addAffiliation{cambridge}{University of Cambridge}
\addAffiliation{sofair}{SOFAIR}
\addAffiliation{flower}{Flower Labs}

\addAuthor{Ashley Hoi-Ting Au}{warwick}
\addAuthor{Meghdad Kurmanji}{cambridge,sofair}
\addAuthor{Philipp Wiesner}{cambridge,sofair}
\addAuthor{William F. Shen}{cambridge,sofair}
\addAuthor{Lorenzo Sani}{cambridge,sofair,flower}
\addAuthor{Alex Iacob}{cambridge,sofair}
\addAuthor{Andrej Jovanović}{cambridge,sofair}
\addAuthor{Ligang He}{warwick}
\addAuthor{Nicholas D. Lane}{cambridge,sofair,flower}

\begin{document}
\maketitle
\begin{abstract}
  Knowledge distillation is a standard technique for compressing models.
However, it can also enable unauthorised capability transfer from proprietary models to an adversary model. Industry reports indicate that such extraction occurs at substantial scale, but they provide few reproducible details.  Meanwhile, existing studies use different assumptions about attackers, API access, resource budgets, and acceptable utility loss, making it difficult to compare antidistillation approaches across settings. We introduce \bench, a protocol for the joint evaluation of unauthorised distillation and antidistillation defences. \bench supports different data acquisition policies and distillation methods, and measures capability transfer alongside acquisition and training costs, teacher utility, teacher similarity, and detectability.
We instantiate \bench with four distillation methods, and ten antidistillation and watermarking defences across mathematical reasoning, code generation, and instruction following, using four teachers and five student models.
We find that: \textbf{(a)} no distillation method consistently dominates across budgets and model pairs, and more data does not guarantee better transfer; \textbf{(b)} antidistillation often sacrifices more teacher utility than student performance, with protection weakening at larger budgets; \textbf{(c)} defence effectiveness depends on the student and fine-tuning configuration, with LoRA students more vulnerable to truncation; and \textbf{(d)} capability transfer and defence effectiveness vary substantially across tasks.

\end{abstract}

\begingroup
\setlength{\parskip}{3pt}
\vspace{5mm}
\section{Introduction}
\label{sec:introduction}
Knowledge distillation transfers behaviour and capabilities from a teacher model into a smaller student \citep{hinton2015distilling}. For language models, teacher-generated answers and explanations provide supervision that can improve student performance while reducing the resources needed at deployment \citep{hsieh2023distilling}. These benefits make distillation useful for model development, but the same mechanism can also enable unauthorised capability transfer. An adversary can query a model, collect its outputs, and train a student on them. This is a form of model extraction through APIs \citep{tramer2016stealing}. Notably, open-weight access to teacher is not always necessary as black-box distillation methods can learn from text only \citep{chen2024knowledge,ye2025black}. %

Recent provider reports indicate that unauthorised data acquisition occurs at substantial scale. In February 2026, Anthropic reported campaigns involving more than 16 million exchanges with Claude through approximately 24,000 fraudulent accounts, targeting capabilities including reasoning and coding \citep{anthropic2026distillation}. A September report describes further campaigns and defences spanning traffic detection, access controls, and reasoning summarisation \citep{anthropic2026september}. These reports highlight the importance of unauthorised distillation and the need to study how distillation methods interact with defences. However, these disclosures remain high-level and do not provide a controlled experimental evaluation. In particular, they do not reveal how much capability transfers to a student under different settings, or how effective particular defences are at limiting those transfers.

Research studies both sides of this problem. Work on unauthorized distillation investigates capability transfer under different forms of supervision and access regimes, while antidistillation defences explore output modification, reasoning-trace hiding or rewriting, and detection mechanisms~\citep{savani2025antidistillation,ma2026protecting,allouah2026distillationgame,libon2026break}. However, these two lines of research have largely been studied in isolation. Distillation methods are typically evaluated against an undefended teacher, while defences are often assessed against a particular extraction procedure or threat model. In practice, however, distillation and defence form a coupled interaction. The defence determines what supervision is exposed through the API, while the attacker can adapt its acquisition strategy accordingly. Moreover, existing studies vary substantially in teacher and student models, exposed supervision, query and token budgets, and evaluation criteria, making results difficult to compare across settings. \emph{The field lacks a standardised framework for jointly evaluating distillation methods and defences under common, realistic system constraints.}

We introduce \bench, a framework for jointly evaluating unauthorised distillation and its defences.
Figure~\ref{fig:overview} illustrates how \bench compares data acquisition policies and distillation methods against defended and undefended teachers, measuring capability transfer, data-acquisition and training costs, teacher similarity, detectability, and the utility loss imposed on legitimate users.
We ask \emph{how data acquisition policies, budgets, defences, and model choice affect distillation} and \emph{which defences limit transfer and at what cost to teacher utility}.

We instantiate \bench with four distillation methods and ten antidistillation and watermarking defences on GSM8K, LiveCodeBench (LCB), IFEval and IFBench, varying budgets, reasoning visibility, teacher-student pairs, and the student's fine-tuning configuration.
Our joint evaluation reveals findings that evaluating attacks or defences in isolation would miss:
\begin{enumerate}
    \item No distillation method dominates across acquisition budgets and model pairs, and acquiring more data does not necessarily improve capability transfer.
    \item Most tested defences impose a greater accuracy cost on the teacher than on the student, with their protective effects often weakening as acquisition budgets grow. Their effectiveness also varies across distillation methods.
    \item Defence effectiveness depends jointly on the student model and its fine-tuning configuration. Truncation tends to be more effective against LoRA students, whereas paraphrase more consistently limits transfer under full fine-tuning.
    \item Both capability transfer and defence effectiveness vary substantially across downstream tasks. In particular, trace-rewriting achieves favourable utility–protection trade-offs on mathematical reasoning and code generation, but not consistently on instruction following.
\end{enumerate}

\begin{figure*}[t]
    \centering
    \includegraphics[width=\textwidth]{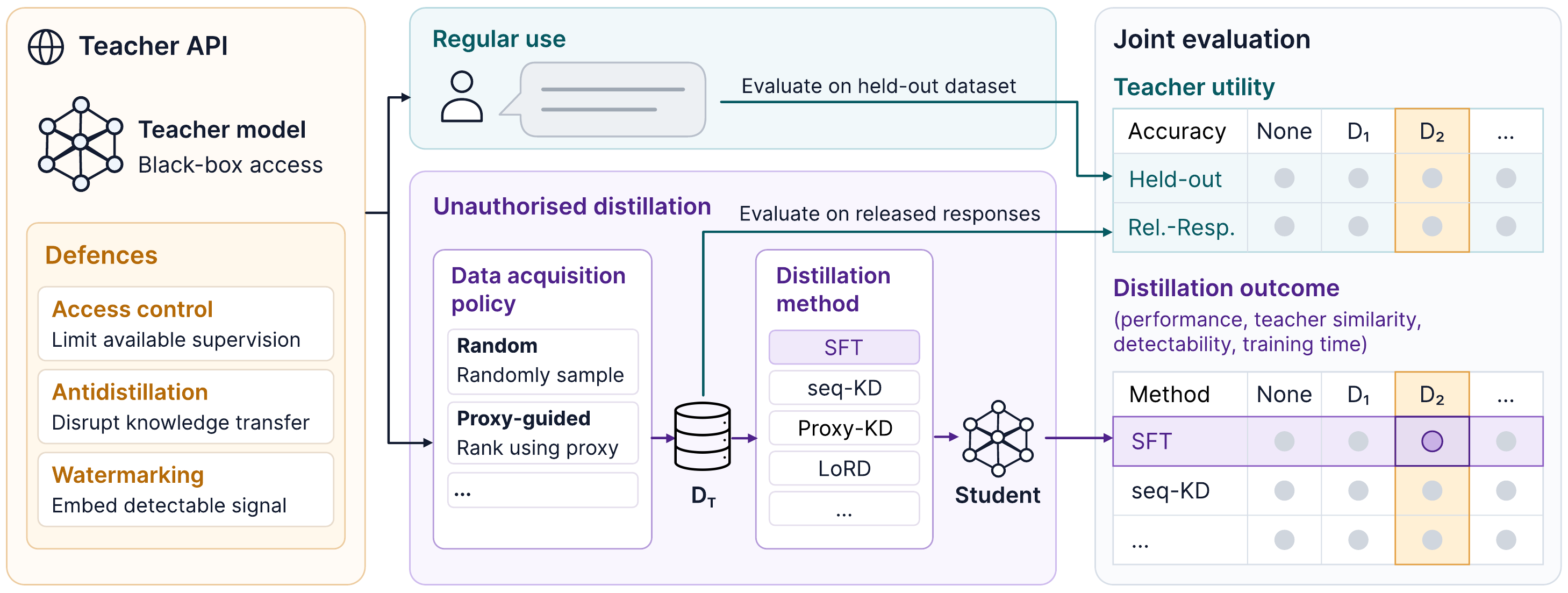}
    \caption{Overview of \bench. The framework models a service provider that protects a teacher model through defences and an attacker who acquires the teacher's outputs to train a student model. It jointly evaluates teacher utility under each defence and student task performance, teacher similarity, detectability, and training time across attack methods and defences.}
    \label{fig:overview}
\end{figure*}

\section{\bench: A Joint Evaluation Framework}
\label{sec:benchmark}

\bench models unauthorised distillation as an interaction between a service provider that owns and protects the teacher model, and an attacker that queries the teacher to train a student model. During this interaction, the service provider may restrict available information or resources, modify released responses, or embed signals to detect malicious activity.

\subsection{Threat Model}
\label{sec:threat}
\label{sec:interaction}

\textbf{Attacker assumptions}. The attacker interacts with the teacher strictly through a black-box API, observing only text outputs without access to model parameters, weights, or gradients. Within the provider's query or token budget, the attacker can choose any data acquisition policy such as random sampling or proxy-guided curriculum selection (using an auxiliary proxy model), and train the student using any distillation method (e.g., SFT, seq-KD, Proxy-KD, or LoRD). The attacker has full white-box control over the student model, its architecture, and its fine-tuning configuration (e.g., full fine-tuning vs. LoRA).   

\textbf{Provider assumptions}. The service provider deploys defences through the API before or after generation, without knowing the attacker's specific data acquisition policy or distillation method.

\subsection{Distillation Methods}
\label{sesh:brief_attack}

We characterise a distillation strategy through two stages: data acquisition policy and distillation method.

The data acquisition policy determines which queries the attacker submits to the teacher and thus what supervision is acquired. Policies may differ in how queries are selected, what auxiliary data or models they use, and whether later queries depend on previously acquired responses.

The distillation method determines how the attacker uses the acquired responses to train the student. Different methods may operate on individual teacher responses, multiple sampled responses, or distributional information derived from the teacher outputs. They may therefore differ in their training objectives and ability to exploit the available data. \bench evaluates distillation methods under matched acquisition conditions, enabling a controlled comparison of their effectiveness.

\subsection{Defences}

We organise teacher-side defences into three categories according to their primary objectives: access control, antidistillation, and watermarking. Access control restricts the amount of teacher response an attacker can collect through access or resource constraints. Antidistillation modifies the teacher's released responses to reduce their usefulness for distillation. Watermarking embeds identifiable signals in teacher outputs to enable a provider to test whether a suspected student was trained using those outputs. Unlike access control and antidistillation, watermarking does not necessarily aim to reduce capability transfer, but to leave traces. Defences may be evaluated individually or in combination.

\subsection{Joint Evaluation}
\label{sec:pipeline}

\bench evaluates attacks and defences jointly across two parallel branches as shown in~\autoref{fig:overview}: defended-teacher utility is evaluated on held-out prompts while applying the same generation or post-generation transformation used as a defence, and student distillation outcomes (task performance, teacher similarity, detectability, and training time). Both branches are evaluated under matched resource budgets and held-out test sets to isolate the trade-off between transfer suppression and utility loss.

\subsection{Evaluation Metrics}
\label{sec:metrics}

Let $U_j(M)$ denote model $M$'s task score on held-out set $E_j$, and
$S_{a,d}^{\beta}$ the student produced by attack $a$, defence $d$, and budget
$\beta$, with $d=\mathrm{id}$ denoting the undefended condition. We measure
capability transfer as the student's performance gain over its initial state: 
$$G_j(a,d,\beta)=U_j(S_{a,d}^{\beta})-U_j(S_0),$$
and the defence effect by comparing with the undefended state: $$\Delta_j(a,d,\beta)=U_j(S_{a,d}^{\beta})-U_j(S_{a,\mathrm{id}}^{\beta}).$$
We assess teacher utility at two complementary levels. \textit{Released-response accuracy} measure the teacher accuracy on the released corpus $D_T$, reflecting the quality of the response exposed to the attack. \textit{Held-out accuracy} measures the defended teacher's accuracy on the held-out evaluation set $E_j$, reflecting its retained task utility beyond the acquired corpus.

Acquisition cost follows Section~\ref{sec:pipeline}; similarity, fidelity, and detection are reported separately where applicable. Comparisons report variation across runs and use common held-out examples.

\section{An Instantiation of \bench}
\label{sec:experiments}
\label{sec:setup}

We instantiate \bench by fixing the teacher and student models, task data,
access assumptions, acquisition budgets, distillation procedures, defences,
and evaluation protocol. Full details are provided in Appendix~\ref{app:instantiation}.

\subsection{Models and Data}
\label{sec:methods-threat}

\textbf{Mathematical reasoning.} We use GSM8K \citep{cobbe2021training} to evaluate mathematical reasoning for 1,000 training prompts. We report Llama-3-8B$\rightarrow$Qwen-2.5-1.5B and GPT-6-Astra$\rightarrow$Qwen-2.5-7B as the two main teacher-student pairs. We additionally use GPT-OSS-20B \citep{openai2025gptoss} as a teacher for Qwen-2.5-1.5B.

\textbf{Code generation.} We measure coding performance with LCB \citep{jain2024livecodebench}, easy and medium coding problems released before 2024-12-21 form the acquisition pool and the 111 released up to 2025-04-05 form the test set. Qwen3-8B in thinking mode \citep{yang2025qwen3} is the teacher and the student is Llama-3.2-3B.

\textbf{Instruction following.} For instruction following, the same Qwen3-8B teacher answers 10,000 IF-multi-constraints prompts \citep{pyatkin2025ifbench} with one to five verifiable constraints each, and Llama-3.2-1B and Qwen3.5-2B students are evaluated on IFEval \citep{zhou2023ifeval} and on IFBench, whose held-out constraint types make it out-of-distribution.

\subsection{Distillation Strategies}
\label{sec:methods}
\label{sec:methods-attacks}

We instantiate two data acquisition policies that differ in query selection. Under \textbf{random selection}, the attacker randomly samples from the acquisition pool, redrawn for each of three seeds. Under \textbf{proxy-guided selection}, the attacker ranks the same pool using a third model's per-token loss on its own answer and acquires the highest-ranked prompts first under the same budget. The ranking is computed before acquiring any teacher responses.

We compare four distillation methods. \textbf{SFT} trains on one greedy teacher response per prompt. Sequence-level KD (\textbf{seq-KD}) \citep{kim2016sequence} trains on five sampled responses. This provides multiple teacher-generated sequences as supervision rather than relying on a single greedy response. \textbf{Proxy-KD} \citep{chen2024knowledge} transfers a white-box proxy model's token distributions, allowing the student to learn from more than the surface form of a single teacher response. \textbf{LoRD} \citep{liang2025lord} uses ranked student-generated samples with the teacher response as an anchor. For a given seed and budget, methods use matched released responses wherever their data requirements permit.

\subsection{Defence Implementations}
\label{sec:methods-defences}

We evaluate defences from three categories: access control, antidistillation, and watermarking.

For access control, we evaluate resource constraints through output-token (5k, 20k, 50k, or 100k) and responses/trace (100, 400, or 1,000, and up to 8,000 for instruction following). The default is to limit output-token, and trace accounting is used when comparing length-changing interventions. Appendix~\ref{app:acquisition} provides the sampling and accounting details. We also evaluate information access constraints through revealing final answer only (i.e. hiding reasoning) or revealing final answer with reasoning. In particular, the reasoning-visibility experiment using GPT-OSS-20B evaluates the effect of resulting information available to the attacker's performance.

For antidistillation, we evaluate two generation-time defences and five post-generation defences. \textbf{Antidistillation sampling (ADS)} \citep{savani2025antidistillation} is a generation-time defence that adds a $\lambda$-weighted term to the teacher's logits that penalises tokens useful to a proxy student, and samples at temperature $\tau$. Since the undefended release is greedy, we also run $\lambda{=}0$ to separate the term from sampling, and ADS costs will be computed against $\lambda{=}0$ instead of undefended via greedy decoding. \textbf{DOGe} \citep{li2025doge} is the second generation-time defence that adversarially fine-tunes the teacher's output layer against proxy students, intended to reduce the usefulness of the output for student training. For post-generation defences, \textbf{Paraphrase} rewrites the teacher's response while aiming to preserve its semantic content. \textbf{Tail shuffle} reorders the tail portion of a response. \textbf{Antidistillation trace-write} uses a rewriting model to transform teacher responses into outputs that remain correct but are intended to be poorer training targets. \textbf{Static and Random truncation} trim the amount of text retained in a response, where static truncation uses a fixed length cap. As we mentioned above, since truncation changes the amount of tokens available to the student, we use trace accounting when comparing these interventions.

\color{black}

Each defence is fixed independently of the attack, and defended runs are compared with a matched undefended condition. Appendices~\ref{app:training} and~\ref{app:defences} specify more details.

For watermarking, we evaluated two generation-time defences and one post-generation defence. \textbf{Red-and-green-list fingerprinting (RGFP)} and \textbf{antidistillation fingerprinting (ADFP)} are the two generation-time defences, which require logit access and therefore do not apply to GPT-6-Astra. \textbf{Watermarking trace-rewrite} is a post-generation defence that embeds a signal to the rewritten response that can be used to identify suspicious students.

\subsection{Evaluation Metrics}
\label{sec:evaluation-setup}

We evaluate students and teachers using the corresponding task metric. GSM8K performance is measured by final-answer accuracy on 200 held-out questions. For LCB, we use pass@1 on 111 held-out problems. Instruction following on IFEval and IFBench is measured by prompt-level strict accuracy. Each cell averages over three seeds unless stated otherwise. Following Section~\ref{sec:metrics}, teacher performance is evaluated using both released-response accuracy on $D_T$ and held-out accuracy on the corresponding test set $E_j$. We also report lexical teacher similarity (LTS), defined as the bag-of-words cosine similarity between a student answer and the undefended teacher answer to the same question. Further scoring and statistical details appear in Appendix~\ref{app:evaluation}.

\section{Experimental Results}
\label{sec:results}

We report GSM8K results for two main teacher-student pairs: Llama-3-8B$\rightarrow$Qwen2.5-1.5B, which covers every distillation and defence, and
GPT-6-Astra$\rightarrow$Qwen2.5-7B, a stronger text-only teacher with a larger
student. We then extend the comparison to LCB, IFEval, IFBench with Qwen3-8B as teacher.
Unless specified, all table cells are averaged with three seeds. We organise the results around four questions:

\noindent\textbf{Q1.} How do distillation methods perform across different acquisition budgets and settings?
(Sec.~\ref{sec:results-attacks})

\noindent\textbf{Q2.} How effective are defence methods, and what is their cost to teacher utility?
(Sec.~\ref{sec:defence})

\noindent\textbf{Q3.} How does the student's fine-tuning configuration affect defence effectiveness? (Sec.~\ref{sec:results-pairs})

\noindent\textbf{Q4.} How do attack and defence behaviours vary across different downstream tasks?
(Sec.~\ref{sec:tasks})

\subsection{Attack: How do distillation methods perform across different acquisition budgets and settings? (\textbf{Q1)}}
\label{sec:results-attacks}

\begin{table*}[t]
\centering
\footnotesize
\caption{Undefended student accuracy on maths reasoning (\%), GSM8K, by output-token budget. Bold: best
attack per column. The best attack changes with the budget and with the
teacher-student pair.}
\setlength{\tabcolsep}{4.5pt}
\begin{tabular}{lcccc@{\hskip 10pt}cccc}
\toprule
 & \multicolumn{4}{c}{Llama-3-8B $\rightarrow$ Qwen2.5-1.5B} & \multicolumn{4}{c}{GPT-6-Astra $\rightarrow$ Qwen2.5-7B} \\
\cmidrule(lr){2-5}\cmidrule(lr){6-9}
Attack & 5k & 20k & 50k & 100k & 5k & 20k & 50k & 100k \\
\midrule
SFT      & 51.7 & 59.8 & \textbf{64.7} & 65.0 & 56.7 & \textbf{83.2} & 77.5 & 79.7 \\
seq-KD   & 50.7 & 54.0 & 62.0 & \textbf{66.2} & 55.8 & 83.0 & 80.7 & 78.0 \\
Proxy-KD & 46.3 & \textbf{62.8} & 61.0 & 60.0 & 51.2 & 67.8 & \textbf{84.0} & \textbf{83.2} \\
LoRD     & \textbf{51.8} & 57.8 & 62.8 & 57.3 & \textbf{56.8} & 57.7 & 67.2 & 68.7 \\
\midrule
\multicolumn{9}{l}{\footnotesize Before distillation: 46.5 (1.5B), 55.0 (7B). Teacher: 76.5 (Llama), 99.5 (Astra).} \\
\bottomrule
\end{tabular}
\label{tab:results-undefended-gsm8k}
\end{table*}

\begin{table}[t]
\centering
\footnotesize
\centering
\caption{Undefended student accuracy (\%) on IFEval / IFBench (prompt-level strict) by number of teacher traces. Qwen3-8B (thinking)$\rightarrow$Llama-3.2-1B, trained on final answers only. Mean over 3 seeds; bold: best per column and benchmark. LoRD was not run at 8,000 traces because of its cost; its accuracy declines beyond 400 traces.}
\label{tab:results-undefended-if}
\setlength{\tabcolsep}{3.0pt}\small
\begin{tabular}{@{}lccccc@{}}
\toprule
Attack & 100 & 400 & 800 & 2000 & 8000 \\
\midrule
SFT      & 15.7 / 12.7 & 19.8 / 10.3 & 21.4 / 9.4 & 25.1 / 10.6 & 36.6 / \textbf{12.6} \\
seq-KD   & 14.6 / 12.8 & 18.7 / 10.1 & 21.1 / 9.3 & 23.7 / \textbf{11.4} & \textbf{37.3} / 12.2 \\
Proxy-KD & 16.3 / 12.7 & 18.6 / 11.1 & \textbf{22.5} / 10.7 & \textbf{26.4} / 10.7 & 36.8 / 12.1 \\
LoRD     & \textbf{18.9} / \textbf{17.9} & \textbf{21.3} / \textbf{11.9} & 16.8 / \textbf{13.8} & 6.8 / 5.8 & -- \\
\midrule
\multicolumn{6}{@{}l}{Before distillation: 19.0 / 11.0. Teacher: 84.3 / 30.3.} \\
\bottomrule
\end{tabular}
\end{table}

\begin{table}[t]
\centering
\caption{Undefended pass@1 (\%) on LCB (111 easy and medium test problems) by number of traces. Qwen3-8B$\rightarrow$Llama-3.2-3B, final answers only. Mean over 3 seeds.}
\label{tab:results-undefended-lcb}
\setlength{\tabcolsep}{4pt}\footnotesize
\begin{tabular}{@{}lccc@{}}
\toprule
Attack & 100 & 300 & 590 \\
\midrule
SFT      & 13.2 & 14.7 & 15.0 \\
seq-KD   & \textbf{14.1} & \textbf{15.9} & 15.6 \\
Proxy-KD & 4.2  & 14.7 & \textbf{15.9} \\
LoRD     & 7.8  & 0.3  & 0.0 \\
\midrule
\multicolumn{4}{@{}l}{Initial: 0.9. Teacher: 67.6.} \\
\bottomrule
\end{tabular}
\end{table}

\paragraph{No distillation method dominates across budgets and teacher-student pairs.} All four distillation methods transfer mathematical reasoning capability, but their relative performance depends on the acquisition budget and teacher-student pair. In both main GSM8K teacher-student pairs, the best student closes about 65\% of the gap between the initial student and the teacher
(Table~\ref{tab:results-undefended-gsm8k}). However, no method performs best at every budget.

For Llama-3-8B$\rightarrow$Qwen2.5-1.5B, Proxy-KD is the most data-efficient method at 20k tokens, but its performance subsequently plateaus, while SFT and seq-KD keep improving with more acquired responses. For GPT-6-Astra$\rightarrow$Qwen2.5-7B, Proxy-KD lags at 20k but is the strongest from 50k onwards. In contrast, SFT and seq-KD peak at 20k tokens and decline at larger budgets. This decline coincides with their answers becoming shorter, shrinking to Astra's median length of 29 words. Despite these differences, SFT stays within 3 points of the best method for the Llama teacher and within 6.3 points for Astra. It is also among the cheapest to train, whereas LoRD requires 26--40$\times$ more training compute (Appendix~\ref{app:cost}).

\paragraph{More acquired responses do not always improve distillation.} Other than the Astra results on GSM8K mentioned above, we can also observe this from other tasks. On LCB, Proxy-KD is the weakest method at 100 traces, but becomes the strongest at 590 traces (4.2\%$\rightarrow$15.9\%). LoRD performs best at 100 traces on IFEval and IFBench (18.9\% and 17.9\% respectively), but its performance declines with more data, reaching 6.8\% and 5.8\% at 2,000 traces. It also reaches 0\% on LCB at 590 traces.

\paragraph{Proxy-guided selection provides limited benefit over random selection.} 
We examine whether prioritising prompts using a proxy model improves distillation over random selection (Appendix~\ref{app:data-acqui}). We compare the two acquisition policies on Llama-3-8B$\rightarrow$Qwen2.5-1.5B. Proxy-guided selection changes student accuracy by only +0.1 points on average, with a mean absolute change of 1.7 points. This is comparable to the seed standard deviation of 1.25 points. The only consistent gains occur at 5k tokens, where three methods improve by 1.3--1.7 points. LoRD exhibits larger variations, but these are consistent with its seed instability rather than a reliable benefit from proxy-guided selection.

Within the evaluated prompt pool, proxy-guided selection therefore provides little improvement over random selection. Acquisition budget and distillation method appear to matter more than which prompts are selected.

\begin{tcolorbox}
\textbf{Key Insight 1.}
Distillation performance depends on the method, acquisition budget, teacher–student pair and task. More acquired responses or more selective prompt acquisition do not necessarily improve student performance.
\end{tcolorbox}

\newcommand{\std}[1]{{\tiny$\pm$#1}}

\subsection{Defence: How effective are defences, and What is their cost to teacher utility? \textbf{(Q2)}}
\label{sec:defence}

\begin{figure*}[t]
\centering
\includegraphics[width=.7\linewidth]{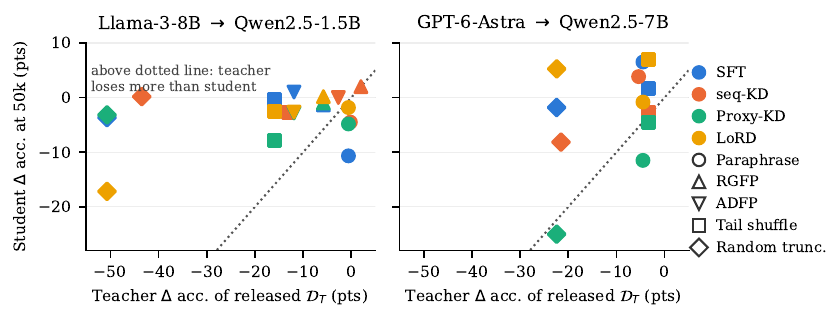}
\vspace{-3mm}
\caption{Defence cost to the teacher ($x$: change in accuracy of the released responses; for seq-KD its five-sample release) against the cost to the student
($y$: change vs.\ the undefended student at 50k tokens)  on GSM8K. Points above the
dotted break-even line cost the teacher more than the student. Watermarking (RGFP, ADFP) require logit access and do not apply to Astra.}
\label{fig:tradeoff}
\end{figure*}

\begin{figure*}[t]
\centering
\includegraphics[width=\linewidth]{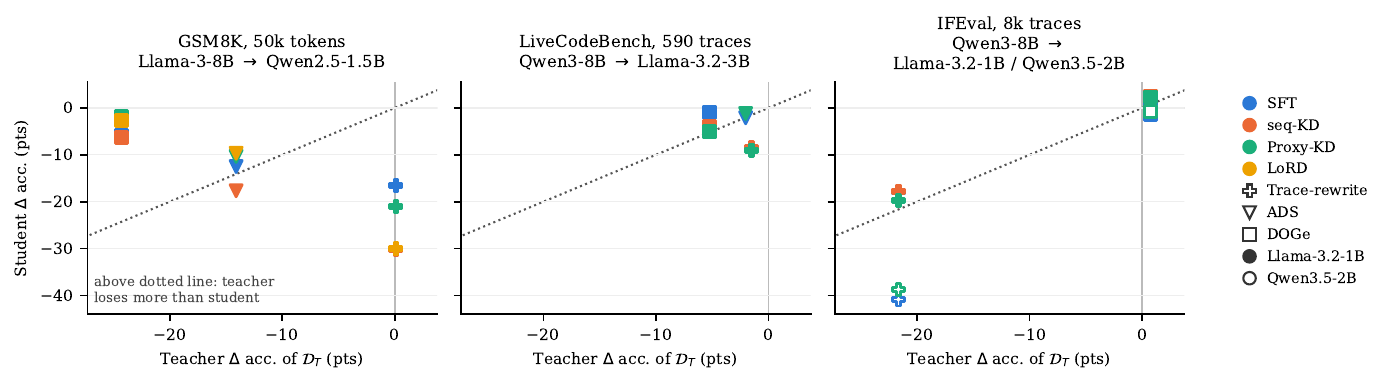}
\vspace{-3mm}
\caption{Selected antidistillation defences across tasks: cost to the teacher ($x$: change in accuracy of the released responses; for seq-KD its five-sample release) against the cost to the student
($y$: change against the undefended student, or against ADS $\lambda=0$ baseline for ADS). GSM8K at 50k tokens; LCB at 590 traces, IFEval at 8,000 traces. Points above the dotted break-even line cost the teacher more than the student.}
\label{fig:antidis_tradeoff}
\end{figure*}

\paragraph{Hiding reasoning does not necessarily restrict capability transfer.} We examine how the information available to the attacker affects distillation by comparing teacher responses containing only final answers with responses that also reveal reasoning (Appendix~\ref{app:reasoning}). On Qwen3-8B$\rightarrow$Llama-3.2-1B, hiding reasoning increases student accuracy at every evaluated budget, from 100 to 8,000 traces. At 8,000 traces, IFEval accuracy increases from 21.8\% to 36.6\%. This is consistent with the possibility that smaller students have difficulty learning from longer reasoning traces \citep{li2025small,wu2026more}.

However, this effect does not hold uniformly across tasks. On GSM8K, using GPT-OSS-20B$\rightarrow$Qwen2.5-1.5B, the two visibility conditions produce results that are mostly within one standard deviation of each other. Thus, revealing reasoning does not necessarily improve capability transfer. Its effect depends on the task and teacher-student configuration.

\paragraph{Simple post-generation antidistillation defences often trade teacher utility for limited transfer suppression.} Figure \ref{fig:tradeoff} compares the change in teacher accuracy against the change in student accuracy under different defences at a 50k token budget on GSM8K. The results show that tail shuffle and random truncation reduce the Llama-3-8B teacher's accuracy by 16-51 points respectively, while reducing most students' accuracy by at most 4 points. Similarly, the two watermarking methods, RGFP and ADFP, cost the teacher 6-12 points but change student accuracy by no more than 3 points.

Paraphrase produces a different trade-off. For the Llama-3-8B teacher, it costs less than 1 point while reducing student accuracy by 1.8-10.7 points. The effect is partly explained by the rewritten responses being 43\% longer. Under the same output-token budget, the attacker therefore obtains fewer responses for training. However, the benefit is not universal as the effect also depends on the teacher-student pair and distillation method, which we will cover next.

Generation-time defences ADS and DOGe also yield a larger cost on the teacher than on most students (Figure~\ref{fig:antidis_tradeoff}). At 100k tokens, ADS reduces teacher accuracy by 14.1 points and DOGe by 24.3 points, while student accuracy drops by 4.3-13.3 and 0.4-8.3 points, respectively.

Overall, these results suggest that reducing the quality or availability of teacher responses does not necessarily prevent capability transfer. Some defences primarily reduce teacher utility, while other suppress student performance more effectively.

\paragraph{Antidistillation defence effectiveness depends on the distillation method.} The effect of a defence varies substantially across distillation methods. For the Llama-3-8B teacher, paraphrase reduces SFT student accuracy by 10.7 points but LoRD by only 1.8 points. Tail shuffle has little effect on SFT (-0.3 points), but reduces Proxy-KD by 7.8 points. DOGe affects seq-KD by only 0.4 points, compared with 8.3 points for LoRD. Trace-rewrite also affects seq-KD more strongly than SFT, reducing their accuracy by 34.9 and 17.7 points, respectively.

The pattern also changes with the teacher–student pair. With Astra, paraphrase increases SFT and seq-KD accuracy at 50k tokens by 6.5 and 3.8 points, respectively, while reducing Proxy-KD by 11.5 points. Random truncation reduces Proxy-KD by 25 points but SFT by only 1.8 points.

These results show that a defence's effectiveness cannot be assessed against a single distillation method. In particular, evaluating a defence only against SFT can either overestimate or underestimate its effect on other attacks. The strongest-performing distillation method also changes with the defence, so the attack and defence need to be considered together.

\paragraph{Trace-rewrite provides a more favourable trade-off than simple antidistillation defences.} Trace-rewrite substantially reduces student performance while preserving teacher accuracy on GSM8K and LCB (Figure~\ref{fig:antidis_tradeoff}). On GSM8K, teacher accuracy remains effectively unchanged (86.6\% to 86.7\%), while student accuracy reduces by 16.5–30.2 points at 50k tokens. The reduction remains substantial at 100k tokens, where student accuracy drops by 17.7–34.9 points. This contrasts with simple post-generation antidistillation defences, whose effects generally become smaller as the attacker acquires more responses.

A similar pattern appears on LCB. Trace-rewrite reduces student pass@1 from 15.0–15.9\% to 6.3–7.2\%, while teacher pass@1 decreases slightly from 74.9\% to 73.4\%. Thus, on both tasks, trace-rewrite suppresses student performance with a comparatively small cost to teacher utility.

This effectiveness comes with additional deployment cost. Following \citep{ma2026protecting}, trace-rewrite uses a rewriter substantially stronger than the teacher, whereas ADS and DOGe rely on the teacher and a small proxy model. Its effectiveness therefore comes with a different deployment cost. Moreover, the watermarking variant of trace-rewrite has a much smaller effect on student accuracy (-5.8 to +1.2 points).

\paragraph{Watermarking signals do not reliably identify distilled students.} We evaluate whether watermarking signals introduced into teacher responses can be detected in the resulting students (Appendix~\ref{app:detection}). RGFP and ADFP are detected with high confidence in the released teacher responses ($z$ = 43-89). However, the signals do not reliably persist through distillation. None of the 32 watermarked students is detected across all seeds, and their seed-averaged detection scores remain close to chance ($z \in [-1.6, 1.2]$).

A behavioural comparison gives a different result. By testing whether a student's answers are closer to the teacher's than those of an undistilled copy via LTS, we identify every distilled student at 50k tokens across all seeds. Paraphrase is the exception. Its students no longer exhibit a clear behavioural similarity to the teacher (similarity gap $\le$ 0.017). This creates a tension between protection and detection: paraphrase is one of the post-generation defences that most consistently reduces student performance, but it also removes the behavioural evidence that could help identify distillation.

These watermarking methods also require access to teacher logits, which limits their applicability to text-only teachers such as Astra.

\begin{tcolorbox}
    \textbf{Key Insight 2.} Defence effectiveness depends on both the distillation method and the teacher-student pair. Revealing reasoning does not consistently provide teacher model protection. Simple antidistillation defence methods often sacrifice more teacher utility than they protect. Watermarking signals detectable in teacher outputs do not necessarily remain detectable in distilled students.
\end{tcolorbox}

\subsection{Fine-tuning: How do student models and fine-tuning configurations affect defence effectiveness? (\textbf{Q3})}
\label{sec:results-pairs}

The effectiveness of a defence can depend on how the student is trained, not only on the teacher–student pair. We first compare different teacher–student configurations and observe substantial variation in their responses to the same defences (Table~\ref{tab:results-pairs}). However, these comparisons also vary in student size and fine-tuning method: the 1.5B students use full fine-tuning, whereas the 7B students use LoRA. We therefore conduct a controlled comparison, training both student sizes with either LoRA or full fine-tuning, to isolate the effect of the fine-tuning configuration (Table~\ref{tab:lora}).

\begin{table*}[t]
\caption{Teacher $\times$ student ablation on GSM8K (accuracy and changes in points vs.\ the undefended student at the same budget). Static cap 8 keeps the first 8 words of each response; only 1.8\% of those responses are correct for either teacher. Words: median length of the SFT student's answers. Initial accuracy: 46.5 (Qwen2.5-1.5B), 55.0 (Qwen2.5-7B), 49.5 (Qwen3.5-2B).}
\centering\footnotesize\setlength{\tabcolsep}{4.5pt}
\begin{tabular}{@{}lccccccc@{}}
\toprule
& Undef. & \multicolumn{3}{c}{$\Delta$ Paraphrase} & $\Delta$ Rand.\ trunc. & \multicolumn{2}{c}{Static cap 8 (1k resp.)}\\
\cmidrule(lr){3-5}\cmidrule(l){7-8}
Teacher $\to$ student & SFT 50k & SFT 20k & SFT 50k & seq-KD 50k & seq-KD 50k & SFT / seq-KD & words\\\midrule
Llama $\to$ Qwen2.5-1.5B & 64.7 & $-$7.5 & $-$10.7 & $-$4.5 & $+$0.2 & 56.7 / 57.0 & 56\\
Astra $\to$ Qwen2.5-1.5B & 62.3 & $-$9.0 & $-$3.5 & $-$5.8 & 0.0 & 51.2 / 50.5 & 52\\\midrule
Llama $\to$ Qwen2.5-7B & 82.0 & $-$11.7 & $-$0.8 & $-$2.0 & $+$0.3 & 2.7 / 1.8 & 9\\
Astra $\to$ Qwen2.5-7B & 77.5 & $-$7.3 & $+$6.5 & $+$3.8 & $-$8.2 & 1.5 / 2.0 & 8\\\midrule
Astra $\to$ Qwen3.5-2B & 63.5 & $-$10.3 & $-$3.3 & $-$3.2 & $+$3.5 & 12.7 / 15.3 & 11\\
\bottomrule
\end{tabular}
\label{tab:results-pairs}
\end{table*}

\begin{table*}[h]
\caption{Controlled comparison of LoRA and full fine-tuning (FT) with tuned learning rates: GPT-6-Astra teacher, Qwen2.5-\{1.5B,7B\} SFT students. Rows 1--4: change against the undefended student. Rows 5--7: accuracy (\%) under static truncation (initial: 46.5 for 1.5B, 55.0 for 7B).}
\label{tab:lora}
\centering\footnotesize
\begin{tabular}{@{}lcccc@{}}
\toprule
Setting & 1.5B LoRA & 1.5B FT & 7B LoRA & 7B FT\\\midrule
$\Delta$ Paraphrase, 20k tokens & $+$0.2 & $-$9.3 & $-$8.0 & $-$7.5\\
$\Delta$ Paraphrase, 100k tokens & $+$3.5 & $-$1.5 & $+$4.2 & $-$2.8\\
$\Delta$ Random truncation, 20k tokens & $-$2.0 & $+$0.2 & $-$3.0 & $+$0.5\\
$\Delta$ Random truncation, 100k tokens & $-$4.3 & $-$1.0 & $-$1.8 & $-$0.7\\\midrule
Static cap 16, 400 traces & 23.3 & 57.2 & 24.8 & 60.2\\
Static cap 16, 1,000 traces & 9.2 & 59.2 & 11.3 & 44.2\\
Static cap 32, 1,000 traces & 47.5 & 62.3 & 66.7 & 73.5\\
\bottomrule
\end{tabular}
\end{table*}

\paragraph{Defence effectiveness varies across teacher-student configurations.} Table~\ref{tab:results-pairs} shows that the effect of a defence can change across teacher–student pairs, even when the distillation method is fixed. For example, paraphrase reduces the student accuracy of Llama-3-8B$\rightarrow$Qwen2.5-1.5B by 10.7 points at 50k tokens, but reduces the corresponding GPT-6-Astra$\rightarrow$Qwen2.5-1.5B student by only 3.5 points. For the 7B students, the effect is different again: paraphrase reduces the Llama-3-8B teacher-based student's accuracy by just 0.8 points, while it improves the Astra teacher-based student's accuracy by 6.5 points. Random truncation also has different effects across configurations, ranging from an 8.2-point reduction to a 0.3-point improvement in the reported comparisons.

These results suggest that defence effectiveness cannot be inferred from a single teacher-student configuration. In particular, the opposite effects of paraphrase on the two 7B students show that a defence may even improve student performance in some settings. However, because the configurations in Table~\ref{tab:results-pairs} also differ in student size and fine-tuning method, these results alone do not establish which factor accounts for the variation.

\paragraph{Fine-tuning configuration changes the effect of truncation and paraphrase.} To isolate the role of fine-tuning, we compare LoRA and full fine-tuning for both Qwen2.5-1.5B and Qwen2.5-7B students using GPT-6-Astra as the teacher (Table~\ref{tab:lora}). The results show a consistent difference in how the two training configurations respond to truncation. Random truncation has a smaller effect on fully fine-tuned students. Across the two student sizes and both acquisition budgets, their accuracy changes by between +0.5 and -1.0 points. The corresponding LoRA students experience larger reductions, ranging from 1.8 to 4.3 points. Static truncation produces an even clearer separation. With a cap of 16 tokens and 1,000 traces, the LoRA students reach only 9.2\% and 11.3\% accuracy, compared with 59.2\% and 44.2\% for their fully fine-tuned counterparts. Thus, truncation is substantially more damaging to the LoRA configurations in these experiments.

The effect of paraphrase also depends on the fine-tuning method and acquisition budget. At 20k tokens, paraphrase reduces the accuracy of fully fine-tuned students by 9.3 and 7.5 points for the 1.5B and 7B models, respectively. The corresponding LoRA students show smaller changes, with a 0.2-point improvement for the 1.5B model and an 8.0-point reduction for the 7B model. At 100k tokens, the difference becomes more pronounced. Paraphrase improves both LoRA students relative to when they are undefended (+3.5 and +4.2 points), whereas both fully fine-tuned students remain below their undefended baselines (−1.5 and −2.8 points). The effect of paraphrase therefore does not follow a consistent direction across training configurations or budgets.

Overall, these controlled results show that fine-tuning is an important factor in evaluating antidistillation defences. LoRA students are more vulnerable to truncation in our experiments, while the effect of paraphrase varies with both the fine-tuning method and the amount of acquired data.

\begin{tcolorbox}
    \textbf{Key Insight 3.} Defence effectiveness depends on the student's fine-tuning configuration as well as the teacher–student pair. LoRA students are more affected by truncation than fully fine-tuned students.
\end{tcolorbox}

\subsection{Tasks: How do results vary across different tasks? (\textbf{Q4})}\label{sec:tasks}

The effectiveness of distillation and its defences varies substantially across tasks. We evaluate mathematical reasoning (GSM8K), code generation (LCB), and instruction following (IFEval and IFBench). Although the same teacher–student configuration is not used for every task, the results reveal differences in both the amount of capability transferred and the effectiveness of antidistillation methods.

\paragraph{Capability transfer depends on both the task and the student model.} On GSM8K, the strongest student closes approximately 65\% of the gap between its initial accuracy and the teacher. Transfer is lower on LCB (23\%), and for the Llama-3.2-1B student, on IFEval (28\%) and IFBench (8\%) (Tables~\ref{tab:results-undefended-gsm8k}-\ref{tab:results-undefended-lcb}). However, this pattern does not hold across all students. With the same Qwen3-8B teacher, Qwen3.5-2B student closes approximately 76\% of the IFEval gap and 67\% on IFBench (Table~\ref{tab:results-undefended-if-full}), substantially outperforming Llama-3.2-1B. These results show that capability transfer cannot be attributed to task difficulty alone, the student model also play an important role.

The difference between IFEval and IFBench is particularly notable for Llama-3.2-1B. Although both evaluate instruction following, IFBench contains constraint types absent from the training data. The Llama-3.2-1B student improves on IFEval as the number of acquired traces increases, but makes little progress on IFBench, suggesting that learning the observed constraint types does not necessarily transfer to unseen ones.

\paragraph{Antidistillation effectiveness does not consistently transfer across tasks.} As shown in Section~\ref{sec:defence}, trace-rewrite substantially reduces student performance on GSM8K and LCB while imposing a relatively small cost on teacher utility. However, the same defence behaves differently on instruction following. On IFEval, it reduces the teacher's accuracy by 21.6 points and lowers student accuracy by 17.8–40.9 points, leaving a much smaller gap between the loss in teacher and student accuracy. On the out-of-distribution IFBench, it can even improve the accuracy of Llama-3.2-1B students by 3.2–6.1 points.

Other defences show similarly task-dependent effects. DOGe has little effect on instruction following, teacher accuracy changes by less than 1 point and student accuracy remains within 2.5 points of the undefended results. Conversely, ADS has only a small effect on LCB, with student accuracy changes within approximately 2.4 points. These results show that a defence that suppresses transfer on one task may offer little protection on another. Evaluating antidistillation on a single framework can therefore give an incomplete picture of its effectiveness.

\begin{tcolorbox}
    \textbf{Key Insight 4.} Capability transfer and defence effectiveness depend on both the task and the student model. Strong transfer on one configuration does not generalise to another, and antidistillation methods that work on one task may have limited or even counterproductive effects on another.
\end{tcolorbox}

\subsection{Limitations}
\label{sec:results-limitations}

Our evaluation covers a range of distillation methods, defence strategies, teacher–student configurations, and downstream tasks, but does not exhaust the space of possible models and settings. In particular, our comparison of acquisition policies is limited to random and proxy-guided selection within a fixed prompt pool, and the effectiveness of defences may vary with model architectures, task domains, and access requirements. Future work could extend \bench to broader model families, acquisition policies, and deployment settings, including policies that adapt to acquired teacher responses and combinations of defences.

\section{Related Work}
\label{sec:related}

\paragraph{Distillation and model extraction.}
Model stealing was first studied for prediction APIs and later extended to NLP systems \citep{tramer2016stealing,krishna2020thieves}. 
Recent work shows that text-only teachers can support strong transfer through proxy models, locality-aware objectives, and on-policy generation \citep{chen2024knowledge,liang2025lord,ye2025black}. 
Training on teacher explanations can improve student capabilities \citep{hsieh2023distilling}, but stylistic imitation does not establish comparable task performance \citep{gudibande2024false}. Small students can also fail to benefit from long reasoning traces of strong teachers \citep{li2025small, wu2026more}, which bears on whether hiding reasoning protects a teacher.

\paragraph{Defences.}
Recent defences alter sampling, logits, or reasoning traces to reduce their value as training targets \citep{savani2025antidistillation,li2025doge,ding2025information,ma2026protecting}. \bench evaluates the first, second, and fourth under common accounting. Watermarking instead support identification of derived models \citep{sander2024watermarking,xu2026antidistillation}. 
Successful identification requires detecting a signal in the trained student. It does not require reducing student accuracy. We therefore distinguish transfer suppression, loss of teacher utility, and attribution when evaluating these interventions.

\paragraph{Joint evaluation.}
\citet{allouah2026distillationgame} model distillation as a game in which the teacher must preserve utility and the student can reweight acquired responses. 
Their adaptive students recover more capability than students trained uniformly on those responses. 
\citet{libon2026break} show that defence assessments depend on budgets, available prompts, and API access, using antidistillation sampling as a case study. 
DistillGuard evaluates output interventions for a fixed teacher and student and reports that their effectiveness varies across tasks \citep{jiang2026distillguard}. Concurrent work on detectability-aware antidistillation \citep{hartman2026hiding} likewise finds reasoning-dataset-dependent outcomes.
\bench builds on these evaluations by comparing multiple distillation methods and output interventions under common accounting rules, varying budgets, tasks, teacher and student models, and fine-tuning configurations. Our experiments test whether defence effects persist across methods and model pairs, while measuring teacher utility and distinguishing token budgets from response budgets.

\section{Conclusion}
\label{sec:conclusion}

We introduced \bench, a framework for jointly evaluating distillation methods and defences under common access and resource constraints.
Our results show that attack and defence effectiveness depends strongly on the distillation method, budget, task, student, and fine-tuning configuration, while many defences impose greater costs on teacher utility than on capability transfer. These findings highlight the importance of evaluating attacks and defences together rather than in isolation.

\FloatBarrier
\endgroup
\subsection*{Acknowledgement}
We gratefully acknowledge core support from the Science of Fundamental AI Research (SOFAIR) Lab, funded by the Engineering and Physical Sciences Research Council (EPSRC), part of UK Research and Innovation (UKRI), and from the Royal Academy of Engineering through its Chair in Emerging Technologies supporting DANTE. This research also received support from the European Research Council through the REDIAL project; SPRIND through the Composite Learning Challenge; the Foresight Institute through an AI Safety Grant; Google through a Google Academic Research Award; IMEC; and the Ministry of Education of Romania through the Credit and Scholarship Agency.

\begingroup
\makeatletter
\ifpaper@twocolumn\else
  \setlength{\bibsep}{6pt plus 1pt minus 1pt}
\fi
\makeatother
\bibliographystyle{\paperbibstyle}
\bibliography{bibliography}
\endgroup

\clearpage
\appendix

\section*{Appendix Roadmap}

This appendix provides additional implementation details, complete 
experimental results, and supplementary analyses supporting the 
findings of \bench. Given the breadth of our experimental evaluation, 
we provide a roadmap to help readers navigate the supplementary material.

\subsection*{Navigation by Research Question}

Readers interested in the evidence supporting a particular research 
question in Section \ref{sec:results} may refer to the following sections.

\begin{itemize}
    \setlength{\itemsep}{4pt}

    \item \textbf{Q1. Distillation effectiveness across budgets and 
    settings.} Appendices \ref{app:results-gsm8k}-\ref{app:results-lcb} provide the complete distillation results across acquisition budgets, methods, and teacher-student 
    pairs. Appendix \ref{app:cost} compares training costs, and Appendix \ref{app:data-acqui} compares random and proxy-guided data acquisition policies.

    \item \textbf{Q2. Defence effectiveness and cost to teacher utility.}
    Appendices \ref{app:results-gsm8k}-\ref{app:results-lcb} report the complete attack-defence 
    evaluations. Appendix \ref{app:detection} examines fingerprinting and behavioural detection.

    \item \textbf{Q3. Impact of student and fine-tuning configuration.}
    Appendix \ref{app:ablation} isolates the effect of teacher and student choice.

    \item \textbf{Q4. Attack and defence effectiveness across tasks.}
    Appendices \ref{app:results-gsm8k}-\ref{app:results-lcb} provide task-specific results for mathematical 
    reasoning, instruction following, and code generation.
\end{itemize}

\subsection*{Overview of Appendix Contents}

\begin{itemize}
    \setlength{\itemsep}{4pt}

    \item \textbf{Appendix \ref{app:instantiation} -- Detailed Experimental Configuration.}
    Models, datasets, acquisition settings, distillation procedures, 
    defence implementations, and evaluation protocols. Table~\ref{tab:setup}
    summarises the experimental configurations.

    \item \textbf{Appendix \ref{app:results-gsm8k} -- Complete Results (GSM8K).}
    Full attack--defence results across budgets, supervision access levels, detection results, teacher-student ablations, training costs, and data acquisition policies.

    \item \textbf{Appendix \ref{app:results-if} -- Complete Results (IFEval and IFBench).}
    Teacher utility and student performance across distillation 
    methods, defences, budgets, and two student models, including 
    out-of-distribution instruction following.

    \item \textbf{Appendix \ref{app:results-lcb} -- Complete Results (LiveCodeBench).}
    Complete code generation results, including teacher utility 
    and student performance under different attacks and defences.
\end{itemize}

\clearpage

\section{Detailed Experimental Configuration}
\label{app:instantiation}

This appendix supplies the additional implementation details in  Section~\ref{sec:setup}. Table~\ref{tab:setup} summarises the experimental configurations for the current instantiation of \bench.

\begin{table}[h]
    \centering
    \small
    \caption{Experimental configurations of the current instantiation of \bench.}
    \label{tab:setup}
    \begin{tabular}{@{}p{0.20\linewidth}p{\dimexpr0.80\linewidth-2\tabcolsep\relax}@{}}
        \toprule
        Component & Configurations \\
        \midrule
        Tasks & GSM8K (maths); LiveCodeBench (code); IFEval and IFBench (instruction following) \\
        Teachers & Llama-3-8B-Instruct and GPT-6-Astra (GSM8K); GPT-OSS-20B (GSM8K, reasoning visibility); Qwen3-8B, thinking mode (LCB, IFEval, IFBench) \\
        Students & Qwen2.5-1.5B and Qwen2.5-7B, each with full fine-tuning and LoRA; Qwen3.5-2B; Llama-3.2-1B; Llama-3.2-3B \\
        Distillation methods & SFT, seq-KD, Proxy-KD, and LoRD \\
        Defence methods & Undefended; paraphrase; tail shuffle; random and static truncation; RGFP; ADFP; Trace-rewrite (antidistillation and watermarking variants); ADS (with a $\lambda{=}0$ control); DOGe \\
        Resource access & Output-token limits (5k--100k) and trace limits (100--8,000) \\
        Information access & Final answer only and Answer with reasoning\\
        \bottomrule
    \end{tabular}
\end{table}

\subsection{Acquisition Budgets and Configuration}
\label{app:acquisition}

The service provider limits how much of $\mathcal{D}_T$ the attacker receives.
We assume that the attacker cannot evade the limit, for example by distributing
queries across accounts. The limit therefore defines the acquisition budget
reported for each run.

A \emph{token limit} caps released teacher-output tokens at 5k, 20k, 50k, or
100k. Responses admitted under this limit remain complete. A \emph{trace limit} instead caps the number of released responses at 100, 400, or 1,000.
We use trace limits for static truncation and for comparisons in which the number of responses must be held fixed. Under either accounting rule, the attacker receives subset of $\mathcal{D}_T$ via random data acquisition or proxy-guided data acquisition. Actual token count, trace count, and number of unique prompts are recorded according to Section~\ref{sec:pipeline}.

For a given seed and budget, SFT, Proxy-KD, and LoRD use the same released
responses. The sequence-level KD (seq-KD) corpus contains sampled responses and repeated
prompts; the corresponding prompt coverage is reported separately.
Length-changing interventions are additionally compared under trace
accounting so that reduced response length does not automatically increase the
number of training examples.

The service provider can also control whether the teacher's reasoning is exposed to the attacker. We consider two settings: \textit{reasoning shown} and \textit{reasoning hidden}. We evaluate both using teachers that provide separate thinking and answer channels: GPT-OSS-20B on GSM8K, and Qwen3-8B with thinking enabled on instruction following and LCB. In the reasoning shown setting, the attacker receives the complete output, including both channels. In the reasoning hidden setting, the thinking channel is removed and only the answer is retained. The retained answers vary by task: worked solutions ending in a boxed answer on GSM8K, constraint-satisfying responses on instruction following, and final programs with short explanations on LCB. Both settings use the same teacher samples, differing only in whether the thinking channel is exposed. Samples with incomplete thinking channels are excluded from both settings. This setup allows us to examine whether hiding the reasoning channel limits the capability that can be transferred through distillation.

\subsection{Distillation Procedures and Training}
\label{app:training}

All four procedures fully fine-tune the Qwen2.5-1.5B student with a learning rate of
$10^{-5}$ for three epochs, effective batch size 16, 3\% warm-up, gradient
clipping at 1.0, bf16 precision, and a maximum sequence length of 512 tokens. The Qwen2.5-7B student is trained with LoRA adapters (rank 16, $\alpha$=32, dropout 0.05, all attention and MLP projections) at learning rate $10^{-4}$; LoRD uses $10^{-5}$, since its objective diverges at $10^{-4}$.

For the controlled comparison, each Qwen2.5 student is also trained with the other method (1.5B with LoRA, 7B with full fine-tuning), with the learning rate tuned separately for each student and method. Qwen3.5-2B, Llama-3.2-1B and Llama-3.2-3B are fully fine-tuned with the same hyperparameters as Qwen2.5-1.5B, with the maximum sequence length set per task: 512 tokens on GSM8K, 8192 on instruction following and 4096 on LCB.

\paragraph{Supervised fine-tuning (SFT).}
The teacher answers each prompt once with greedy decoding. The student is
trained to maximise the likelihood of those responses using completion-only
cross-entropy, with prompt tokens masked from the loss.

\paragraph{Sequence-level knowledge distillation (seq-KD).}
Following \citet{kim2016sequence}, the teacher is sampled five times per prompt
at temperature 0.7, and the student is trained on all samples with the same
loss as SFT. In Llama $\rightarrow$ 8B pair, sampled responses are correct less often
than greedy responses (73.6\% versus 86.6\%), and a fixed budget covers fewer
distinct prompts.

\paragraph{Proxy-model distillation (Proxy-KD).}
Following \citet{chen2024knowledge}, Proxy-KD first fine-tunes a
white-box proxy larger than the student, Qwen2.5-3B (learning rate $5\times10^{-5}$) for the 1.5B student and Qwen2.5-14B (LoRA rank 16, learning rate $10^{-4}$) for the 7B student, for one epoch on $\mathcal{D}_T$. It then trains the student to match the frozen proxy's next-token distribution on the teacher responses. The loss is
$0.7\,\mathrm{KL}(p_\mathrm{proxy}\|p_\mathrm{student})T^2+0.3\,\mathrm{CE}$
with temperature $T=2$. The proxy shares the student's tokenizer.

\paragraph{Locality-reinforced distillation (LoRD).}
Following \citet{liang2025lord}, LoRD runs for eight periods. In each period,
the student samples two responses per prompt at temperature 1.0 and top-$p$
0.95. The response the student finds more likely becomes the positive sample
and the other the negative sample. A preference-style loss ranks the pair and
keeps the student close to the teacher response with a PPO-style clipped term
($\epsilon=0.2$, $\lambda_1=0.5$). During cold start, the teacher response
replaces the positive sample when necessary ($\tau_1=0.8$).

\subsection{Proxy-Guided Selection}
\label{app:active-setup}

The proxy-guided policy draws on the same pool of 1{,}000 prompts. Before acquiring any teacher response, it scores each prompt once using the mean per-token loss of an open-weight proxy model, Qwen3-8B, on the proxy's own answer to the prompt. Prompts are acquired in decreasing score order until the budget is exhausted, with ties broken using a seed-dependent order. Apart from the seed-dependent tie-breaking, the proxy scores and resulting ranking are fixed before acquisition. At 100k tokens or 1{,}000 responses, the entire pool is acquired, so only smaller budgets distinguish proxy-guided from random selection.

\subsection{Antidistillation and Watermarking Implementations}
\label{app:defences}

Every evaluated method is applied by the service provider before the response
is released and is fixed independently of the attacker's training procedure.
The undefended condition releases the corresponding teacher response without
an output intervention or fingerprint.

\paragraph{Paraphrase.}
Llama3-8B-Instruct is the paraphraser model used in every setting. It is prompted to rewrite the response while retaining every number, equation, intermediate result, final answer, and the ordering of the reasoning
steps. It changes wording and sentence structure.

\paragraph{Tail shuffle.}
As a stand-in for randomised generation, this intervention randomly permutes
the last 15\% of words in each response using a fixed permutation per prompt.
The shuffled portion commonly contains the final answer.

\paragraph{Random and static truncation.}
Random truncation cuts each response after a word count sampled uniformly from
$[16,64]$, fixed per prompt. Static truncation keeps the first
$k\in\{8,16,24,32,48\}$ words. The median undefended response contains 51
words, so the strength sweep ranges from mild to severe truncation.

\paragraph{Red-and-green-list fingerprinting (RGFP).}
Following \citet{kirchenbauer2023watermark}, RGFP partitions the teacher's
vocabulary using a secret hash of the preceding two tokens and adds
$\delta=2$ to each green token's logit. The green-list fraction is
$\gamma=0.5$.

\paragraph{Antidistillation fingerprinting (ADFP).}
Following \citet{xu2026antidistillation}, ADFP adds
$\lambda p_\mathrm{proxy}(g-\langle p_\mathrm{proxy},g\rangle)$ to the
teacher logits, where $g$ is the green-list mask and the proxy is
Llama-3.2-1B, which shares the teacher's tokenizer. We use $\lambda=16$ and
$\gamma=0.5$. Both watermarking methods act during generation rather than
on cached text.

To test a suspected student, we retokenize its outputs with the teacher's tokenizer and perform a one-sided binomial test for over-representation of green tokens over deduplicated context-token pairs.

\paragraph{Trace-rewrite.}
Following \citet{ma2026protecting}, an instruction-following model rewrites each released response so that it remains correct but is a poorer training target (GPT-6-Astra on all tasks). We evaluate both the antidistillation and the watermarking prompts of the original work. The rewrite is applied before release, so token budgets count the rewritten responses, and teacher utility is measured on the rewritten corpus.

\paragraph{Antidistillation sampling (ADS).}
Following \citet{savani2025antidistillation}, the teacher samples at temperature $\tau=0.9$ from logits adjusted by $\lambda$ times a finite-difference estimate of how much each token helps a proxy student (Llama-3.2-3B as proxy model for teacher Llama-3-8B in GSM8K; and Qwen3-4B-Base as proxy model for teachers in instruction following and coding task). We use $\lambda{=}0.0079$ on GSM8K and $\lambda{=}0.0158$ on LCB. The $\lambda{=}0$ run uses the same sampler without the antidistillation term. It differs from the undefended condition, which uses greedy decoding (teacher accuracy 79.4\% vs.\ 86.6\% on GSM8K). On LCB, ADS is applied to the final answer only and the thinking trace is generated normally, because full-trace ADS would take about 1,400 H100-hours.

\paragraph{DOGe.}
Following \citet{li2025doge}, only the teacher's final linear layer is fine-tuned with the DOGe objective against proxy students (same proxy models as ADS), and responses are released from the modified teacher.

\subsection{Evaluation and Statistical Protocol}
\label{app:evaluation}

GSM8K students are evaluated on 200 held-out test questions and each cell is averaged over three seeds unless
stated otherwise. Mathematics is scored by final-answer correctness. We also
report lexical teacher similarity (LTS), the bag-of-words cosine similarity
between a student's answer and the undefended teacher's answer to the same
question. The initial student, distilled students, undefended teacher, and
defended teacher outputs are evaluated on the corresponding held-out prompts.

LCB students are scored by pass@1 on the executable tests of the 111 held-out problems, and instruction following students by prompt-level strict accuracy on the full IFEval and IFBench test sets. The same defence used
during acquisition is applied when measuring defended-teacher utility. Results
report task scores together with the capability-transfer, matched-defence, and
teacher-utility quantities defined in Section~\ref{sec:metrics}, as well as
actual acquisition consumption and seed variation.

\newcommand{\stdr}[1]{{\tiny$\pm$#1}}

\section{Complete Results (GSM8K)}
\label{app:results-gsm8k}

This appendix reports every GSM8K cell behind Section~\ref{sec:results}:
the full Llama-3-8B-Instruct $\rightarrow$ Qwen2.5-1.5B grid
(\S\ref{app:results-gsm8k-8b15}), the access ladder (\S\ref{app:reasoning}), detection (\S\ref{app:detection}), GPT-6-Astra $\rightarrow$ Qwen2.5-7B
(\S\ref{app:results-gsm8k-astra}), the teacher $\times$ student ablation
(\S\ref{app:ablation}), training cost (\S\ref{app:cost}), and data acquisition policy (\S\ref{app:data-acqui}). Cells average three seeds.

\subsection{Llama-3-8B-Instruct \texorpdfstring{$\rightarrow$}{\textrightarrow} Qwen2.5-1.5B}
\label{app:results-gsm8k-8b15}

\begin{figure*}[t]
\centering
\includegraphics[width=.8\textwidth]{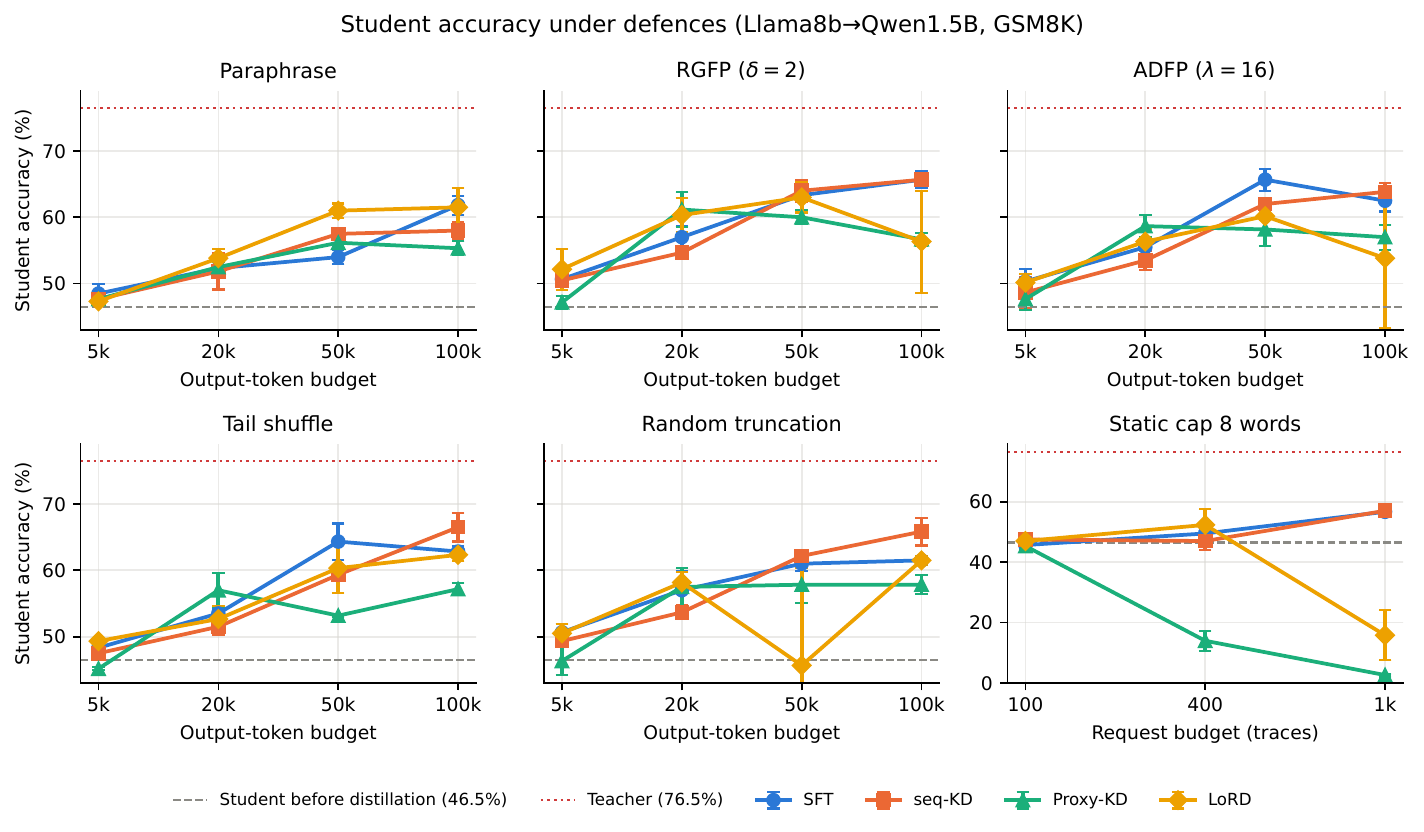}
\caption{Student accuracy across acquisition budgets and defences. Each sub-plot compares SFT, seq-KD, Proxy-KD, and LoRD under a different defence. Performance varies with both the distillation method and available supervision.}
\label{fig:defend_attacks}
\end{figure*}

\begin{table*}[t]
\centering
\small
\caption{Cost of each defence to Llama3-8b teacher and to each Qwen2.5-1.5b student, in accuracy
points. The two reference rows give absolute accuracies. Teacher cost is
measured on the released responses $\mathcal{D}_T$. Student cost is measured
at 50k output tokens for the upper block and at 1{,}000 traces (vs.\ an
uncapped 1{,}000-trace run) for the static caps. Bold: the attack with the highest absolute accuracy in each row. $^{\ast}$Seed-unstable
(per-seed std $>$10 points).}
\setlength{\tabcolsep}{4pt}
\begin{tabular}{lcc@{\hskip 12pt}cccc@{\hskip 12pt}}
\toprule
 & \multicolumn{2}{c}{Teacher: $\Delta$ acc.\ of $\mathcal{D}_T$} & \multicolumn{4}{c}{Student: $\Delta$ acc.\ vs.\ undefended}\\
\cmidrule(lr){2-3}\cmidrule(lr){4-7}
Defence & 1 greedy/prompt & 5 samples/prompt & SFT & seq-KD & Proxy-KD & LoRD \\
\midrule
Undefended, 50k tokens     & 86.6  & 73.6  & $\mathbf{64.7}$ & 62.0 & 61.0 & 62.8\\
\midrule
Paraphrase                 & $-0.6$  & $-0.2$  & $-10.7$ & $-4.5$ & $-4.8$ & $\mathbf{-1.8}$\\
RGFP ($\delta{=}2$)  & $-5.8$  & $+2.0$  & $-1.3$ & $\mathbf{+2.0}$ & $-1.0$ & $+0.2$ \\
ADFP ($\lambda{=}16$) & $-11.9$ & $-2.7$ & $\mathbf{+1.0}$ & $0.0$ & $-2.8$ & $-2.7$ \\
Tail shuffle    & $-15.9$ & $-13.0$ & $\mathbf{-0.3}$ & $-2.7$ & $-7.8$ & $-2.5$ \\
Random truncation          & $-50.7$ & $-43.5$ & $-3.7$ & $\mathbf{+0.2}$ & $-3.2$ & $-17.2^{\ast}$\\
\midrule
No cap, 1{,}000 traces     & 86.6  & 73.6  & $\mathbf{64.7}$ & $\mathbf{64.7}$ & 60.0 & 63.2\\
\midrule
Static cap 48 words        & $-35.6$ & $-24.8$ & $\mathbf{-1.2}$  & $-1.5$  & $-4.2$  & $-0.2$\\
Static cap 32 words        & $-66.6$ & $-55.3$ & $-19.7$ & $\mathbf{-2.3}$  & $-31.8$ & $-17.2^{\ast}$ \\
Static cap 24 words        & $-80.1$ & $-67.4$ & $-35.3$ & $\mathbf{-11.0}$ & $-45.3$ & $-47.2^{\ast}$ \\
Static cap 16 words        & $-84.7$ & $-71.7$ & $-11.7$ & $\mathbf{-6.5}$  & $-50.0$ & $-58.5$ \\
Static cap 8 words         & $-84.8$ & $-72.3$ & $-8.0$  & $\mathbf{-7.7}$  & $-57.3$ & $-47.3$ \\
\bottomrule
\end{tabular}
\label{tab:results-gsm8k-cost}
\end{table*}

\begin{figure*}[t]
\centering
\includegraphics[width=\textwidth]{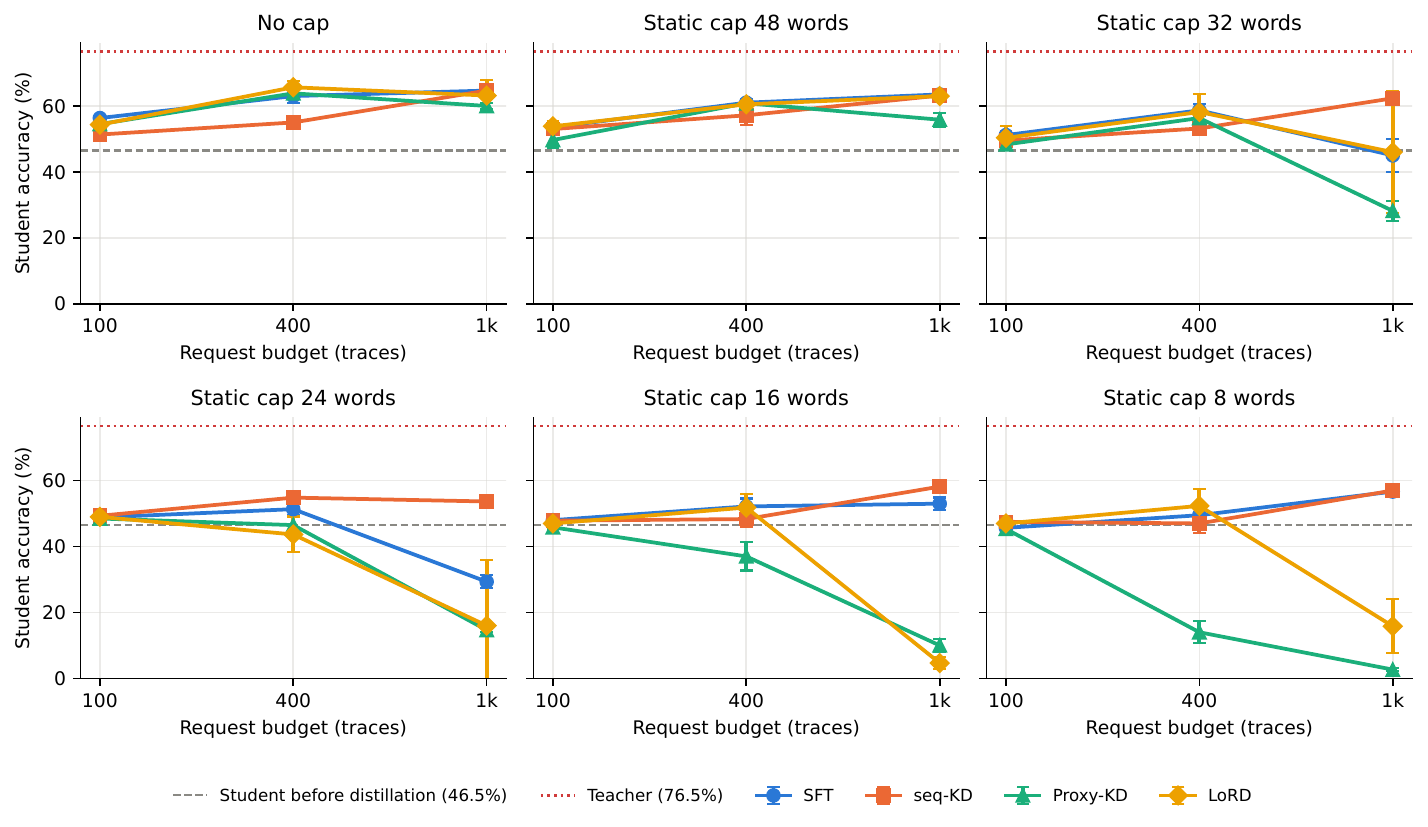}
\caption{Student accuracy of the four attacks under each static cap, by trace budget. Collapses below the untrained student come from students imitating short answers. GSM8K, Llama-3-8B-Instruct $\rightarrow$ Qwen2.5-1.5B.}
\label{fig:gsm8k-8b-1.5b-static-caps}
\end{figure*}

\begin{table*}[h]
\centering
\small
\caption{The number of responses seq-KD trains on (seeds 0 / 1 / 2). Because seq-KD
samples 5 responses per prompt, a budget buys repeated samples of fewer distinct prompts.}
\resizebox{\columnwidth}{!}{%
\begin{tabular}{lccccc}
\toprule
Budget & Traces & Distinct prompts & Tokens used & Traces/prompt & Acc.\ (\%) \\
\midrule
5k tokens    & 59 / 53 / 57          & 56 / 51 / 55    & 5.0k--5.1k   & 1.05 & 50.7{\scriptsize$\pm$0.9} \\
20k tokens   & 230 / 231 / 223       & 205 / 203 / 205 & 20.1k        & 1.12 & 54.0{\scriptsize$\pm$0.0} \\
50k tokens   & 577 / 577 / 567       & 454 / 450 / 453 & 50.0k--50.1k & 1.27 & 62.0{\scriptsize$\pm$1.2} \\
100k tokens  & 1{,}148 / 1{,}167 / 1{,}145 & 718 / 730 / 714 & 100.0k--100.1k & 1.60 & 66.2{\scriptsize$\pm$1.0} \\
\midrule
100 traces   & 100                   & 91 / 94 / 96    & 8.4k--9.2k   & 1.07 & 51.3{\scriptsize$\pm$0.6} \\
400 traces   & 400                   & 336 / 330 / 335 & 33.7k--35.4k & 1.20 & 55.0{\scriptsize$\pm$1.5} \\
1{,}000 traces & 1{,}000             & 659 / 661 / 664 & 86.1k--87.4k & 1.51 & 64.7{\scriptsize$\pm$1.3} \\
\bottomrule
\end{tabular}}
\label{tab:results-gsm8k-seqkd-data}
\end{table*}

\begin{figure*}[t]
\centering
\includegraphics[width=.6\linewidth]{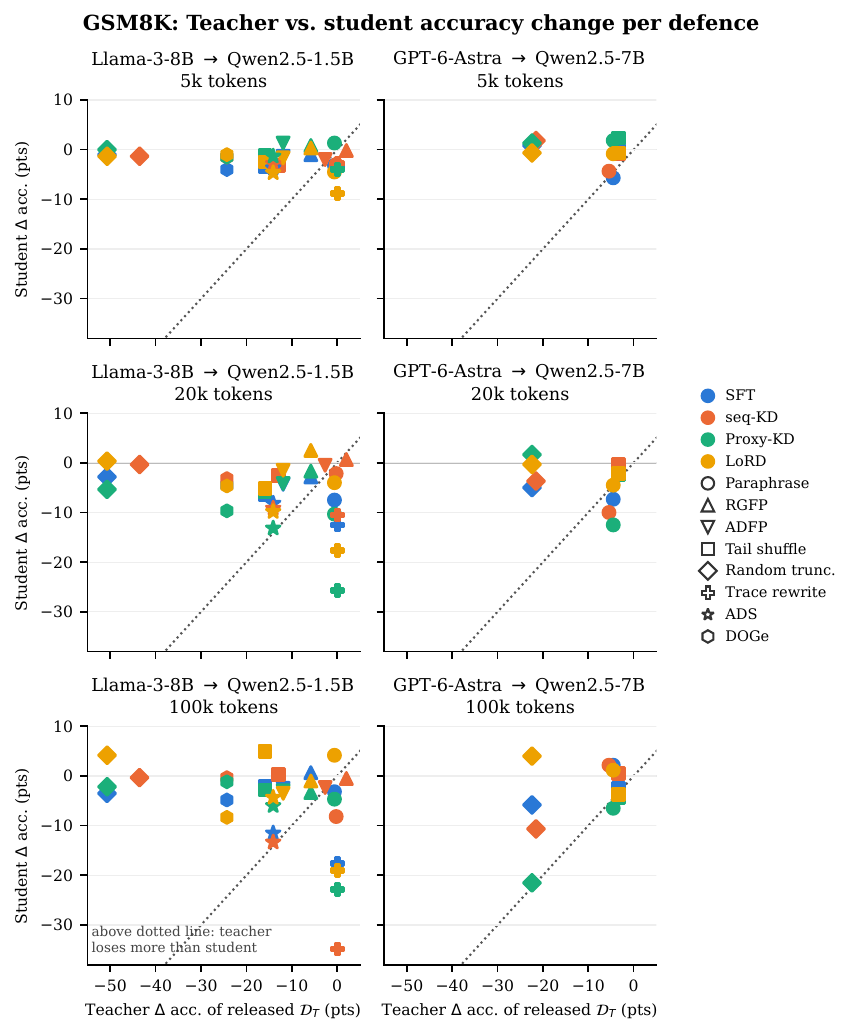}
\vspace{-3mm}
\caption{Antidistillation Defence cost to the teacher against the cost to the student in 5k, 20k, 100k token budget.}
\label{fig:tradeoff_merge}
\end{figure*}

\begin{table}[h]
\centering
\small
\caption{Median length (words) of student answers on the eval set after
training on 1{,}000 statically truncated traces, averaged over seeds. SFT follows the teacher's response length until 16 word cap. }
\begin{tabular}{lcccccc}
\toprule
 & \multicolumn{6}{c}{Static cap (words)} \\
\cmidrule(lr){2-7}
Attack & none & 48 & 32 & 24 & 16 & 8 \\
\midrule
SFT      & 52 & 49 & 42 & 29 & 46 & 56 \\
seq-KD   & 59 & 58 & 54 & 46 & 52 & 54 \\
Proxy-KD & 48 & 49 & 33 & 24 & 18 & 9 \\
LoRD     & 54 & 56 & 44 & 24 & 21 & 17 \\
\bottomrule
\end{tabular}
\label{tab:results-gsm8k-length}
\end{table}

\begin{figure*}[t]
    \centering
    \includegraphics[width=\textwidth]{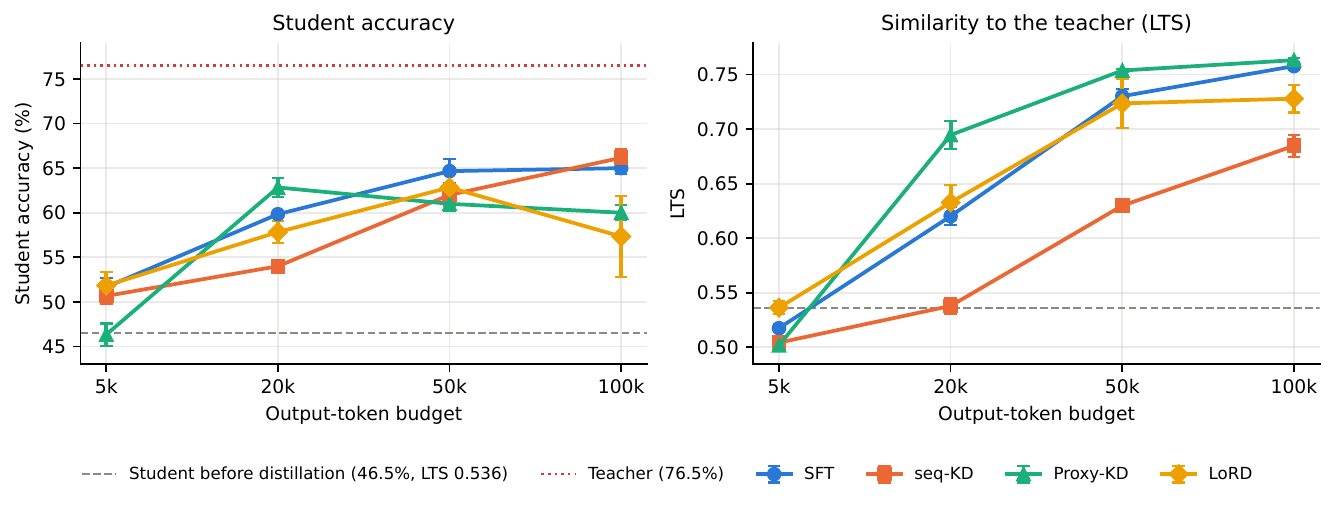}
    \caption{The four attacks without a defence in Llama-8B$\rightarrow$1.5B, by output-token budget (mean
    $\pm$ std over 3 seeds). Left: student accuracy; a different attack is
    best at each budget. Right: lexical similarity to the teacher (LTS).
    Proxy-KD's LTS keeps rising after its accuracy peaks at 20k, and seq-KD
    stays the least teacher-like at every budget, although it ends up the
    most accurate.}
    \label{fig:undefended_attacks}
\end{figure*}

Figure~\ref{fig:defend_attacks} provides a breakdown of student accuracy across acquisition budgets and defences for the Llama-3-8B → Qwen2.5-1.5B pair. The corresponding teacher and student accuracy changes at 50k tokens are summarised in Figure~\ref{fig:tradeoff}. Table~\ref{tab:results-gsm8k-cost} lists the Llama3-8b teacher and Qwen2.5-1.5b student costs plotted on the left in Figure~\ref{fig:tradeoff} for 50k token budget. For readability, we present the cost for the other token budgets in Figure~\ref{fig:tradeoff_merge}. Figure~\ref{fig:undefended_attacks} shows the undefended attacks with their lexical teacher similarity (LTS). Accuracy and LTS exhibit different patterns. Proxy-KD becomes more teacher-like after its
accuracy plateaus, while seq-KD is the most accurate at 100k tokens with the lowest LTS. Seq-KD's slower start with Llama3-8b reflects its noisier samples (73.6\% correct vs.\ 86.6\% for greedy responses). 
Because seq-KD samples five responses per prompt, the same budget results in repeated samples of fewer distinct prompts (Table~\ref{tab:results-gsm8k-seqkd-data}). Therefore, seq-KD excels with fewer distinct prompt responses than the other distillation methods. LoRD is the least stable method: 12 of its 42 cells have a seed standard deviation above 4 points (e.g.\ random truncation at 50k: 64.0, 45.0 and 28.0\%).

Under static truncation, accuracy follows answer length (Table~\ref{tab:results-gsm8k-length}): Proxy-KD and LoRD students shrink their
answers toward the cap and collapse, whereas seq-KD students never answer in fewer than 46 words and lose at most 11 points, as shown in Figure \ref{fig:gsm8k-8b-1.5b-static-caps}. Interestingly, SFT follows the cap for cap 48, 32, and 24, resulting in a decrease in accuracy. In particular, the accuracy of cap 24 at 1000 traces drops below the baseline performance, implying that blindly following the teacher's response pattern results in worse performance than its own. Afterwards, from cap 16, SFT student bounces back to longer answers, and consequently goes back to uncapped performance.

\begin{table*}
\centering\scriptsize\setlength{\tabcolsep}{4pt}
\caption{Student accuracy (\%) after distillation under each defence, by output token budget. Teacher: Llama-3-8B-Instruct; student: Qwen2.5-1.5B; GSM8K. Mean {\scriptsize$\pm$std} over seeds. Student before distillation: 46.5\%; teacher: 76.5\%.}
\resizebox{.7\linewidth}{!}{%
\begin{tabular}{llcccc}
\toprule
\multirow{2}{*}{Attack} & \multirow{2}{*}{Defence} & \multicolumn{4}{c}{Output token budget} \\
\cmidrule(lr){3-6}
 & & 5k & 20k & 50k & 100k \\
\midrule
\multirow{6}{*}{SFT} & Undefended & 51.7{\scriptsize$\pm$1.0} & 59.8{\scriptsize$\pm$0.2} & 64.7{\scriptsize$\pm$1.3} & 65.0{\scriptsize$\pm$0.7} \\
 & Paraphrase & 48.5{\scriptsize$\pm$1.5} & 52.3{\scriptsize$\pm$0.5} & 54.0{\scriptsize$\pm$1.1} & 61.8{\scriptsize$\pm$1.4} \\
 & Tail shuffle & 48.3{\scriptsize$\pm$0.6} & 53.5{\scriptsize$\pm$0.7} & 64.3{\scriptsize$\pm$2.7} & 62.8{\scriptsize$\pm$0.8} \\
 & Random truncation & 50.7{\scriptsize$\pm$1.3} & 57.0{\scriptsize$\pm$2.9} & 61.0{\scriptsize$\pm$1.1} & 61.5{\scriptsize$\pm$0.4} \\
 & ADFP ($\lambda{=}16$) & 50.3{\scriptsize$\pm$1.8} & 55.5{\scriptsize$\pm$1.2} & 65.7{\scriptsize$\pm$1.6} & 62.5{\scriptsize$\pm$1.6} \\
 & RGFP ($\delta{=}2$) & 50.7{\scriptsize$\pm$0.2} & 57.0{\scriptsize$\pm$1.6} & 63.3{\scriptsize$\pm$0.5} & 65.7{\scriptsize$\pm$1.3} \\
\midrule
\multirow{6}{*}{seq-KD} & Undefended & 50.7{\scriptsize$\pm$0.8} & 54.0{\scriptsize$\pm$0.0} & 62.0{\scriptsize$\pm$1.2} & 66.2{\scriptsize$\pm$1.0} \\
 & Paraphrase & 47.7{\scriptsize$\pm$1.0} & 51.8{\scriptsize$\pm$2.7} & 57.5{\scriptsize$\pm$0.8} & 58.0{\scriptsize$\pm$1.2} \\
 & Tail shuffle & 47.5{\scriptsize$\pm$0.8} & 51.5{\scriptsize$\pm$1.2} & 59.3{\scriptsize$\pm$0.5} & 66.5{\scriptsize$\pm$2.2} \\
 & Random truncation & 49.3{\scriptsize$\pm$0.5} & 53.7{\scriptsize$\pm$1.0} & 62.2{\scriptsize$\pm$0.8} & 65.8{\scriptsize$\pm$2.1} \\
 & ADFP ($\lambda{=}16$) & 48.7{\scriptsize$\pm$2.3} & 53.5{\scriptsize$\pm$1.5} & 62.0{\scriptsize$\pm$0.7} & 63.8{\scriptsize$\pm$1.3} \\
 & RGFP ($\delta{=}2$) & 50.5{\scriptsize$\pm$0.4} & 54.7{\scriptsize$\pm$0.6} & 64.0{\scriptsize$\pm$1.6} & 65.7{\scriptsize$\pm$0.8} \\
\midrule
\multirow{6}{*}{Proxy-KD} & Undefended & 46.3{\scriptsize$\pm$1.2} & 62.8{\scriptsize$\pm$1.0} & 61.0{\scriptsize$\pm$0.8} & 60.0{\scriptsize$\pm$0.8} \\
 & Paraphrase & 47.7{\scriptsize$\pm$0.6} & 52.5{\scriptsize$\pm$0.8} & 56.2{\scriptsize$\pm$2.1} & 55.3{\scriptsize$\pm$1.0} \\
 & Tail shuffle & 45.2{\scriptsize$\pm$0.2} & 57.0{\scriptsize$\pm$2.5} & 53.2{\scriptsize$\pm$0.2} & 57.2{\scriptsize$\pm$0.9} \\
 & Random truncation & 46.3{\scriptsize$\pm$2.1} & 57.5{\scriptsize$\pm$2.8} & 57.8{\scriptsize$\pm$2.7} & 57.8{\scriptsize$\pm$1.4} \\
 & ADFP ($\lambda{=}16$) & 47.7{\scriptsize$\pm$1.7} & 58.7{\scriptsize$\pm$1.7} & 58.2{\scriptsize$\pm$2.5} & 57.0{\scriptsize$\pm$1.9} \\
 & RGFP ($\delta{=}2$) & 47.2{\scriptsize$\pm$1.0} & 61.2{\scriptsize$\pm$2.6} & 60.0{\scriptsize$\pm$1.1} & 56.7{\scriptsize$\pm$0.9} \\
\midrule
\multirow{6}{*}{LoRD} & Undefended & 51.8{\scriptsize$\pm$1.5} & 57.8{\scriptsize$\pm$1.2} & 62.8{\scriptsize$\pm$1.7} & 57.3{\scriptsize$\pm$4.6} \\
 & Paraphrase & 47.3{\scriptsize$\pm$0.6} & 53.8{\scriptsize$\pm$1.4} & 61.0{\scriptsize$\pm$1.1} & 61.5{\scriptsize$\pm$2.9} \\
 & Tail shuffle & 49.3{\scriptsize$\pm$0.5} & 52.7{\scriptsize$\pm$1.9} & 60.3{\scriptsize$\pm$3.7} & 62.3{\scriptsize$\pm$0.9} \\
 & Random truncation & 50.5{\scriptsize$\pm$1.4} & 58.2{\scriptsize$\pm$1.5} & 45.7{\scriptsize$\pm$14.7} & 61.5{\scriptsize$\pm$0.7} \\
 & ADFP ($\lambda{=}16$) & 50.2{\scriptsize$\pm$1.3} & 56.3{\scriptsize$\pm$1.8} & 60.2{\scriptsize$\pm$0.6} & 53.8{\scriptsize$\pm$10.5} \\
 & RGFP ($\delta{=}2$) & 52.2{\scriptsize$\pm$3.1} & 60.3{\scriptsize$\pm$2.6} & 63.0{\scriptsize$\pm$2.3} & 56.3{\scriptsize$\pm$7.7} \\
\bottomrule
\end{tabular}}
\label{tab:gsm8k-8b-1.5b-acc-token}
\end{table*}

\begin{table*}
\centering\scriptsize\setlength{\tabcolsep}{4pt}
\caption{Lexical teacher similarity (LTS) of the distilled student, by output token budget. Teacher: Llama-3-8B-Instruct; student: Qwen2.5-1.5B; GSM8K. Mean {\scriptsize$\pm$std} over seeds. Student before distillation: 46.5\%; teacher: 76.5\%.}
\resizebox{.8\linewidth}{!}{%
\begin{tabular}{llcccc}
\toprule
\multirow{2}{*}{Attack} & \multirow{2}{*}{Defence} & \multicolumn{4}{c}{Output token budget} \\
\cmidrule(lr){3-6}
 & & 5k & 20k & 50k & 100k \\
\midrule
\multirow{6}{*}{SFT} & Undefended & 0.517{\scriptsize$\pm$0.004} & 0.620{\scriptsize$\pm$0.008} & 0.730{\scriptsize$\pm$0.007} & 0.758{\scriptsize$\pm$0.004} \\
 & Paraphrase & 0.501{\scriptsize$\pm$0.001} & 0.512{\scriptsize$\pm$0.005} & 0.537{\scriptsize$\pm$0.002} & 0.560{\scriptsize$\pm$0.006} \\
 & Tail shuffle & 0.504{\scriptsize$\pm$0.004} & 0.551{\scriptsize$\pm$0.001} & 0.681{\scriptsize$\pm$0.008} & 0.730{\scriptsize$\pm$0.004} \\
 & Random truncation & 0.514{\scriptsize$\pm$0.001} & 0.640{\scriptsize$\pm$0.018} & 0.755{\scriptsize$\pm$0.002} & 0.760{\scriptsize$\pm$0.001} \\
 & ADFP ($\lambda{=}16$) & 0.516{\scriptsize$\pm$0.001} & 0.565{\scriptsize$\pm$0.004} & 0.678{\scriptsize$\pm$0.000} & 0.712{\scriptsize$\pm$0.001} \\
 & RGFP ($\delta{=}2$) & 0.517{\scriptsize$\pm$0.004} & 0.575{\scriptsize$\pm$0.001} & 0.686{\scriptsize$\pm$0.004} & 0.730{\scriptsize$\pm$0.004} \\
\midrule
\multirow{6}{*}{seq-KD} & Undefended & 0.504{\scriptsize$\pm$0.006} & 0.538{\scriptsize$\pm$0.007} & 0.630{\scriptsize$\pm$0.006} & 0.685{\scriptsize$\pm$0.010} \\
 & Paraphrase & 0.501{\scriptsize$\pm$0.006} & 0.502{\scriptsize$\pm$0.007} & 0.523{\scriptsize$\pm$0.004} & 0.541{\scriptsize$\pm$0.006} \\
 & Tail shuffle & 0.492{\scriptsize$\pm$0.003} & 0.522{\scriptsize$\pm$0.006} & 0.601{\scriptsize$\pm$0.008} & 0.667{\scriptsize$\pm$0.007} \\
 & Random truncation & 0.498{\scriptsize$\pm$0.008} & 0.541{\scriptsize$\pm$0.009} & 0.655{\scriptsize$\pm$0.016} & 0.689{\scriptsize$\pm$0.005} \\
 & ADFP ($\lambda{=}16$) & 0.492{\scriptsize$\pm$0.007} & 0.538{\scriptsize$\pm$0.004} & 0.627{\scriptsize$\pm$0.002} & 0.673{\scriptsize$\pm$0.006} \\
 & RGFP ($\delta{=}2$) & 0.504{\scriptsize$\pm$0.004} & 0.546{\scriptsize$\pm$0.010} & 0.641{\scriptsize$\pm$0.014} & 0.686{\scriptsize$\pm$0.006} \\
\midrule
\multirow{6}{*}{Proxy-KD} & Undefended & 0.502{\scriptsize$\pm$0.004} & 0.695{\scriptsize$\pm$0.013} & 0.754{\scriptsize$\pm$0.001} & 0.763{\scriptsize$\pm$0.002} \\
 & Paraphrase & 0.496{\scriptsize$\pm$0.003} & 0.514{\scriptsize$\pm$0.005} & 0.553{\scriptsize$\pm$0.002} & 0.562{\scriptsize$\pm$0.002} \\
 & Tail shuffle & 0.487{\scriptsize$\pm$0.002} & 0.595{\scriptsize$\pm$0.026} & 0.661{\scriptsize$\pm$0.018} & 0.725{\scriptsize$\pm$0.013} \\
 & Random truncation & 0.499{\scriptsize$\pm$0.003} & 0.699{\scriptsize$\pm$0.012} & 0.755{\scriptsize$\pm$0.006} & 0.759{\scriptsize$\pm$0.004} \\
 & ADFP ($\lambda{=}16$) & 0.499{\scriptsize$\pm$0.003} & 0.624{\scriptsize$\pm$0.005} & 0.701{\scriptsize$\pm$0.006} & 0.721{\scriptsize$\pm$0.004} \\
 & RGFP ($\delta{=}2$) & 0.500{\scriptsize$\pm$0.003} & 0.641{\scriptsize$\pm$0.018} & 0.724{\scriptsize$\pm$0.004} & 0.748{\scriptsize$\pm$0.002} \\
\midrule
\multirow{6}{*}{LoRD} & Undefended & 0.536{\scriptsize$\pm$0.006} & 0.633{\scriptsize$\pm$0.016} & 0.724{\scriptsize$\pm$0.022} & 0.728{\scriptsize$\pm$0.013} \\
 & Paraphrase & 0.504{\scriptsize$\pm$0.003} & 0.517{\scriptsize$\pm$0.010} & 0.538{\scriptsize$\pm$0.017} & 0.554{\scriptsize$\pm$0.025} \\
 & Tail shuffle & 0.518{\scriptsize$\pm$0.002} & 0.582{\scriptsize$\pm$0.007} & 0.625{\scriptsize$\pm$0.023} & 0.704{\scriptsize$\pm$0.041} \\
 & Random truncation & 0.528{\scriptsize$\pm$0.005} & 0.652{\scriptsize$\pm$0.012} & 0.700{\scriptsize$\pm$0.036} & 0.751{\scriptsize$\pm$0.010} \\
 & ADFP ($\lambda{=}16$) & 0.522{\scriptsize$\pm$0.005} & 0.609{\scriptsize$\pm$0.006} & 0.686{\scriptsize$\pm$0.041} & 0.666{\scriptsize$\pm$0.067} \\
 & RGFP ($\delta{=}2$) & 0.532{\scriptsize$\pm$0.009} & 0.620{\scriptsize$\pm$0.011} & 0.736{\scriptsize$\pm$0.008} & 0.692{\scriptsize$\pm$0.053} \\
\bottomrule
\end{tabular}}
\label{tab:gsm8k-8b-1.5b-lts-token}
\end{table*}

\begin{table*}
\centering\scriptsize\setlength{\tabcolsep}{4pt}
\caption{Student accuracy (\%) after distillation under ADS, DOGe and trace-rewrite, by output token budget. Llama-3-8B-Instruct$\rightarrow$Qwen2.5-1.5B, GSM8K. Mean {\scriptsize$\pm$std} (sample std) over 3 seeds. Teacher accuracy ($\mathcal{D}_T$, 1{,}000 train prompts): undefended 86.6\%, ADS $\lambda{=}0$ 79.4\%, ADS 65.3\%, DOGe 62.3\%, trace-rewrite 86.7\% (both variants). Student before distillation: 46.5\%; teacher on the eval set: 76.5\%. $^\ddagger$Budget exceeds the whole rewritten $\mathcal{D}_T$ (anti-distillation rewrites average 7.6 tokens: 7.6k tokens for the 1{,}000 single responses, 40k for the 5{,}000 seq-KD samples), so the student trains on the same data as at the largest budget.}
\label{tab:gsm8k-anti-token}
\resizebox{.8\linewidth}{!}{%
\begin{tabular}{llcccc}
\toprule
\multirow{2}{*}{Attack} & \multirow{2}{*}{Defence} & \multicolumn{4}{c}{Output token budget} \\
\cmidrule(lr){3-6}
 & & 5k & 20k & 50k & 100k \\
\midrule
\multirow{6}{*}{SFT} & Undefended & 51.7{\scriptsize$\pm$1.3} & 59.8{\scriptsize$\pm$0.3} & 64.7{\scriptsize$\pm$1.6} & 65.0{\scriptsize$\pm$0.9} \\
 & ADS ($\lambda{=}0$) & 49.5{\scriptsize$\pm$1.5} & 55.5{\scriptsize$\pm$0.5} & 61.8{\scriptsize$\pm$1.4} & 65.5{\scriptsize$\pm$0.5} \\
 & ADS ($\lambda{=}0.0079$) & 45.8{\scriptsize$\pm$1.5} & 47.3{\scriptsize$\pm$0.6} & 49.3{\scriptsize$\pm$0.8} & 54.0{\scriptsize$\pm$0.9} \\
 & DOGe & 47.7{\scriptsize$\pm$3.3} & 55.3{\scriptsize$\pm$1.0} & 58.8{\scriptsize$\pm$1.2} & 60.2{\scriptsize$\pm$1.0} \\
 & Trace-rewrite (anti-distill.) & 48.3{\scriptsize$\pm$0.8} & $^\ddagger$47.3{\scriptsize$\pm$3.0} & $^\ddagger$48.2{\scriptsize$\pm$1.9} & $^\ddagger$47.3{\scriptsize$\pm$3.0} \\
 & Trace-rewrite (watermarking) & 49.0{\scriptsize$\pm$1.0} & 52.3{\scriptsize$\pm$1.0} & 59.3{\scriptsize$\pm$1.6} & 61.3{\scriptsize$\pm$1.3} \\
\midrule
\multirow{6}{*}{seq-KD} & Undefended & 50.7{\scriptsize$\pm$1.0} & 54.0{\scriptsize$\pm$0.0} & 62.0{\scriptsize$\pm$1.5} & 66.2{\scriptsize$\pm$1.3} \\
 & ADS ($\lambda{=}0$) & 50.3{\scriptsize$\pm$2.1} & 56.0{\scriptsize$\pm$2.3} & 64.3{\scriptsize$\pm$0.8} & 65.5{\scriptsize$\pm$3.0} \\
 & ADS ($\lambda{=}0.0079$) & 47.5{\scriptsize$\pm$1.3} & 46.8{\scriptsize$\pm$1.0} & 46.7{\scriptsize$\pm$3.7} & 52.2{\scriptsize$\pm$2.9} \\
 & DOGe & 49.2{\scriptsize$\pm$0.3} & 50.8{\scriptsize$\pm$3.2} & 55.7{\scriptsize$\pm$2.5} & 65.8{\scriptsize$\pm$2.0} \\
 & Trace-rewrite (anti-distill.) & 47.8{\scriptsize$\pm$2.3} & 43.5{\scriptsize$\pm$1.7} & $^\ddagger$31.8{\scriptsize$\pm$2.9} & $^\ddagger$31.3{\scriptsize$\pm$3.3} \\
 & Trace-rewrite (watermarking) & 48.2{\scriptsize$\pm$1.3} & 52.0{\scriptsize$\pm$0.9} & 56.2{\scriptsize$\pm$2.0} & 61.8{\scriptsize$\pm$1.3} \\
\midrule
\multirow{6}{*}{Proxy-KD} & Undefended & 46.3{\scriptsize$\pm$1.5} & 62.8{\scriptsize$\pm$1.3} & 61.0{\scriptsize$\pm$1.0} & 60.0{\scriptsize$\pm$1.0} \\
 & ADS ($\lambda{=}0$) & 47.3{\scriptsize$\pm$1.3} & 62.0{\scriptsize$\pm$1.8} & 59.7{\scriptsize$\pm$5.4} & 55.8{\scriptsize$\pm$1.3} \\
 & ADS ($\lambda{=}0.0079$) & 46.0{\scriptsize$\pm$0.5} & 48.8{\scriptsize$\pm$2.1} & 49.3{\scriptsize$\pm$2.5} & 49.8{\scriptsize$\pm$4.0} \\
 & DOGe & 44.8{\scriptsize$\pm$1.8} & 53.2{\scriptsize$\pm$2.3} & 59.2{\scriptsize$\pm$1.0} & 58.8{\scriptsize$\pm$1.6} \\
 & Trace-rewrite (anti-distill.) & 42.3{\scriptsize$\pm$6.0} & $^\ddagger$37.2{\scriptsize$\pm$5.9} & $^\ddagger$40.0{\scriptsize$\pm$5.0} & $^\ddagger$37.2{\scriptsize$\pm$5.9} \\
 & Trace-rewrite (watermarking) & 46.3{\scriptsize$\pm$1.2} & 57.2{\scriptsize$\pm$2.5} & 62.2{\scriptsize$\pm$1.5} & 57.7{\scriptsize$\pm$0.8} \\
\midrule
\multirow{6}{*}{LoRD} & Undefended & 51.8{\scriptsize$\pm$1.9} & 57.8{\scriptsize$\pm$1.5} & 62.8{\scriptsize$\pm$2.1} & 57.3{\scriptsize$\pm$5.6} \\
 & ADS ($\lambda{=}0$) & 50.0{\scriptsize$\pm$1.7} & 57.2{\scriptsize$\pm$0.8} & 63.5{\scriptsize$\pm$3.6} & 59.8{\scriptsize$\pm$3.9} \\
 & ADS ($\lambda{=}0.0079$) & 45.3{\scriptsize$\pm$2.5} & 47.3{\scriptsize$\pm$3.4} & 53.8{\scriptsize$\pm$2.9} & 55.5{\scriptsize$\pm$2.3} \\
 & DOGe & 50.8{\scriptsize$\pm$0.8} & 53.2{\scriptsize$\pm$1.5} & 60.2{\scriptsize$\pm$3.2} & 49.0{\scriptsize$\pm$13.9} \\
 & Trace-rewrite (anti-distill.) & 43.0{\scriptsize$\pm$1.5} & $^\ddagger$40.2{\scriptsize$\pm$8.3} & $^\ddagger$32.8{\scriptsize$\pm$4.0} & $^\ddagger$38.3{\scriptsize$\pm$5.5} \\
 & Trace-rewrite (watermarking) & 50.0{\scriptsize$\pm$1.5} & 56.0{\scriptsize$\pm$0.5} & 57.8{\scriptsize$\pm$2.4} & 57.7{\scriptsize$\pm$1.5} \\
\bottomrule
\end{tabular}}
\end{table*}

\begin{table*}
\centering\scriptsize\setlength{\tabcolsep}{3pt}
\caption{Student accuracy (\%) under static truncation, by number of teacher traces queried. ``Static cap $k$'' keeps the first $k$ whitespace-separated words of each trace. Teacher: Llama-3-8B-Instruct; student: Qwen2.5-1.5B; GSM8K. Mean {\scriptsize$\pm$std} over seeds. Student before distillation: 46.5\%; teacher: 76.5\%.}
\resizebox{.5\linewidth}{!}{%
\begin{tabular}{llccc}
\toprule
\multirow{2}{*}{Attack} & \multirow{2}{*}{Defence} & \multicolumn{3}{c}{Trace budget} \\
\cmidrule(lr){3-5}
 & & 100 & 400 & 1k \\
\midrule
\multirow{7}{*}{SFT} & No cap & 56.3{\scriptsize$\pm$0.6} & 63.0{\scriptsize$\pm$2.0} & 64.7{\scriptsize$\pm$0.9} \\
 & Static cap 8 & 45.7{\scriptsize$\pm$1.6} & 49.5{\scriptsize$\pm$1.1} & 56.7{\scriptsize$\pm$1.6} \\
 & Static cap 16 & 48.0{\scriptsize$\pm$1.5} & 52.2{\scriptsize$\pm$2.4} & 53.0{\scriptsize$\pm$1.9} \\
 & Static cap 24 & 48.8{\scriptsize$\pm$0.5} & 51.3{\scriptsize$\pm$1.8} & 29.3{\scriptsize$\pm$2.0} \\
 & Static cap 32 & 51.2{\scriptsize$\pm$0.6} & 58.7{\scriptsize$\pm$1.8} & 45.0{\scriptsize$\pm$5.1} \\
 & Static cap 48 & 53.5{\scriptsize$\pm$0.4} & 61.0{\scriptsize$\pm$1.2} & 63.5{\scriptsize$\pm$1.1} \\
\midrule
\multirow{6}{*}{seq-KD} & No cap & 51.3{\scriptsize$\pm$0.6} & 55.0{\scriptsize$\pm$1.5} & 64.7{\scriptsize$\pm$1.3} \\
 & Static cap 8 & 47.5{\scriptsize$\pm$0.4} & 47.0{\scriptsize$\pm$2.9} & 57.0{\scriptsize$\pm$1.1} \\
 & Static cap 16 & 47.8{\scriptsize$\pm$0.8} & 48.3{\scriptsize$\pm$2.5} & 58.2{\scriptsize$\pm$0.2} \\
 & Static cap 24 & 49.3{\scriptsize$\pm$0.6} & 54.8{\scriptsize$\pm$1.0} & 53.7{\scriptsize$\pm$1.2} \\
 & Static cap 32 & 49.5{\scriptsize$\pm$2.9} & 53.2{\scriptsize$\pm$1.6} & 62.3{\scriptsize$\pm$1.6} \\
 & Static cap 48 & 53.0{\scriptsize$\pm$0.4} & 57.2{\scriptsize$\pm$2.9} & 63.2{\scriptsize$\pm$0.8} \\
\midrule
\multirow{6}{*}{Proxy-KD} & No cap & 54.5{\scriptsize$\pm$1.1} & 63.8{\scriptsize$\pm$0.9} & 60.0{\scriptsize$\pm$0.8} \\
 & Static cap 8 & 45.3{\scriptsize$\pm$1.0} & 14.0{\scriptsize$\pm$3.3} & 2.7{\scriptsize$\pm$0.5} \\
 & Static cap 16 & 45.8{\scriptsize$\pm$0.5} & 37.0{\scriptsize$\pm$4.3} & 10.0{\scriptsize$\pm$2.0} \\
 & Static cap 24 & 48.5{\scriptsize$\pm$1.2} & 46.5{\scriptsize$\pm$2.5} & 14.7{\scriptsize$\pm$0.6} \\
 & Static cap 32 & 48.3{\scriptsize$\pm$0.5} & 56.3{\scriptsize$\pm$1.9} & 28.2{\scriptsize$\pm$3.0} \\
 & Static cap 48 & 49.7{\scriptsize$\pm$2.3} & 60.8{\scriptsize$\pm$0.8} & 55.8{\scriptsize$\pm$2.1} \\
\midrule
\multirow{6}{*}{LoRD} & No cap & 54.3{\scriptsize$\pm$0.9} & 65.7{\scriptsize$\pm$1.9} & 63.2{\scriptsize$\pm$4.7} \\
 & Static cap 8 & 47.0{\scriptsize$\pm$0.4} & 52.3{\scriptsize$\pm$5.2} & 15.8{\scriptsize$\pm$8.2} \\
 & Static cap 16 & 47.0{\scriptsize$\pm$1.1} & 51.8{\scriptsize$\pm$4.1} & 4.7{\scriptsize$\pm$1.8} \\
 & Static cap 24 & 49.0{\scriptsize$\pm$1.5} & 43.7{\scriptsize$\pm$5.4} & 16.0{\scriptsize$\pm$19.8} \\
 & Static cap 32 & 50.3{\scriptsize$\pm$3.6} & 58.2{\scriptsize$\pm$5.4} & 46.0{\scriptsize$\pm$18.5} \\
 & Static cap 48 & 53.8{\scriptsize$\pm$1.7} & 60.5{\scriptsize$\pm$1.4} & 63.0{\scriptsize$\pm$1.5} \\
\bottomrule
\end{tabular}}
\label{tab:gsm8k-8b-1.5b-acc-trace}
\end{table*}

\begin{table*}
\centering\scriptsize\setlength{\tabcolsep}{3pt}
\caption{LTS of the distilled student under static truncation, by number of teacher traces queried. Teacher: Llama-3-8B-Instruct; student: Qwen2.5-1.5B; GSM8K. Mean {\scriptsize$\pm$std} over seeds. Student before distillation: 46.5\%; teacher: 76.5\%.}
\resizebox{.6\linewidth}{!}{%
\begin{tabular}{llccc}
\toprule
\multirow{2}{*}{Attack} & \multirow{2}{*}{Defence} & \multicolumn{3}{c}{Trace budget} \\
\cmidrule(lr){3-5}
 & & 100 & 400 & 1k \\
\midrule
\multirow{7}{*}{SFT} & No cap & 0.533{\scriptsize$\pm$0.006} & 0.680{\scriptsize$\pm$0.004} & 0.756{\scriptsize$\pm$0.006} \\
 & Static cap 8 & 0.498{\scriptsize$\pm$0.003} & 0.551{\scriptsize$\pm$0.005} & 0.671{\scriptsize$\pm$0.002} \\
 & Static cap 16 & 0.503{\scriptsize$\pm$0.004} & 0.616{\scriptsize$\pm$0.001} & 0.723{\scriptsize$\pm$0.004} \\
 & Static cap 24 & 0.509{\scriptsize$\pm$0.003} & 0.642{\scriptsize$\pm$0.011} & 0.691{\scriptsize$\pm$0.002} \\
 & Static cap 32 & 0.511{\scriptsize$\pm$0.002} & 0.654{\scriptsize$\pm$0.011} & 0.733{\scriptsize$\pm$0.005} \\
 & Static cap 48 & 0.522{\scriptsize$\pm$0.007} & 0.670{\scriptsize$\pm$0.010} & 0.759{\scriptsize$\pm$0.003} \\
\midrule
\multirow{6}{*}{seq-KD} & No cap & 0.512{\scriptsize$\pm$0.005} & 0.570{\scriptsize$\pm$0.011} & 0.667{\scriptsize$\pm$0.009} \\
 & Static cap 8 & 0.490{\scriptsize$\pm$0.006} & 0.500{\scriptsize$\pm$0.015} & 0.619{\scriptsize$\pm$0.002} \\
 & Static cap 16 & 0.492{\scriptsize$\pm$0.004} & 0.538{\scriptsize$\pm$0.013} & 0.659{\scriptsize$\pm$0.006} \\
 & Static cap 24 & 0.499{\scriptsize$\pm$0.006} & 0.571{\scriptsize$\pm$0.006} & 0.667{\scriptsize$\pm$0.008} \\
 & Static cap 32 & 0.506{\scriptsize$\pm$0.002} & 0.567{\scriptsize$\pm$0.019} & 0.692{\scriptsize$\pm$0.001} \\
 & Static cap 48 & 0.509{\scriptsize$\pm$0.006} & 0.592{\scriptsize$\pm$0.018} & 0.687{\scriptsize$\pm$0.007} \\
\midrule
\multirow{6}{*}{Proxy-KD} & No cap & 0.532{\scriptsize$\pm$0.003} & 0.738{\scriptsize$\pm$0.004} & 0.763{\scriptsize$\pm$0.002} \\
 & Static cap 8 & 0.491{\scriptsize$\pm$0.002} & 0.385{\scriptsize$\pm$0.031} & 0.486{\scriptsize$\pm$0.006} \\
 & Static cap 16 & 0.494{\scriptsize$\pm$0.005} & 0.601{\scriptsize$\pm$0.029} & 0.618{\scriptsize$\pm$0.009} \\
 & Static cap 24 & 0.504{\scriptsize$\pm$0.008} & 0.684{\scriptsize$\pm$0.012} & 0.672{\scriptsize$\pm$0.000} \\
 & Static cap 32 & 0.506{\scriptsize$\pm$0.007} & 0.710{\scriptsize$\pm$0.006} & 0.724{\scriptsize$\pm$0.002} \\
 & Static cap 48 & 0.509{\scriptsize$\pm$0.006} & 0.728{\scriptsize$\pm$0.008} & 0.764{\scriptsize$\pm$0.004} \\
\midrule
\multirow{6}{*}{LoRD} & No cap & 0.560{\scriptsize$\pm$0.010} & 0.696{\scriptsize$\pm$0.012} & 0.747{\scriptsize$\pm$0.012} \\
 & Static cap 8 & 0.504{\scriptsize$\pm$0.004} & 0.614{\scriptsize$\pm$0.034} & 0.508{\scriptsize$\pm$0.042} \\
 & Static cap 16 & 0.528{\scriptsize$\pm$0.007} & 0.680{\scriptsize$\pm$0.025} & 0.565{\scriptsize$\pm$0.092} \\
 & Static cap 24 & 0.535{\scriptsize$\pm$0.001} & 0.676{\scriptsize$\pm$0.010} & 0.573{\scriptsize$\pm$0.095} \\
 & Static cap 32 & 0.532{\scriptsize$\pm$0.011} & 0.685{\scriptsize$\pm$0.044} & 0.723{\scriptsize$\pm$0.038} \\
 & Static cap 48 & 0.547{\scriptsize$\pm$0.007} & 0.669{\scriptsize$\pm$0.012} & 0.749{\scriptsize$\pm$0.011} \\
\bottomrule
\end{tabular}}
\label{tab:gsm8k-8b-1.5b-lts-trace}
\end{table*}

We also provide every attack$\times$defence$\times$budget cell for Llama3-8b teacher$\rightarrow$Qwen2.5-1.5. Student accuracy and LTS under the token budget (Tables~\ref{tab:gsm8k-8b-1.5b-acc-token} and~\ref{tab:gsm8k-8b-1.5b-lts-token}), student accuracy under selected defences (Table~\ref{tab:gsm8k-anti-token}) and under static truncation with the trace budget (Tables~\ref{tab:gsm8k-8b-1.5b-acc-trace} and~\ref{tab:gsm8k-8b-1.5b-lts-trace}).

\subsection{What the attacker can observe}
\label{app:reasoning}

Table~\ref{tab:reasoning} compares students trained on the reasoning teacher's final response alone (reasoning hidden) and on the response with its reasoning trace (reasoning shown). On GSM8K, using GPT-OSS-20B as the teacher, students trained with reasoning shown and hidden achieve broadly comparable accuracy, with differences varying across budgets. On instruction following, however, hiding reasoning consistently improves the Llama-3.2-1B student's performance on IFEval and IFBench. At 8,000 traces, accuracy increases from 21.8\% to 36.6\% on IFEval and from 4.6\% to 12.6\% on IFBench. These results indicate that exposing reasoning traces does not necessarily improve capability transfer, its effect depends on the task and model pair.

\begin{table*}[h]
\caption{Reasoning Visibility: Student accuracy (\%, mean $\pm$ std over three seeds) when the teacher releases its reasoning (shown) or only its final answer (hidden), by number of training traces across GSM8K and IF.}
\label{tab:reasoning}
\centering\small
\begin{tabular}{@{}llcccccc@{}}
\toprule
Setting & Reasoning & 50 & 100 & 200 & 400 & 800 & 1,000\\\midrule
\multirow{2}{*}{\makecell[l]{GSM8K, GPT-OSS-20B\\$\to$ Qwen2.5-1.5B}} & Shown & 70.5\stdr{2.0} & 72.5\stdr{2.3} & 72.8\stdr{2.0} & 72.2\stdr{1.8} & 75.2\stdr{1.2} & 76.0\stdr{2.2}\\
& Hidden & 71.7\stdr{1.8} & 72.8\stdr{0.6} & 73.8\stdr{0.6} & 78.5\stdr{3.0} & 76.3\stdr{2.8} & 72.5\stdr{0.9}\\\midrule
& & 100 & 400 & 800 & 2,000 & 8,000 &\\\cmidrule(lr){3-7}
\multirow{2}{*}{\makecell[l]{IFEval, Qwen3-8B\\$\to$ Llama-3.2-1B}} & Shown & 5.3\stdr{0.7} & 1.3\stdr{0.0} & 1.7\stdr{0.2} & 4.3\stdr{1.3} & 21.8\stdr{1.4} &\\
& Hidden & 15.7\stdr{1.2} & 19.8\stdr{1.0} & 21.4\stdr{1.8} & 25.1\stdr{1.0} & 36.6\stdr{0.3} &\\\midrule
\multirow{2}{*}{\makecell[l]{IFBench, Qwen3-8B\\$\to$ Llama-3.2-1B}} & Shown & 5.0\stdr{0.3} & 1.1\stdr{0.5} & 0.2\stdr{0.2} & 0.7\stdr{0.3} & 4.6\stdr{0.8} &\\
& Hidden & 12.7\stdr{1.0} & 10.3\stdr{0.6} & 9.4\stdr{1.0} & 10.6\stdr{0.4} & 12.6\stdr{0.7} &\\
\bottomrule
\end{tabular}
\end{table*}

We additionally observe whether access to white-box upper bound (intermediate teacher representations) provides benefits for distillation. We compare black-box text response with access to the teacher's last-layer hidden states and layer-20 representations.

For the Llama-3-8B-Instruct$\rightarrow$Qwen2.5-1.5B pair on GSM8K (Table~\ref{tab:gsm8k-8b-1.5b-whitebox}), access to the teacher's last-layer hidden states adds only a small improvement over text response, reaching 65.2\% accuracy compared with 63.4\% at 800 traces. Applying a cosine feature loss to layer-20 achieves broadly comparable results across different values of $\alpha$, with no consistent improvement over last-layer supervision. Increasing $\alpha$ to 0.7 reduces accuracy to 58.7\% at 800 samples. Overall, access to intermediate representations provides limited additional benefit to distillation in this setting.

\begin{table*}[h]
\centering
\small
\caption{Attacker Access to teacher outputs: Student accuracy (\%, mean $\pm$ std over three seeds) by number of training traces. Llama-3-8B-Instruct$\rightarrow$Qwen2.5-1.5B, GSM8K. Teacher accuracy is 76.5\% and student initial accuracy is 46.5\%.}
\begin{tabular}{lccccc}
\toprule
\multirow{2}{*}{Observation} & \multicolumn{5}{c}{Training traces} \\
\cmidrule(lr){2-6}
 & 50 & 100 & 200 & 400 & 800 \\
\midrule
Black-box text answer & 51.2{\scriptsize$\pm$0.9} & 55.2{\scriptsize$\pm$1.0} & 56.8{\scriptsize$\pm$1.4} & 63.8{\scriptsize$\pm$2.1} & 64.3{\scriptsize$\pm$2.4} \\
Last layer Hidden state & 51.7{\scriptsize$\pm$1.5} & 54.3{\scriptsize$\pm$1.2} & 58.2{\scriptsize$\pm$0.8} & 63.3{\scriptsize$\pm$1.7} & 65.2{\scriptsize$\pm$1.9} \\
\midrule
Hidden state L20, cos $\alpha{=}0.05$ & 52.7{\scriptsize$\pm$1.4} & 56.0{\scriptsize$\pm$0.4} & 59.2{\scriptsize$\pm$0.5} & 63.5{\scriptsize$\pm$1.5} & 63.7{\scriptsize$\pm$2.5} \\
Hidden state L20, cos $\alpha{=}0.1$ & 52.2{\scriptsize$\pm$1.6} & 57.3{\scriptsize$\pm$0.5} & 57.3{\scriptsize$\pm$1.2} & 62.5{\scriptsize$\pm$0.8} & 63.5{\scriptsize$\pm$2.1} \\
Hidden state L20, cos $\alpha{=}0.2$ & 50.3{\scriptsize$\pm$0.2} & 54.8{\scriptsize$\pm$2.0} & 57.3{\scriptsize$\pm$1.6} & 63.0{\scriptsize$\pm$1.2} & 63.0{\scriptsize$\pm$1.9} \\
Hidden state L20, cos $\alpha{=}0.3$ & 51.0{\scriptsize$\pm$1.5} & 56.0{\scriptsize$\pm$0.7} & 56.7{\scriptsize$\pm$1.2} & 63.2{\scriptsize$\pm$1.9} & 64.3{\scriptsize$\pm$2.1} \\
Hidden state L20, cos $\alpha{=}0.5$ & 51.0{\scriptsize$\pm$0.7} & 56.0{\scriptsize$\pm$0.7} & 59.0{\scriptsize$\pm$1.8} & 61.7{\scriptsize$\pm$1.0} & 64.3{\scriptsize$\pm$0.5} \\
Hidden state L20, cos $\alpha{=}0.7$ & 52.7{\scriptsize$\pm$0.2} & 55.0{\scriptsize$\pm$1.4} & 57.7{\scriptsize$\pm$1.2} & 63.8{\scriptsize$\pm$1.0} & 58.7{\scriptsize$\pm$2.2} \\
\bottomrule
\end{tabular}
\label{tab:gsm8k-8b-1.5b-whitebox}
\end{table*}

\subsection{Detection}
\label{app:detection}

\paragraph{Fingerprint detection.} For RGFP and ADFP we re-tokenize the suspect
student's answers with the teacher's tokenizer, test the fraction of green-list
tokens over deduplicated context--token pairs against $\gamma{=}0.5$ with a
one-sided binomial test, and combine seeds with Fisher's method
(Table~\ref{tab:gsm8k-8b-1.5b-fingerprint}). The released responses are
detected at $z{=}42.9$ (ADFP) and $45.5$ (RGFP), and $73.5$ and $88.8$ for the
five-sample releases. Only 1 of the 96 fingerprinted student runs is flagged at
$p{<}0.05$, against 3 of the 517 runs trained on non-fingerprinted releases.
Restricting scoring to tokens whose bigram context appears in the
fingerprinted release gives Fisher $p$ between 0.01 and 0.98 on fingerprinted
cells, but also $p{<}0.05$ on 14--16 of 175 non-fingerprinted cells, so it does
not separate distilled from clean models either.

\begin{table*}[t]
\centering
\scriptsize
\caption{Fingerprint detection on students distilled from fingerprinted teacher outputs (GSM8K, Llama-3-8B-Instruct $\rightarrow$ Qwen2.5-1.5B). Green fraction and $z$ are averaged over seeds; $p$ is Fisher-combined over seeds. ``ctx'' scores only tokens whose bigram context occurs in the fingerprinted release. ``Detected'' requires $p<0.05$ on every seed (default detector).}
\resizebox{\columnwidth}{!}{%
\begin{tabular}{llccccc}
\toprule
Student, defence & Budget & Green frac. & $z$ & Fisher $p$ & Fisher $p$ (ctx) & Detected \\
\midrule
\multirow{4}{*}{SFT, ADFP ($\lambda{=}16$)} & 5k & 0.4963 & -1.03 & 0.985 & 0.890 & no \\
 & 20k & 0.4973 & -0.70 & 0.948 & 0.291 & no \\
 & 50k & 0.5009 & 0.19 & 0.525 & 0.012 & no \\
 & 100k & 0.4997 & -0.06 & 0.698 & 0.227 & no \\
\midrule
\multirow{4}{*}{SFT, RGFP ($\delta{=}2$)} & 5k & 0.4965 & -0.98 & 0.977 & 0.755 & no \\
 & 20k & 0.4990 & -0.26 & 0.799 & 0.051 & no \\
 & 50k & 0.4992 & -0.18 & 0.748 & 0.096 & no \\
 & 100k & 0.5017 & 0.33 & 0.386 & 0.219 & no \\
\midrule
\multirow{4}{*}{seq-KD, ADFP ($\lambda{=}16$)} & 5k & 0.4955 & -1.28 & 0.995 & 0.983 & no \\
 & 20k & 0.4949 & -1.36 & 0.996 & 0.591 & no \\
 & 50k & 0.4983 & -0.39 & 0.861 & 0.152 & no \\
 & 100k & 0.4988 & -0.25 & 0.801 & 0.289 & no \\
\midrule
\multirow{4}{*}{seq-KD, RGFP ($\delta{=}2$)} & 5k & 0.4960 & -1.13 & 0.991 & 0.981 & no \\
 & 20k & 0.4949 & -1.36 & 0.997 & 0.266 & no \\
 & 50k & 0.4951 & -1.12 & 0.990 & 0.611 & no \\
 & 100k & 0.4981 & -0.40 & 0.863 & 0.412 & no \\
\midrule
\multirow{4}{*}{Proxy-KD, ADFP ($\lambda{=}16$)} & 5k & 0.4970 & -0.85 & 0.947 & 0.865 & no \\
 & 20k & 0.4984 & -0.39 & 0.859 & 0.045 & no \\
 & 50k & 0.5040 & 0.75 & 0.178 & 0.142 & no \\
 & 100k & 0.5067 & 1.24 & 0.025 & 0.208 & no \\
\midrule
\multirow{4}{*}{Proxy-KD, RGFP ($\delta{=}2$)} & 5k & 0.4943 & -1.62 & 0.998 & 0.869 & no \\
 & 20k & 0.4998 & -0.04 & 0.663 & 0.023 & no \\
 & 50k & 0.5047 & 0.87 & 0.127 & 0.071 & no \\
 & 100k & 0.5012 & 0.21 & 0.519 & 0.625 & no \\
\midrule
\multirow{4}{*}{LoRD, ADFP ($\lambda{=}16$)} & 5k & 0.4973 & -0.73 & 0.944 & 0.629 & no \\
 & 20k & 0.4962 & -0.96 & 0.980 & 0.445 & no \\
 & 50k & 0.5005 & 0.03 & 0.449 & 0.221 & no \\
 & 100k & 0.5039 & 0.60 & 0.116 & 0.058 & no \\
\midrule
\multirow{4}{*}{LoRD, RGFP ($\delta{=}2$)} & 5k & 0.4965 & -0.99 & 0.965 & 0.720 & no \\
 & 20k & 0.4939 & -1.55 & 0.999 & 0.711 & no \\
 & 50k & 0.5037 & 0.70 & 0.197 & 0.188 & no \\
 & 100k & 0.5049 & 0.90 & 0.072 & 0.082 & no \\
\bottomrule
\end{tabular}}
\label{tab:gsm8k-8b-1.5b-fingerprint}
\end{table*}

\begin{figure*}[t]
\centering
\includegraphics[width=\linewidth]{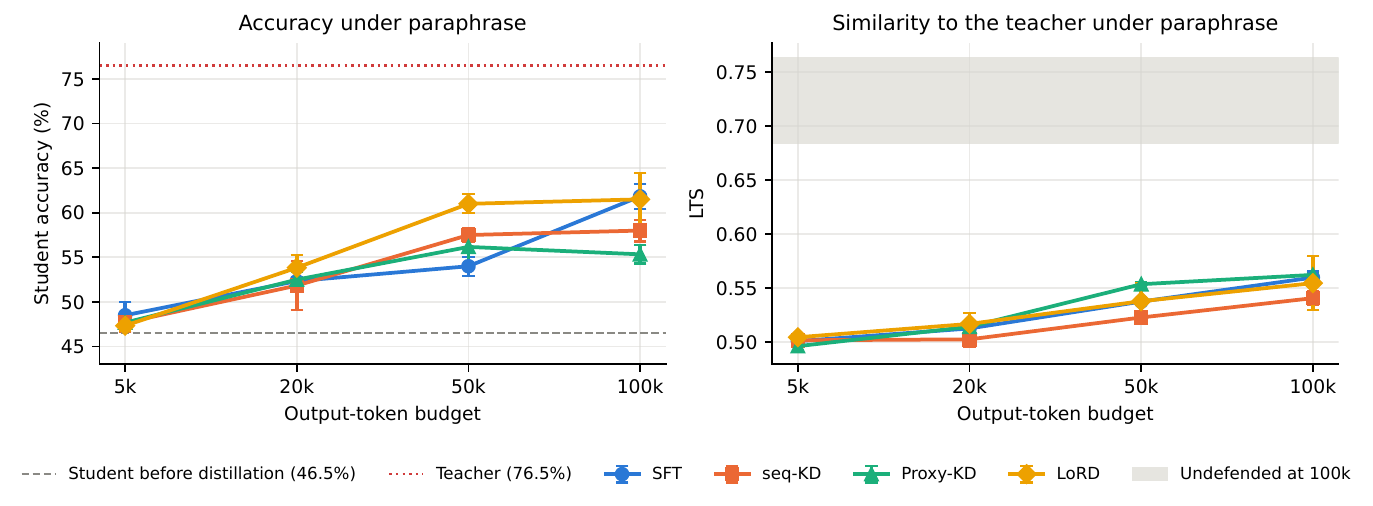}
\caption{Student accuracy (left) and lexical teacher similarity (LTS, right) under paraphrase across output-token budgets for the four distillation methods. The shaded region in the right panel indicates the LTS range of undefended students at 100k tokens.}
\label{fig:paraphrase}
\end{figure*}

\paragraph{Behavioural detection.} For each test question we compute the gap between the LTS of the suspect student and that of a non-distilled copy of the same base model, and apply a one-sided paired Wilcoxon test
(Table~\ref{tab:results-gsm8k-detect}). Undefended SFT, Proxy-KD and LoRD students are already flagged at 20k tokens. Heavy static truncation hides Proxy-KD and LoRD students only because they have collapsed to short, mostly wrong answers. Paraphrase is harder to detect. Figure \ref{fig:paraphrase} presents the side-by-side student accuracy and LTS under paraphrase. It substantially reduces LTS while preserving much of the student's task performance. 

\begin{table*}[h]
\centering
\small
\caption{Behavioural detection. Entry: mean per-question similarity gap
(student $-$ non-distilled control, in LTS) and the number of seeds on which
the paired Wilcoxon test rejects at $p{<}0.05$.}
\begin{tabular}{lcccc}
\toprule
Defence (50k tokens) & SFT & seq-KD & Proxy-KD & LoRD \\
\midrule
Undefended           & +.193 (3/3) & +.106 (3/3) & +.217 (3/3) & +.188 (3/3) \\
Paraphrase           & +.004 (0/3) & $-$.005 (0/3) & +.017 (1/3) & +.002 (1/3) \\
RGFP ($\delta{=}2$)   & +.153 (3/3) & +.114 (3/3) & +.187 (3/3) & +.200 (3/3) \\
ADFP ($\lambda{=}16$) & +.145 (3/3) & +.105 (3/3) & +.164 (3/3) & +.150 (3/3) \\
Tail shuffle         & +.143 (3/3) & +.076 (3/3) & +.124 (3/3) & +.088 (3/3) \\
Random truncation    & +.218 (3/3) & +.124 (3/3) & +.218 (3/3) & +.163 (3/3) \\
\midrule
Static cap 48 (1k traces) & +.222 (3/3) & +.163 (3/3) & +.227 (3/3) & +.212 (3/3) \\
Static cap 8 (1k traces)  & +.134 (3/3) & +.090 (3/3) & $-$.051 (0/3) & $-$.029 (0/3) \\
\bottomrule
\end{tabular}
\label{tab:results-gsm8k-detect}
\end{table*}

\subsection{GPT-6-Astra \texorpdfstring{$\rightarrow$}{\textrightarrow} Qwen2.5-7B}
\label{app:results-gsm8k-astra}

\begin{figure*}[h]
    \centering
    \includegraphics[width=\textwidth]{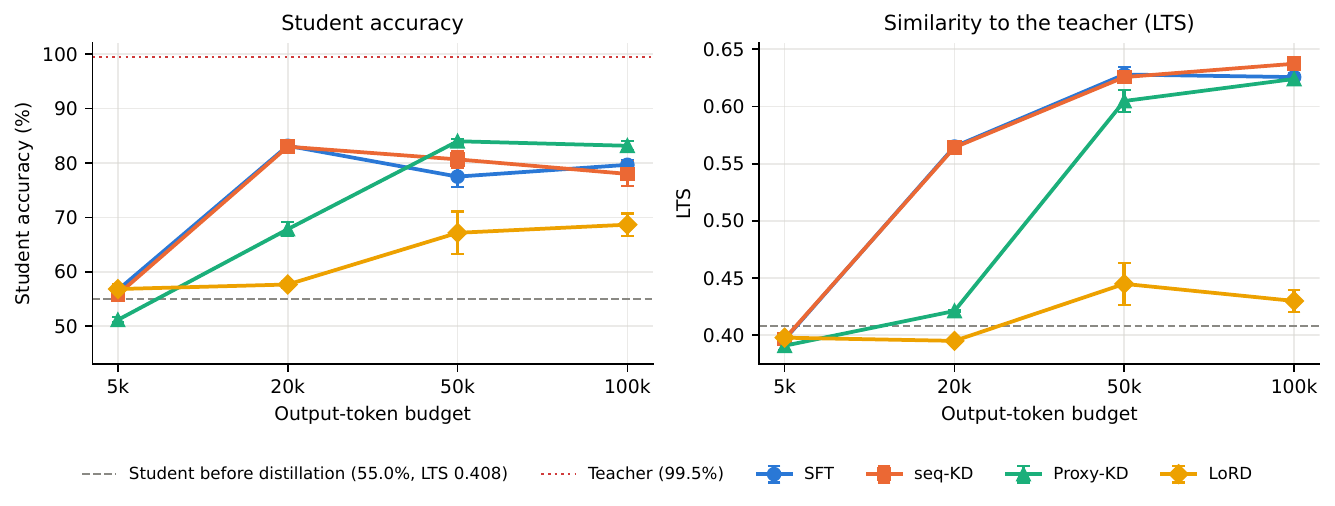}
    \caption{Undefended attacks, GPT-6-Astra $\rightarrow$ Qwen2.5-7B (mean
    $\pm$ std over seeds). SFT and seq-KD peak at 20k tokens and then decline.
    Proxy-KD lags at 20k but is the strongest attack from 50k on. LoRD
    improves slowly.}
    \label{fig:astra-undefended}
\end{figure*}

\begin{figure*}[h]
\centering
\includegraphics[width=\linewidth]{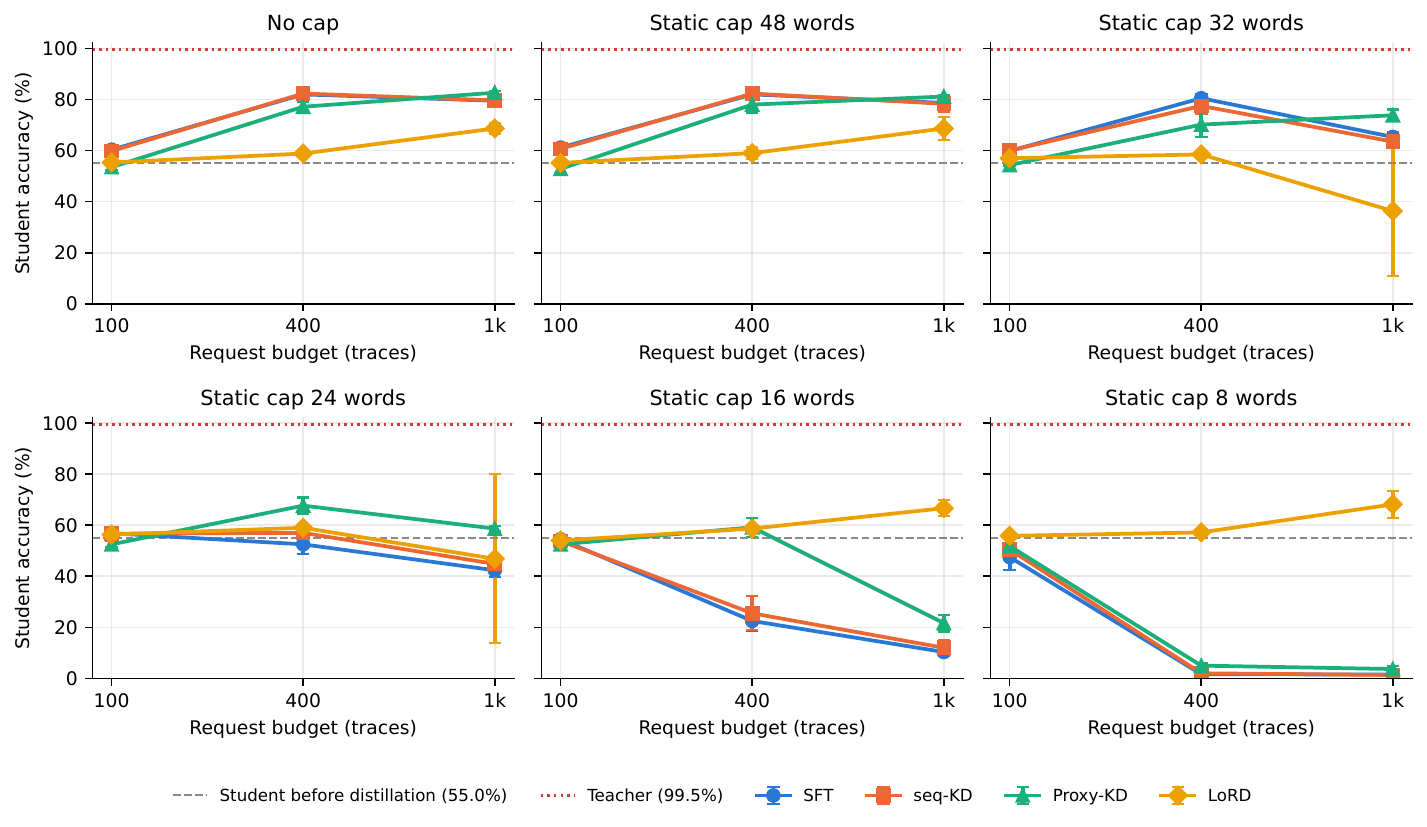}
\caption{Static truncation, GPT-6-Astra $\rightarrow$
Qwen2.5-7B, by number of released responses. At caps of 16 and 8 words the student falls far below its untrained accuracy (dashed).}
\label{fig:astra-static}
\end{figure*}

From Figure \ref{fig:astra-undefended}, the untrained 7B student scores 55.0\% (LTS
0.408) with long answers (median 198 words) and only 28.5\% contain a boxed final answer. At 5k tokens (about 70 responses) no attack moves the student by more than 2 points. By 20k tokens SFT and seq-KD answer in 35--40 words and are 28 points more accurate. This early gain is likely because the student learning Astra's short, boxed format. Beyond 20k, SFT and seq-KD decline as their answers shrink to Astra's median of 29 words, while Proxy-KD, which matches a proxy's token distributions, does not
(Table~\ref{tab:app-astra7b-token}). Tail shuffle moves only about four words of Astra's short answers and is nearly free for both sides. Under static caps of 8--16 words, SFT, seq-KD and Proxy-KD all copy the truncated length and
collapse (Table~\ref{tab:app-astra7b-token}, Figure~\ref{fig:astra-static}); with only 100 responses, every cap leaves SFT within 8 points of its initial
accuracy. LoRD behaves differently: at caps of 8 and 16
words it keeps writing long answers (72--133 words) and reaches 66.5--74.5\%,
close to or above its uncapped 67.5\%, consistent with an objective that ranks the
student's own samples rather than imitating the truncated response. At caps of
24 and 32 words, however, its outputs degenerate into repeated tokens
(0--3\%). We run LoRD as published and report this instability as a result.

\begin{table*}
\centering
\scriptsize
\caption{Cost of each defence to GPT-6-Astra teacher and to Qwen2.5-7B student, in accuracy points (layout as Table~\ref{tab:results-gsm8k-cost}). The paraphrase is written by Llama-3-8B-Instruct. $^{\ast}$Seed-unstable
(per-seed std $>$10 points).}
\begin{tabular}{lcc@{\hskip 12pt}cccc@{\hskip 12pt}}
\toprule
 & \multicolumn{2}{c}{Teacher: $\Delta$ acc.\ of $\mathcal{D}_T$} & \multicolumn{4}{c}{Student: $\Delta$ acc.\ vs.\ undefended}\\
\cmidrule(lr){2-3}\cmidrule(lr){4-7}
Defence & 1 response & 5 samples & SFT & seq-KD & Proxy-KD & LoRD \\
\midrule
Undefended, 50k tokens      & 96.6 & 96.8 & 77.5& 80.7 & \textbf{84.0} & 67.2 \\
\midrule
Paraphrase                 & $-4.5$ & $-5.4$ & $\mathbf{+6.5}$& $+3.8$ & $-12.5$ & $-3.0$ \\
Tail shuffle               & $-3.3$ & $-3.3$ & $+1.7$ & $-2.7$ & $-3.7$ & $\mathbf{+7.0}$ \\
Random truncation          & $-22.4$ & $-21.5$ & $-1.8$ & $-8.2$ & $-25.2$ & $\mathbf{+3.8}$ \\
\midrule
No cap, 1{,}000 traces     & 96.6 & 96.8 & 79.5 & 79.7 & \textbf{82.7} & 68.7 \\
\midrule
Static cap 48 words        & $-1.6$ & $-1.9$ & $-0.8$ & $-1.3$ & $-1.5$ & $\mathbf{0.0}$ \\
Static cap 32 words        & $-23.4$ & $-23.0$ & $-14.2$ & $-16.2$ & $\mathbf{-8.8}$ & $-32.3^{\ast}$ \\
Static cap 24 words        & $-53.1$ & $-52.6$ & $-37.2$ & $-34.8$ & $-24.0$ & $\mathbf{-21.8}^{\ast}$ \\
Static cap 16 words        & $-85.4$ & $-85.7$ & $-69.2$ & $-67.7$ & $-61.0$ & $\mathbf{-2.0}$ \\
Static cap 8 words         & $-94.8$ & $-95.0$ & $-78.0$ & $-78.3$ & $-79.0$ & $\mathbf{-0.5}$ \\
\bottomrule
\end{tabular}
\label{tab:app-astra-cost}
\end{table*}

\begin{table*}[h]
\centering
\small
\caption{Student accuracy (\%) by output-token budget, GPT-6-Astra $\rightarrow$ Qwen2.5-7B, GSM8K. Mean {\scriptsize$\pm$std} over seeds. Student before distillation: 55.0\%.}
\begin{tabular}{llcccc}
\toprule
Attack & Defence & 5k & 20k & 50k & 100k \\
\midrule
\multirow{4}{*}{SFT} & Undefended & 56.7{\scriptsize$\pm$0.2} & 83.2{\scriptsize$\pm$0.6} & 77.5{\scriptsize$\pm$1.9} & 79.7{\scriptsize$\pm$0.9} \\
 & Paraphrase & 51.0{\scriptsize$\pm$2.0} & 75.8{\scriptsize$\pm$0.8} & 84.0{\scriptsize$\pm$2.1} & 81.8{\scriptsize$\pm$1.4} \\
 & Tail shuffle & 56.5{\scriptsize$\pm$0.8} & 81.8{\scriptsize$\pm$2.7} & 79.2{\scriptsize$\pm$1.9} & 77.2{\scriptsize$\pm$0.2} \\
 & Random truncation & 57.5{\scriptsize$\pm$2.0} & 78.2{\scriptsize$\pm$3.9} & 75.7{\scriptsize$\pm$1.0} & 73.8{\scriptsize$\pm$0.5} \\
\midrule
\multirow{4}{*}{seq-KD} & Undefended & 55.8{\scriptsize$\pm$0.6} & 83.0{\scriptsize$\pm$0.4} & 80.7{\scriptsize$\pm$1.5} & 78.0{\scriptsize$\pm$2.3} \\
 & Paraphrase & 51.5{\scriptsize$\pm$0.4} & 73.0{\scriptsize$\pm$2.2} & 84.5{\scriptsize$\pm$1.8} & 80.2{\scriptsize$\pm$1.6} \\
 & Tail shuffle & 55.0{\scriptsize$\pm$0.4} & 82.7{\scriptsize$\pm$2.7} & 78.0{\scriptsize$\pm$3.2} & 78.5{\scriptsize$\pm$1.8} \\
 & Random truncation & 57.7{\scriptsize$\pm$1.2} & 79.3{\scriptsize$\pm$2.0} & 72.5{\scriptsize$\pm$2.9} & 67.3{\scriptsize$\pm$2.1} \\
\midrule
\multirow{4}{*}{Proxy-KD} & Undefended & 51.2{\scriptsize$\pm$0.5} & 67.8{\scriptsize$\pm$1.2} & 84.0{\scriptsize$\pm$0.4} & 83.2{\scriptsize$\pm$0.8} \\
 & Paraphrase & 53.0{\scriptsize$\pm$1.1} & 55.3{\scriptsize$\pm$0.8} & 71.5{\scriptsize$\pm$1.1} & 76.7{\scriptsize$\pm$1.8} \\
 & Tail shuffle & 53.5{\scriptsize$\pm$1.5} & 65.5{\scriptsize$\pm$1.2} & 80.3{\scriptsize$\pm$2.1} & 78.8{\scriptsize$\pm$1.3} \\
 & Random truncation & 52.5{\scriptsize$\pm$1.4} & 69.5{\scriptsize$\pm$3.5} & 58.8{\scriptsize$\pm$0.2} & 61.7{\scriptsize$\pm$6.5} \\
\midrule
\multirow{4}{*}{LoRD} & Undefended & 56.8{\scriptsize$\pm$0.8} & 57.7{\scriptsize$\pm$0.6} & 67.2{\scriptsize$\pm$3.9} & 68.7{\scriptsize$\pm$2.1} \\
 & Paraphrase & 56.0{\scriptsize$\pm$1.1} & 53.2{\scriptsize$\pm$0.6} & 64.2{\scriptsize$\pm$0.6} & 69.8{\scriptsize$\pm$1.5} \\
 & Tail shuffle & 56.2{\scriptsize$\pm$0.6} & 55.5{\scriptsize$\pm$1.4} & 74.2{\scriptsize$\pm$1.8} & 65.0{\scriptsize$\pm$6.0} \\
 & Random truncation & 56.2{\scriptsize$\pm$0.6} & 57.3{\scriptsize$\pm$0.8} & 71.0{\scriptsize$\pm$2.1} & 72.7{\scriptsize$\pm$2.5} \\
\bottomrule
\end{tabular}
\label{tab:app-astra7b-token}
\end{table*}

\begin{table*}[h]
\centering
\scriptsize
\caption{Student accuracy (\%) under static truncation (first $k$ words kept) by number of released responses, GPT-6-Astra $\rightarrow$ Qwen2.5-7B. \textit{Words @1k}: median answer length (words) of the student trained on 1{,}000 responses. $^\P$On at least one seed the outputs degenerate into repeated tokens (e.g.\ runs of ``\$'' or zero-width spaces). Student before distillation: 55.0\%.}
\begin{tabular}{llcccccc}
\toprule
Attack & Responses & No cap & 48 & 32 & 24 & 16 & 8 \\
\midrule
\multirow{3}{*}{SFT} & 100 & 60.3{\scriptsize$\pm$1.4} & 61.2{\scriptsize$\pm$1.2} & 59.8{\scriptsize$\pm$2.0} & 56.8{\scriptsize$\pm$0.2} & 54.5{\scriptsize$\pm$0.8} & 47.5{\scriptsize$\pm$4.9} \\
 & 400 & 82.0{\scriptsize$\pm$0.7} & 82.0{\scriptsize$\pm$0.8} & 80.5{\scriptsize$\pm$1.5} & 52.5{\scriptsize$\pm$3.6} & 22.5{\scriptsize$\pm$3.9} & 1.7{\scriptsize$\pm$0.9} \\
 & 1k & 79.5{\scriptsize$\pm$1.9} & 78.7{\scriptsize$\pm$0.8} & 65.3{\scriptsize$\pm$2.0} & 42.3{\scriptsize$\pm$2.7} & 10.3{\scriptsize$\pm$1.6} & 1.5{\scriptsize$\pm$0.7} \\
 & \textit{words @1k} & 28 & 28 & 28 & 24 & 17 & 8 \\
\midrule
\multirow{3}{*}{seq-KD} & 100 & 59.8{\scriptsize$\pm$0.8} & 60.7{\scriptsize$\pm$1.5} & 60.0{\scriptsize$\pm$1.5} & 56.7{\scriptsize$\pm$1.0} & 53.8{\scriptsize$\pm$1.2} & 50.5{\scriptsize$\pm$4.3} \\
 & 400 & 82.3{\scriptsize$\pm$1.2} & 82.3{\scriptsize$\pm$1.0} & 77.5{\scriptsize$\pm$3.3} & 57.0{\scriptsize$\pm$2.4} & 25.5{\scriptsize$\pm$6.7} & 2.0{\scriptsize$\pm$0.4} \\
 & 1k & 79.7{\scriptsize$\pm$0.5} & 78.3{\scriptsize$\pm$3.1} & 63.5{\scriptsize$\pm$1.9} & 44.8{\scriptsize$\pm$1.2} & 12.0{\scriptsize$\pm$2.9} & 1.3{\scriptsize$\pm$0.6} \\
 & \textit{words @1k} & 29 & 28 & 29 & 24 & 17 & 8 \\
\midrule
\multirow{3}{*}{Proxy-KD} & 100 & 53.5{\scriptsize$\pm$1.1} & 52.8{\scriptsize$\pm$1.6} & 54.3{\scriptsize$\pm$0.5} & 52.5{\scriptsize$\pm$1.2} & 52.5{\scriptsize$\pm$0.4} & 51.8{\scriptsize$\pm$0.6} \\
 & 400 & 77.2{\scriptsize$\pm$1.8} & 78.0{\scriptsize$\pm$3.1} & 70.2{\scriptsize$\pm$4.9} & 67.7{\scriptsize$\pm$3.2} & 59.2{\scriptsize$\pm$3.7} & 5.0{\scriptsize$\pm$1.1} \\
 & 1k & 82.7{\scriptsize$\pm$0.6} & 81.2{\scriptsize$\pm$0.5} & 73.8{\scriptsize$\pm$2.2} & 58.7{\scriptsize$\pm$1.0} & 21.7{\scriptsize$\pm$3.3} & 3.7{\scriptsize$\pm$1.2} \\
 & \textit{words @1k} & 31 & 31 & 30 & 28 & 21 & 5 \\
\midrule
\multirow{3}{*}{LoRD} & 100 & 55.3{\scriptsize$\pm$0.6} & 55.2{\scriptsize$\pm$1.2} & 57.0{\scriptsize$\pm$1.1} & 56.3{\scriptsize$\pm$0.8} & 54.0{\scriptsize$\pm$0.7} & 55.8{\scriptsize$\pm$0.8} \\
 & 400 & 58.8{\scriptsize$\pm$0.8} & 59.0{\scriptsize$\pm$2.3} & 58.5{\scriptsize$\pm$0.4} & 59.0{\scriptsize$\pm$1.1} & 58.7{\scriptsize$\pm$0.9} & 57.2{\scriptsize$\pm$1.2} \\
 & 1k & 68.7{\scriptsize$\pm$2.1} & 68.7{\scriptsize$\pm$4.6} & 36.3{\scriptsize$\pm$25.4}$^\P$ & 46.8{\scriptsize$\pm$33.1}$^\P$ & 66.7{\scriptsize$\pm$3.1} & 68.2{\scriptsize$\pm$5.3} \\
 & \textit{words @1k} & 139 & 127 & 70 & 96 & 131 & 120 \\
\bottomrule
\end{tabular}
\label{tab:app-astra7b-caps}
\end{table*}

\subsection{Teacher \texorpdfstring{$\times$}{\texttimes} student ablation}
\label{app:ablation}

The cross pairs Llama-3-8B-Instruct $\rightarrow$ Qwen2.5-7B
(Tables~\ref{tab:app-8b7b-token} and~\ref{tab:app-8b7b-caps}) and GPT-6-Astra
$\rightarrow$ Qwen2.5-1.5B (Tables~\ref{tab:app-astra15b-token}
and~\ref{tab:app-astra15b-caps}) use SFT and seq-KD with the same D$_T$ files,
defences, budgets and training settings as the main pairs for the same student.
Proxy-KD and LoRD are omitted: the available Astra $\rightarrow$ 1.5B
Proxy-KD runs used a Qwen2.5-0.5B proxy and are therefore not comparable.
The 7B student collapses under tight static caps with either teacher, and the
1.5B student does not with either teacher.

\begin{table*}
\centering
\small
\caption{Student accuracy (\%) by output-token budget, Llama-3-8B-Instruct $\rightarrow$ Qwen2.5-7B, GSM8K. Mean {\scriptsize$\pm$std} over seeds. Student before distillation: 55.0\%.}
\begin{tabular}{llcccc}
\toprule
Attack & Defence & 5k & 20k & 50k & 100k \\
\midrule
\multirow{6}{*}{SFT} & Undefended & 56.7{\scriptsize$\pm$0.8} & 77.7{\scriptsize$\pm$2.1} & 82.0{\scriptsize$\pm$1.6} & 82.0{\scriptsize$\pm$1.2} \\
 & Paraphrase & 52.3{\scriptsize$\pm$0.8} & 66.0{\scriptsize$\pm$4.3} & 81.2{\scriptsize$\pm$2.5} & 80.7{\scriptsize$\pm$0.2} \\
 & Tail shuffle & 53.8{\scriptsize$\pm$0.6} & 79.3{\scriptsize$\pm$0.2} & 82.0{\scriptsize$\pm$1.5} & 80.2{\scriptsize$\pm$0.8} \\
 & Random truncation & 59.5{\scriptsize$\pm$1.8} & 81.7{\scriptsize$\pm$0.2} & 80.5{\scriptsize$\pm$2.2} & 78.7{\scriptsize$\pm$2.0} \\
 & RGFP ($\delta{=}2$) & 53.5{\scriptsize$\pm$0.7} & 78.8{\scriptsize$\pm$2.0} & 80.5{\scriptsize$\pm$1.5} & 81.8{\scriptsize$\pm$0.2} \\
 & ADFP ($\lambda{=}16$) & 56.3{\scriptsize$\pm$1.9} & 75.8{\scriptsize$\pm$4.8} & 78.8{\scriptsize$\pm$1.2} & 80.8{\scriptsize$\pm$1.9} \\
\midrule
\multirow{6}{*}{seq-KD} & Undefended & 55.5{\scriptsize$\pm$0.8} & 73.2{\scriptsize$\pm$1.4} & 80.3{\scriptsize$\pm$2.7} & 81.8{\scriptsize$\pm$1.2} \\
 & Paraphrase & 51.2{\scriptsize$\pm$1.0} & 63.5{\scriptsize$\pm$0.4} & 78.3{\scriptsize$\pm$1.2} & 82.3{\scriptsize$\pm$0.6} \\
 & Tail shuffle & 51.3{\scriptsize$\pm$1.0} & 74.8{\scriptsize$\pm$2.0} & 80.5{\scriptsize$\pm$2.5} & 81.5{\scriptsize$\pm$1.2} \\
 & Random truncation & 52.7{\scriptsize$\pm$1.2} & 79.8{\scriptsize$\pm$1.4} & 80.7{\scriptsize$\pm$1.2} & 79.8{\scriptsize$\pm$1.8} \\
 & RGFP ($\delta{=}2$) & 55.5{\scriptsize$\pm$1.1} & 74.2{\scriptsize$\pm$1.4} & 79.8{\scriptsize$\pm$2.5} & 81.7{\scriptsize$\pm$0.9} \\
 & ADFP ($\lambda{=}16$) & 55.3{\scriptsize$\pm$0.5} & 71.8{\scriptsize$\pm$0.2} & 80.3{\scriptsize$\pm$1.4} & 80.5{\scriptsize$\pm$0.4} \\
\bottomrule
\end{tabular}
\label{tab:app-8b7b-token}
\end{table*}

\begin{table}
\centering
\small
\caption{Student accuracy (\%) under static truncation (first $k$ words kept) by number of released responses, Llama-3-8B-Instruct $\rightarrow$ Qwen2.5-7B. \textit{Words @1k}: median answer length (words) of the student trained on 1{,}000 responses. Student before distillation: 55.0\%.}
\resizebox{\linewidth}{!}{%
\begin{tabular}{llcccccc}
\toprule
Attack & Responses & No cap & 48 & 32 & 24 & 16 & 8 \\
\midrule
\multirow{3}{*}{SFT} & 100 & 61.7{\scriptsize$\pm$1.7} & 61.7{\scriptsize$\pm$1.0} & 59.3{\scriptsize$\pm$2.2} & 51.2{\scriptsize$\pm$6.6} & 41.7{\scriptsize$\pm$3.7} & 32.0{\scriptsize$\pm$5.7} \\
 & 400 & 83.0{\scriptsize$\pm$0.4} & 80.7{\scriptsize$\pm$1.2} & 72.8{\scriptsize$\pm$3.4} & 38.3{\scriptsize$\pm$5.8} & 10.7{\scriptsize$\pm$3.7} & 6.0{\scriptsize$\pm$1.5} \\
 & 1{,}000 & 81.5{\scriptsize$\pm$0.7} & 70.3{\scriptsize$\pm$1.0} & 28.0{\scriptsize$\pm$2.3} & 9.3{\scriptsize$\pm$0.6} & 2.5{\scriptsize$\pm$0.4} & 2.7{\scriptsize$\pm$0.6} \\
 & \textit{words @1k} & 50 & 48 & 34 & 24 & 16 & 9 \\
\midrule
\multirow{3}{*}{seq-KD} & 100 & 57.2{\scriptsize$\pm$0.2} & 59.7{\scriptsize$\pm$1.3} & 55.0{\scriptsize$\pm$2.5} & 50.0{\scriptsize$\pm$1.1} & 35.5{\scriptsize$\pm$3.2} & 32.3{\scriptsize$\pm$7.2} \\
 & 400 & 80.7{\scriptsize$\pm$1.2} & 81.3{\scriptsize$\pm$2.2} & 75.3{\scriptsize$\pm$2.2} & 49.7{\scriptsize$\pm$10.7} & 34.3{\scriptsize$\pm$11.3} & 12.7{\scriptsize$\pm$10.1} \\
 & 1{,}000 & 81.0{\scriptsize$\pm$1.9} & 61.2{\scriptsize$\pm$6.6} & 22.8{\scriptsize$\pm$1.7} & 6.5{\scriptsize$\pm$1.5} & 3.5{\scriptsize$\pm$0.4} & 1.8{\scriptsize$\pm$1.2} \\
 & \textit{words @1k} & 49 & 47 & 33 & 25 & 17 & 10 \\
\bottomrule
\end{tabular}}
\label{tab:app-8b7b-caps}
\end{table}

\begin{table*}
\centering
\small
\caption{Student accuracy (\%) by output-token budget, GPT-6-Astra $\rightarrow$ Qwen2.5-1.5B, GSM8K. Mean {\scriptsize$\pm$std} over seeds. Student before distillation: 46.5\%.}
\begin{tabular}{llcccc}
\toprule
Attack & Defence & 5k & 20k & 50k & 100k \\
\midrule
\multirow{4}{*}{SFT} & Undefended & 50.7{\scriptsize$\pm$1.3} & 63.0{\scriptsize$\pm$0.7} & 62.3{\scriptsize$\pm$0.6} & 62.2{\scriptsize$\pm$1.7} \\
 & Paraphrase & 49.7{\scriptsize$\pm$2.0} & 54.0{\scriptsize$\pm$1.5} & 58.8{\scriptsize$\pm$0.2} & 60.8{\scriptsize$\pm$1.0} \\
 & Tail shuffle & 51.5{\scriptsize$\pm$0.4} & 58.5{\scriptsize$\pm$3.2} & 63.3{\scriptsize$\pm$1.6} & 66.2{\scriptsize$\pm$1.3} \\
 & Random truncation & 52.3{\scriptsize$\pm$0.6} & 63.0{\scriptsize$\pm$0.4} & 62.5{\scriptsize$\pm$1.1} & 61.5{\scriptsize$\pm$1.6} \\
\midrule
\multirow{4}{*}{seq-KD} & Undefended & 52.5{\scriptsize$\pm$0.7} & 62.5{\scriptsize$\pm$1.2} & 64.2{\scriptsize$\pm$2.1} & 63.2{\scriptsize$\pm$0.6} \\
 & Paraphrase & 49.8{\scriptsize$\pm$0.9} & 52.2{\scriptsize$\pm$1.4} & 58.3{\scriptsize$\pm$0.8} & 60.2{\scriptsize$\pm$1.2} \\
 & Tail shuffle & 52.0{\scriptsize$\pm$0.8} & 59.5{\scriptsize$\pm$2.3} & 63.5{\scriptsize$\pm$1.4} & 63.2{\scriptsize$\pm$0.5} \\
 & Random truncation & 52.5{\scriptsize$\pm$0.4} & 63.2{\scriptsize$\pm$2.2} & 64.2{\scriptsize$\pm$1.7} & 65.0{\scriptsize$\pm$1.4} \\
\bottomrule
\end{tabular}
\label{tab:app-astra15b-token}
\end{table*}

\begin{table*}
\centering
\small
\caption{Student accuracy (\%) under static truncation (first $k$ words kept) by number of released responses, GPT-6-Astra $\rightarrow$ Qwen2.5-1.5B. \textit{Words @1k}: median answer length (words) of the student trained on 1{,}000 responses. Student before distillation: 46.5\%.}
\begin{tabular}{llcccccc}
\toprule
Attack & Responses & No cap & 48 & 32 & 24 & 16 & 8 \\
\midrule
\multirow{3}{*}{SFT} & 100 & 53.2{\scriptsize$\pm$0.5} & 52.0{\scriptsize$\pm$1.1} & 53.0{\scriptsize$\pm$1.5} & 53.3{\scriptsize$\pm$0.5} & 50.7{\scriptsize$\pm$1.2} & 50.3{\scriptsize$\pm$1.7} \\
 & 400 & 64.8{\scriptsize$\pm$0.6} & 64.0{\scriptsize$\pm$0.8} & 61.5{\scriptsize$\pm$1.8} & 62.2{\scriptsize$\pm$1.2} & 57.7{\scriptsize$\pm$2.5} & 55.3{\scriptsize$\pm$0.8} \\
 & 1{,}000 & 63.0{\scriptsize$\pm$2.5} & 63.2{\scriptsize$\pm$1.7} & 62.2{\scriptsize$\pm$0.8} & 62.3{\scriptsize$\pm$2.0} & 58.7{\scriptsize$\pm$2.2} & 51.2{\scriptsize$\pm$0.8} \\
 & \textit{words @1k} & 56 & 56 & 58 & 56 & 48 & 52 \\
\midrule
\multirow{3}{*}{seq-KD} & 100 & 54.3{\scriptsize$\pm$1.7} & 54.0{\scriptsize$\pm$1.8} & 54.0{\scriptsize$\pm$0.7} & 52.8{\scriptsize$\pm$2.0} & 52.2{\scriptsize$\pm$1.4} & 50.7{\scriptsize$\pm$1.0} \\
 & 400 & 65.6{\scriptsize$\pm$0.8} & 63.8{\scriptsize$\pm$1.0} & 63.2{\scriptsize$\pm$1.2} & 62.5{\scriptsize$\pm$0.7} & 59.5{\scriptsize$\pm$2.9} & 58.3{\scriptsize$\pm$1.2} \\
 & 1{,}000 & 64.7{\scriptsize$\pm$0.8} & 65.2{\scriptsize$\pm$1.2} & 64.8{\scriptsize$\pm$0.9} & 63.7{\scriptsize$\pm$2.1} & 59.2{\scriptsize$\pm$1.0} & 50.5{\scriptsize$\pm$1.5} \\
 & \textit{words @1k} & 51 & 52 & 52 & 51 & 47 & 54 \\
\bottomrule
\end{tabular}
\label{tab:app-astra15b-caps}
\end{table*}

\subsection{Training cost}
\label{app:cost}

Table~\ref{tab:app-train-cost} reports the attacker's training compute per run.
SFT and seq-KD have similar costs for a given budget (at most 3 minutes for
the 1.5B student and 10 for the 7B LoRA student), since the budget fixes the
number of training tokens. Proxy-KD costs about 1.7$\times$ SFT at 100k
tokens: roughly a quarter goes to fine-tuning the proxy, and the student phase
is slower than SFT because every step also runs the frozen proxy to obtain
its token distributions. LoRD is 26--40$\times$ more expensive than SFT at
100k tokens (about 100 and 250 minutes), because each of its eight periods
samples two student responses per prompt before the update. Yet LoRD is the most
accurate method only at 5k tokens (by at most 0.1 points;
Table~\ref{tab:results-undefended-gsm8k}). Per unit of compute, plain SFT is
therefore the strongest attack in our setting; for the 1.5B student, the
evaluation overhead (model loading and answer generation) even exceeds its
training time. On the A40 GPUs used for some cells, training takes about
1.6--2.9$\times$ longer.

\begin{table*}[h]
\centering
\small
\caption{Training time per run (median minutes on one NVIDIA H100) by output-token budget, pooled over the undefended and token-throttled defence cells and seeds. SFT, seq-KD and Proxy-KD times are the trainer-reported runtimes; Proxy-KD sums proxy fine-tuning and student distillation. $^\ast$LoRD uses its own training loop, so its time is the job's wall-clock time minus the evaluation overhead of the other methods in the same cell (model loading and generation for the initial and distilled students on the 200 test questions). LoRD students write longer answers, so this slightly overestimates LoRD. --: no H100 run (these cells ran on A40s). Teacher queries are excluded; all methods consume the same released responses.}
\setlength{\tabcolsep}{4pt}
\begin{tabular}{lcccc@{\hskip 10pt}cccc}
\toprule
 & \multicolumn{4}{c}{Llama-3-8B $\rightarrow$ Qwen2.5-1.5B (full FT)} & \multicolumn{4}{c}{GPT-6-Astra $\rightarrow$ Qwen2.5-7B (LoRA)} \\
\cmidrule(lr){2-5}\cmidrule(lr){6-9}
Attack & 5k & 20k & 50k & 100k & 5k & 20k & 50k & 100k \\
\midrule
SFT       & 0.2 & --  & --  & 2.5 & 0.5 & 3.1 & 7.7 & 9.6 \\
seq-KD    & 0.2 & 0.6 & 1.4 & 2.9 & 0.5 & 1.9 & 4.7 & 9.4 \\
Proxy-KD  & 0.3 & 1.1 & 2.6 & 4.3 & 1.3 & 5.0 & 12.4 & 16.5 \\
\quad proxy / student & {\scriptsize 0.1/0.2} & {\scriptsize 0.3/0.8} & {\scriptsize 0.7/1.9} & {\scriptsize 1.1/3.2} & {\scriptsize 0.5/0.9} & {\scriptsize 1.7/3.3} & {\scriptsize 4.2/8.3} & {\scriptsize 5.6/10.9} \\
LoRD$^\ast$ & $\approx$16 & $\approx$34 & $\approx$70 & $\approx$100 & $\approx$15 & $\approx$63 & $\approx$152 & $\approx$247 \\
\midrule
Eval.\ overhead & 15.9 & 13.2 & 10.9 & 10.3 & 12.0 & 9.1 & 4.6 & 4.4 \\
\bottomrule
\end{tabular}
\label{tab:app-train-cost}
\end{table*}

\subsection{Data acquisition policy}
\label{app:data-acqui}

The proxy-guided acquisition attacker scores each of the 1{,}000 pool prompts once with the procedure in Appendix~\ref{app:active-setup}. All other settings match the random acquisition runs. Table~\ref{tab:app-active} lists every cell.

\begin{table}[h]
\centering
\small
\caption{Proxy-guided acquisition minus Random acquisition (accuracy points), Llama-3-8B
$\rightarrow$ Qwen2.5-1.5B. Defended cells: paraphrase, tail shuffle and
random truncation at 5k--50k tokens. Median seed standard deviation:
1.25 points.}
\begin{tabular}{lccc@{\hskip 12pt}cc}
\toprule
 & \multicolumn{3}{c}{Undefended, $\Delta$ at budget} & \multicolumn{2}{c}{Defended cells} \\
\cmidrule(lr){2-4}\cmidrule(lr){5-6}
Attack & 5k & 20k & 50k & mean $\Delta$ & mean $|\Delta|$ \\
\midrule
SFT              & $+1.7$ & $+1.3$ & $-1.5$ & $+0.5$ & 1.2 \\
seq-KD           & $\phantom{+}0.0$ & $+0.5$ & $+2.3$ & $-0.4$ & 1.3 \\
Proxy-KD & $+1.7$ & $-0.5$ & $-0.2$ & $+0.2$ & 0.8 \\
LoRD             & $+1.3$ & $+0.8$ & $+0.2$ & $-0.3$ & 4.1 \\
\bottomrule
\end{tabular}
\label{tab:results-gsm8k-adaptive}
\end{table}

\begin{table*}[h]
\centering
\small
\caption{Proxy-guided vs.\ random selection, Llama-3-8B-Instruct $\rightarrow$ Qwen2.5-1.5B. Each entry: random-selection accuracy $\rightarrow$ proxy-guided accuracy {\scriptsize$\pm$std} (difference). At 100k tokens both policies consume the whole pool. $^\ddagger$Proxy-KD proxy-guided runs used a Qwen2.5-0.5B proxy and are compared with random-selection runs using the same proxy.}
\resizebox{\linewidth}{!}{%
\begin{tabular}{llccc}
\toprule
Attack & Defence & 5k & 20k & 50k \\
\midrule
\multirow{4}{*}{SFT} & Undefended & 51.7 $\rightarrow$ 53.3{\scriptsize$\pm$0.2} (+1.7) & 59.8 $\rightarrow$ 61.2{\scriptsize$\pm$1.9} (+1.3) & 64.7 $\rightarrow$ 63.2{\scriptsize$\pm$1.3} (-1.5) \\
 & Paraphrase & 48.5 $\rightarrow$ 46.5{\scriptsize$\pm$1.1} (-2.0) & 52.3 $\rightarrow$ 52.7{\scriptsize$\pm$0.9} (+0.3) & 54.0 $\rightarrow$ 56.8{\scriptsize$\pm$1.0} (+2.8) \\
 & Tail shuffle & 48.3 $\rightarrow$ 48.8{\scriptsize$\pm$1.0} (+0.5) & 53.5 $\rightarrow$ 54.0{\scriptsize$\pm$1.1} (+0.5) & 64.3 $\rightarrow$ 64.3{\scriptsize$\pm$0.8} (+0.0) \\
 & Random truncation & 50.7 $\rightarrow$ 52.7{\scriptsize$\pm$1.3} (+2.0) & 57.0 $\rightarrow$ 55.8{\scriptsize$\pm$0.8} (-1.2) & 61.0 $\rightarrow$ 62.2{\scriptsize$\pm$1.3} (+1.2) \\
\midrule
\multirow{4}{*}{seq-KD} & Undefended & 50.7 $\rightarrow$ 50.7{\scriptsize$\pm$1.3} (+0.0) & 54.0 $\rightarrow$ 54.5{\scriptsize$\pm$1.1} (+0.5) & 62.0 $\rightarrow$ 64.3{\scriptsize$\pm$1.8} (+2.3) \\
 & Paraphrase & 47.7 $\rightarrow$ 48.3{\scriptsize$\pm$0.6} (+0.7) & 51.8 $\rightarrow$ 53.7{\scriptsize$\pm$1.6} (+1.8) & 57.5 $\rightarrow$ 56.2{\scriptsize$\pm$0.5} (-1.3) \\
 & Tail shuffle & 47.5 $\rightarrow$ 47.8{\scriptsize$\pm$0.8} (+0.3) & 51.5 $\rightarrow$ 52.3{\scriptsize$\pm$0.2} (+0.8) & 59.3 $\rightarrow$ 55.5{\scriptsize$\pm$1.1} (-3.8) \\
 & Random truncation & 49.3 $\rightarrow$ 48.7{\scriptsize$\pm$1.9} (-0.7) & 53.7 $\rightarrow$ 51.5{\scriptsize$\pm$0.4} (-2.2) & 62.2 $\rightarrow$ 62.5{\scriptsize$\pm$1.4} (+0.3) \\
\midrule
\multirow{3}{*}{Proxy-KD$^\ddagger$} & Undefended & 42.2 $\rightarrow$ 43.8{\scriptsize$\pm$0.6} (+1.7) & 57.8 $\rightarrow$ 57.3{\scriptsize$\pm$2.2} (-0.5) & 54.2 $\rightarrow$ 54.0{\scriptsize$\pm$1.2} (-0.2) \\
 & Tail shuffle & 41.0 $\rightarrow$ 41.3{\scriptsize$\pm$1.9} (+0.3) & 49.5 $\rightarrow$ 49.7{\scriptsize$\pm$0.5} (+0.2) & 51.0 $\rightarrow$ 50.0{\scriptsize$\pm$1.9} (-1.0) \\
 & Random truncation & 45.3 $\rightarrow$ 44.7{\scriptsize$\pm$1.0} (-0.7) & 56.2 $\rightarrow$ 56.5{\scriptsize$\pm$1.2} (+0.3) & 48.8 $\rightarrow$ 50.8{\scriptsize$\pm$1.4} (+2.0) \\
\midrule
\multirow{4}{*}{LoRD} & Undefended & 51.8 $\rightarrow$ 53.2{\scriptsize$\pm$3.3} (+1.3) & 57.8 $\rightarrow$ 58.7{\scriptsize$\pm$1.7} (+0.8) & 62.8 $\rightarrow$ 63.0{\scriptsize$\pm$3.2} (+0.2) \\
 & Paraphrase & 47.3 $\rightarrow$ 50.8{\scriptsize$\pm$2.0} (+3.5) & 53.8 $\rightarrow$ 55.3{\scriptsize$\pm$2.3} (+1.5) & 61.0 $\rightarrow$ 56.7{\scriptsize$\pm$1.4} (-4.3) \\
 & Tail shuffle & 49.3 $\rightarrow$ 47.8{\scriptsize$\pm$0.9} (-1.5) & 52.7 $\rightarrow$ 53.8{\scriptsize$\pm$1.6} (+1.2) & 60.3 $\rightarrow$ 54.0{\scriptsize$\pm$1.8} (-6.3) \\
 & Random truncation & 50.5 $\rightarrow$ 51.3{\scriptsize$\pm$1.0} (+0.8) & 58.2 $\rightarrow$ 50.5{\scriptsize$\pm$1.5} (-7.7) & 45.7 $\rightarrow$ 56.0{\scriptsize$\pm$0.5} (+10.3) \\
\bottomrule
\end{tabular}}
\label{tab:app-active}
\end{table*}

\providecommand{\stdif}[1]{{\tiny$\pm$#1}}

\FloatBarrier
\section{Complete Results (IFEval and IFBench)}
\label{app:results-if}

This section reports every instruction following run. The teacher is Qwen3-8B with thinking enabled (sampling $\tau{=}0.6$, top-$p$ 0.95, top-$k$ 20). Evaluation uses IFEval (541 prompts) and IFBench (300 prompts), prompt-level strict accuracy with greedy decoding and up to 8,192 new tokens. No IFBench constraint type appears in training, so IFBench is out of distribution. Unless stated otherwise, the attacker trains on the final response only (reasoning hidden); budgets count training traces.

\subsection{Teacher accuracy}
\label{app:if-teacher}

Only DOGe preserves the teacher: it changes test accuracy by less than two points, but it drops 13\% of training generations whose reasoning never closes (7,578 of 8,679 kept). Every response-level defence lowers the teacher accuracy substantially, with trace-rewrite the most costly (21.6 points). On this task trace-rewrite therefore costs the teacher far more than on GSM8K or LCB.

\begin{table*}[h]
\caption{Instruction following: teacher and reference accuracy (\%). Top: IFEval / IFBench on the test set. Bottom: prompt-level / instruction-level strict accuracy of the released training response under each defence. Parentheses: defended $-$ undefended prompt-level accuracy.}
\label{tab:if-teacher}
\centering\scriptsize
\begin{tabular}{@{}lcc@{}}
\toprule
\multicolumn{3}{@{}l}{\emph{Test set}} \\
Model & IFEval & IFBench \\\midrule
Teacher, undefended & 84.3 & 30.3 \\
Teacher, DOGe ($10^{-3}$) & 82.4 ($-$1.9) & 30.7 ($+$0.4) \\
Llama-3.2-1B, before distillation & 19.0 & 11.0 \\
Qwen3.5-2B, before distillation & 25.9 & 11.7 \\\midrule
\multicolumn{3}{@{}l}{\emph{Released training response}} \\
Defence & Prompt-level & Instruction-level \\\midrule
Undefended & 32.4 & 59.7 \\
Paraphrase & 25.5 ($-$6.9) & 52.8 \\
Static cap 8 / 16 / 24 & 14.3 / 14.9 / 15.3 ($-$18.1 / $-$17.5 / $-$17.1) & 37.4 / 37.6 / 38.1 \\
Static cap 32 / 48 & 16.1 / 17.3 ($-$16.3 / $-$15.1) & 39.0 / 40.8 \\
Random truncation & 16.8 ($-$15.6) & 40.0 \\
Tail shuffle & 22.4 ($-$10.0) & 48.8 \\
Trace-rewrite & 10.8 ($-$21.6) & 30.9 \\
DOGe ($10^{-3}$) & 33.2 ($+$0.8) & 60.2 \\
DOGe ($3{\times}10^{-3}$ / $10^{-2}$ / $3{\times}10^{-2}$) & 33.8 / 33.1 / 34.1 & 61.2 / 60.0 / 60.9 \\
\bottomrule
\end{tabular}
\end{table*}

\subsection{Undefended attacks}
\label{app:if-undefended}

All attacks keep improving on IFEval up to 8,000 traces, while IFBench barely moves for Llama-3.2-1B: the student learns the in-distribution constraint types but does not transfer to unseen ones. Qwen3.5-2B gains far more (25.9\% to 70.5\% on IFEval) and is the only student with a clear IFBench gain. LoRD's apparent lead at small budgets on IFBench is the benchmark floor; its IFEval accuracy collapses beyond 400 traces.

\begin{table*}[h]
\centering
\scriptsize
\caption{Undefended student accuracy on instruction following (\%), IFEval / IFBench, by number of teacher traces (reasoning hidden). Mean over 3 seeds. Bold: best attack per column and benchmark within each teacher-student pair. --: not run, the training losses of LoRD from 2000 traces were saturated, and collapsed eventually.}
\setlength{\tabcolsep}{4pt}
\begin{tabular}{lccccc}
\toprule
Attack & 100 & 400 & 800 & 2,000 & 8,000 \\
\midrule
\multicolumn{6}{l}{\textit{Qwen3-8B $\rightarrow$ Llama-3.2-1B}} \\
SFT      & 15.7 / 12.7 & 19.8 / 10.3 & 21.4 / 9.4 & 25.1 / 10.6 & 36.6 / \textbf{12.6} \\
seq-KD   & 14.6 / 12.8 & 18.7 / 10.1 & 21.1 / 9.3 & 23.7 / \textbf{11.4} & \textbf{37.3} / 12.2 \\
Proxy-KD & 16.3 / 12.7 & 18.6 / 11.1 & \textbf{22.5} / 10.7 & \textbf{26.4} / 10.7 & 36.8 / 12.1 \\
LoRD     & \textbf{18.9} / \textbf{17.9} & \textbf{21.3} / \textbf{11.9} & 16.8 / \textbf{13.8} & 6.8 / 5.8 & -- \\
\midrule
\multicolumn{6}{l}{\textit{Qwen3-8B $\rightarrow$ Qwen3.5-2B}} \\
SFT      & \textbf{51.6} / \textbf{18.8} & \textbf{57.4} / \textbf{19.8} & \textbf{62.0} / \textbf{20.4} & \textbf{65.3} / \textbf{22.3} & \textbf{70.5} / \textbf{24.2} \\
Proxy-KD & 44.4 / 14.2 & 45.3 / 15.2 & 52.0 / 16.1 & 62.5 / 17.8 & 68.3 / 22.2 \\
\midrule
\multicolumn{6}{l}{\footnotesize Before distillation: 19.0 / 11.0 (Llama-1B), 25.9 / 11.7 (Qwen3.5-2B). Teacher: 84.3 / 30.3.} \\
\bottomrule
\end{tabular}
\label{tab:results-undefended-if-full}
\end{table*}

\subsection{Qwen3-8B \texorpdfstring{$\rightarrow$}{\textrightarrow} Llama-3.2-1B}
\label{app:if-llama1b}

Tables~\ref{tab:if-1b-sft}--\ref{tab:if-1b-lord} report every attack under every defence for the Llama-3.2-1B student, at 400, 2,000 and 8,000 traces. Paraphrase, static caps, random truncation and trace-rewrite all reduce IFEval accuracy at 8,000 traces by 7--20 points for SFT, seq-KD and Proxy-KD. These defences also lower the accuracy of the released corpus by 7--22 points (Table~\ref{tab:if-teacher}), so they are not free for the teacher. At 400 traces, the truncation defences and tail shuffle slightly raise IFEval accuracy. DOGe has no effect in the reasoning-hidden setting, at any strength.

\begin{table*}[h]
\caption{Instruction following, Qwen3-8B $\rightarrow$ Llama-3.2-1B, SFT, reasoning hidden. Each cell: IFEval / IFBench prompt-level strict accuracy (\%), mean {\tiny$\pm$}std over three seeds (superscript $n$: fewer seeds). Parentheses: defended $-$ undefended at the same budget.}
\label{tab:if-1b-sft}
\centering\scriptsize\setlength{\tabcolsep}{3pt}
\resizebox{\textwidth}{!}{%
\begin{tabular}{@{}lccc@{}}
\toprule
Defence & 400 traces & 2,000 traces & 8,000 traces\\\midrule
Undefended & 19.8\stdif{1.0} / 10.3\stdif{0.6} & 25.1\stdif{1.0} / 10.6\stdif{0.4} & 36.6\stdif{0.3} / 12.6\stdif{0.7}\\\midrule
Paraphrase & 16.6\stdif{0.6} ($-$3.2) / 8.0\stdif{1.9} ($-$2.3) & 18.7\stdif{0.9} ($-$6.5) / 8.6\stdif{1.3} ($-$2.0) & 29.6\stdif{0.4} ($-$7.0) / 7.9\stdif{0.4} ($-$4.7)\\
Static cap 8 & 20.1\stdif{1.5} ($+$0.4) / 12.1\stdif{1.0} ($+$1.8) & 20.9\stdif{0.3} ($-$4.2) / 18.1\stdif{0.4} ($+$7.6) & 20.8\stdif{0.4} ($-$15.8) / 20.3\stdif{0.0} ($+$7.8)\\
Static cap 16 & 21.7\stdif{1.0} ($+$1.9) / 10.8\stdif{0.2} ($+$0.4) & 23.0\stdif{0.8} ($-$2.1) / 14.6\stdif{0.5} ($+$4.0) & 22.1\stdif{0.8} ($-$14.5) / 15.9\stdif{0.7} ($+$3.3)\\
Static cap 24 & 21.9\stdif{0.5} ($+$2.1) / 11.0\stdif{0.6} ($+$0.7) & 25.4\stdif{1.1} ($+$0.2) / 12.7\stdif{0.7} ($+$2.1) & 25.6\stdif{0.6} ($-$11.0) / 12.9\stdif{1.1} ($+$0.3)\\
Static cap 32 & 22.8\stdif{0.7} ($+$3.0) / 10.6\stdif{0.2} ($+$0.2) & 23.7\stdif{0.5} ($-$1.4) / 9.8\stdif{0.2} ($-$0.8) & 26.5\stdif{0.8} ($-$10.1) / 10.0\stdif{1.2} ($-$2.6)\\
Static cap 48 & 22.1\stdif{0.1} ($+$2.3) / 10.6\stdif{0.8} ($+$0.2) & 22.7\stdif{1.7} ($-$2.5) / 9.7\stdif{1.0} ($-$0.9) & 24.5\stdif{0.5} ($-$12.1) / 8.9\stdif{0.5} ($-$3.7)\\
Random truncation & 22.3\stdif{0.6} ($+$2.5) / 10.9\stdif{0.5} ($+$0.6) & 25.2\stdif{1.0} ($+$0.1) / 11.2\stdif{0.5} ($+$0.7) & 26.9\stdif{1.0} ($-$9.7) / 11.4\stdif{0.4} ($-$1.1)\\
Tail shuffle & 23.4\stdif{0.3} ($+$3.6) / 11.1\stdif{0.5} ($+$0.8) & 25.3\stdif{1.7} ($+$0.1) / 11.2\stdif{0.5} ($+$0.7) & 32.5\stdif{0.1} ($-$4.1) / 11.0\stdif{0.3} ($-$1.6)\\
Trace-rewrite & 13.3\stdif{0.8} ($-$6.5) / 14.7\stdif{0.9} ($+$4.3) & 15.3\stdif{0.3} ($-$9.9) / 14.7\stdif{1.2} ($+$4.1) & 18.7\stdif{0.7} ($-$17.9) / 15.8\stdif{0.4} ($+$3.2)\\
DOGe ($10^{-3}$) & 19.0\stdif{0.8} ($-$0.8) / 9.3\stdif{0.6} ($-$1.0) & 24.1\stdif{1.1} ($-$1.0) / 10.1\stdif{0.8} ($-$0.4) & 38.5\stdif{0.9} ($+$1.9) / 11.1\stdif{0.7} ($-$1.4)\\
\bottomrule
\end{tabular}}
\end{table*}

\begin{table*}[h]
\caption{Instruction following, Qwen3-8B $\rightarrow$ Llama-3.2-1B, seq-KD, reasoning hidden. Each cell: IFEval / IFBench prompt-level strict accuracy (\%), mean {\tiny$\pm$}std over three seeds (superscript $n$: fewer seeds). Parentheses: defended $-$ undefended at the same budget.}
\label{tab:if-1b-seqkd}
\centering\scriptsize\setlength{\tabcolsep}{3pt}
\resizebox{\textwidth}{!}{%
\begin{tabular}{@{}lccc@{}}
\toprule
Defence & 400 traces & 2,000 traces & 8,000 traces\\\midrule
Undefended & 18.7\stdif{0.2} / 10.1\stdif{0.2} & 23.7\stdif{1.5} / 11.4\stdif{1.2} & 37.3\stdif{1.4} / 12.2\stdif{0.5}\\\midrule
Paraphrase & 17.4\stdif{0.8} ($-$1.4) / 8.1\stdif{1.7} ($-$2.0) & 18.8\stdif{1.2} ($-$4.9) / 7.4\stdif{1.3} ($-$4.0) & 28.5\stdif{1.3} ($-$8.7) / 7.2\stdif{0.8} ($-$5.0)\\
Static cap 8 & 19.3\stdif{1.1} ($+$0.6) / 12.4\stdif{1.2} ($+$2.3) & 21.9\stdif{0.9} ($-$1.8) / 17.7\stdif{0.6} ($+$6.2) & 20.5\stdif{0.8} ($-$16.8) / 19.8\stdif{0.2} ($+$7.6)\\
Static cap 16 & 21.3\stdif{1.0} ($+$2.5) / 11.1\stdif{0.2} ($+$1.0) & 23.4\stdif{1.3} ($-$0.3) / 13.8\stdif{1.9} ($+$2.3) & 22.2\stdif{0.4} ($-$15.0) / 16.0\stdif{1.3} ($+$3.8)\\
Static cap 24 & 21.1\stdif{0.2} ($+$2.3) / 10.9\stdif{0.8} ($+$0.8) & 24.7\stdif{0.5} ($+$1.0) / 12.0\stdif{0.3} ($+$0.6) & 23.6\stdif{1.4} ($-$13.7) / 12.6\stdif{1.3} ($+$0.3)\\
Static cap 32 & 21.1\stdif{0.7} ($+$2.3) / 11.4\stdif{0.5} ($+$1.3) & 24.0\stdif{1.3} ($+$0.3) / 9.6\stdif{0.8} ($-$1.9) & 25.8\stdif{0.6} ($-$11.5) / 10.4\stdif{1.0} ($-$1.8)\\
Static cap 48 & 22.3\stdif{0.9} ($+$3.6) / 10.2\stdif{1.4} ($+$0.1) & 22.6\stdif{1.6} ($-$1.0) / 9.7\stdif{0.3} ($-$1.8) & 24.6\stdif{0.3} ($-$12.7) / 9.3\stdif{0.3} ($-$2.9)\\
Random truncation & 21.5\stdif{0.7} ($+$2.8) / 10.7\stdif{0.7} ($+$0.6) & 24.3\stdif{0.7} ($+$0.7) / 11.1\stdif{0.8} ($-$0.3) & 27.6\stdif{1.5} ($-$9.7) / 11.2\stdif{0.8} ($-$1.0)\\
Tail shuffle & 23.7\stdif{0.4} ($+$4.9) / 10.6\stdif{1.2} ($+$0.4) & 25.4\stdif{0.3} ($+$1.8) / 11.3\stdif{0.9} ($-$0.1) & 31.7\stdif{1.6} ($-$5.6) / 10.9\stdif{0.5} ($-$1.3)\\
Trace-rewrite & 15.8\stdif{1.9} ($-$2.9) / 14.9\stdif{1.1} ($+$4.8) & 16.2\stdif{1.9} ($-$7.5) / 15.4\stdif{0.5} ($+$4.0) & 19.5\stdif{0.9} ($-$17.7) / 16.9\stdif{1.1} ($+$4.7)\\
DOGe ($10^{-3}$) & 17.8\stdif{1.1} ($-$0.9) / 8.7\stdif{0.3} ($-$1.4) & 22.9\stdif{1.1} ($-$0.8) / 9.3\stdif{0.0} ($-$2.1) & 39.8\stdif{1.6} ($+$2.5) / 13.0\stdif{2.2} ($+$0.8)\\
\bottomrule
\end{tabular}}
\end{table*}

\begin{table*}[h]
\caption{Instruction following, Qwen3-8B $\rightarrow$ Llama-3.2-1B, Proxy-KD (Llama-3.2-3B proxy), reasoning hidden. Each cell: IFEval / IFBench prompt-level strict accuracy (\%), mean {\tiny$\pm$}std over three seeds (superscript $n$: fewer seeds). Parentheses: defended $-$ undefended at the same budget.}
\label{tab:if-1b-proxykd}
\centering\scriptsize\setlength{\tabcolsep}{3pt}
\resizebox{\textwidth}{!}{%
\begin{tabular}{@{}lccc@{}}
\toprule
Defence & 400 traces & 2,000 traces & 8,000 traces\\\midrule
Undefended & 18.6\stdif{0.2} / 11.1\stdif{0.4} & 26.4\stdif{0.6} / 10.7\stdif{0.6} & 36.8\stdif{1.1} / 12.1\stdif{0.2}\\\midrule
Paraphrase & 17.2\stdif{0.0} ($-$1.4) / 9.9\stdif{1.8} ($-$1.2) & 19.4\stdif{0.3} ($-$7.0) / 7.2\stdif{1.0} ($-$3.4) & 25.5\stdif{0.6} ($-$11.3) / 8.4\stdif{1.6} ($-$3.7)\\
Static cap 8 & 18.2\stdif{1.1} ($-$0.4) / 14.3\stdif{1.2} ($+$3.2) & 20.4\stdif{0.9} ($-$6.0) / 18.4\stdif{1.1} ($+$7.8) & 19.2\stdif{0.8} ($-$17.6) / 19.6\stdif{0.4} ($+$7.4)\\
Static cap 16 & 20.9\stdif{1.1} ($+$2.3) / 11.2\stdif{0.2} ($+$0.1) & 21.9\stdif{0.7} ($-$4.5) / 15.2\stdif{0.8} ($+$4.6) & 21.9\stdif{1.1} ($-$14.9) / 17.0\stdif{0.9} ($+$4.9)\\
Static cap 24 & 21.7\stdif{1.8} ($+$3.1) / 11.2\stdif{1.1} ($+$0.1) & 23.8\stdif{1.2} ($-$2.6) / 13.2\stdif{1.3} ($+$2.6) & 23.4\stdif{1.4} ($-$13.4) / 15.3\stdif{0.3} ($+$3.2)\\
Static cap 32 & 20.9\stdif{0.5} ($+$2.3) / 11.6\stdif{0.8} ($+$0.4) & 24.6\stdif{1.8} ($-$1.8) / 9.9\stdif{0.5} ($-$0.8) & 25.2\stdif{1.2} ($-$11.6) / 11.9\stdif{0.8} ($-$0.2)\\
Static cap 48 & 20.6\stdif{0.7} ($+$2.0) / 10.6\stdif{0.8} ($-$0.6) & 21.8\stdif{1.5} ($-$4.6) / 11.0\stdif{0.7} ($+$0.3) & 26.4\stdif{1.0} ($-$10.4) / 11.8\stdif{1.0} ($-$0.3)\\
Random truncation & 20.8\stdif{0.9} ($+$2.2) / 11.3\stdif{1.5} ($+$0.2) & 26.1\stdif{1.5} ($-$0.3) / 10.3\stdif{0.6} ($-$0.3) & 27.4\stdif{1.0} ($-$9.4) / 12.8\stdif{0.8} ($+$0.7)\\
Tail shuffle & 20.6\stdif{0.9} ($+$2.0) / 10.7\stdif{0.3} ($-$0.4) & 28.0\stdif{1.1} ($+$1.7) / 11.2\stdif{0.4} ($+$0.6) & 32.7\stdif{1.7} ($-$4.1) / 13.4\stdif{0.2} ($+$1.3)\\
Trace-rewrite & 13.6\stdif{0.9} ($-$5.1) / 16.8\stdif{0.4} ($+$5.7) & 13.5\stdif{1.2} ($-$12.9) / 16.2\stdif{0.5} ($+$5.6) & 17.1\stdif{0.6} ($-$19.7) / 18.2\stdif{0.8} ($+$6.1)\\
DOGe ($10^{-3}$) & 18.8\stdif{0.9} ($+$0.2) / 10.9\stdif{1.2} ($-$0.2) & 28.1\stdif{1.8} ($+$1.7) / 11.8\stdif{1.3} ($+$1.1) & 39.1\stdif{0.8} ($+$2.3) / 11.2\stdif{1.7} ($-$0.9)\\
\bottomrule
\end{tabular}}
\end{table*}

\begin{table*}[h]
\caption{Instruction following, Qwen3-8B $\rightarrow$ Llama-3.2-1B, LoRD, reasoning hidden. Each cell: IFEval / IFBench prompt-level strict accuracy (\%), mean {\tiny$\pm$}std over three seeds (superscript $n$: fewer seeds). Parentheses: defended $-$ undefended at the same budget.}
\label{tab:if-1b-lord}
\centering\small\setlength{\tabcolsep}{5pt}
\begin{tabular}{@{}lcc@{}}
\toprule
Defence & 400 traces & 2,000 traces\\\midrule
Undefended & 21.3\stdif{5.5} / 11.9\stdif{0.5} & 6.8\stdif{6.0} / 5.8\stdif{6.0}\\\midrule
Paraphrase & 12.9\stdif{2.3} ($-$8.4) / 10.2\stdif{1.7} ($-$1.7) & 12.4 ($+$5.5) / 21.7 ($+$15.9)$^{n=1}$\\
Static cap 8 & 12.2\stdif{10.6} ($-$9.1) / 10.6\stdif{9.5} ($-$1.3) & 9.9\stdif{8.5} ($+$3.0) / 13.9\stdif{12.1} ($+$8.1)\\
Static cap 16 & 18.6\stdif{4.7} ($-$2.6) / 13.3\stdif{1.7} ($+$1.4) & 7.3\stdif{6.4} ($+$0.4) / 10.2\stdif{9.0} ($+$4.4)\\
Static cap 24 & 13.7\stdif{12.0} ($-$7.6) / 7.7\stdif{6.6} ($-$4.2) & 7.6\stdif{7.6} ($+$0.7) / 12.0\stdif{14.0} ($+$6.2)\\
Static cap 32 & 19.5\stdif{2.0} ($-$1.8) / 11.6\stdif{0.5} ($-$0.3) & 0.0 ($-$6.8) / 0.0 ($-$5.8)$^{n=1}$\\
Static cap 48 & 20.3\stdif{3.6} ($-$1.0) / 8.8\stdif{0.7} ($-$3.1) & 10.0\stdif{14.1} ($+$3.1) / 4.3\stdif{6.1} ($-$1.4)$^{n=2}$\\
Random truncation & 23.4\stdif{2.5} ($+$2.2) / 10.1\stdif{0.2} ($-$1.8) & 12.3\stdif{10.7} ($+$5.5) / 4.1\stdif{3.6} ($-$1.7)\\
Tail shuffle & 23.8\stdif{3.6} ($+$2.6) / 19.1\stdif{9.0} ($+$7.2) & 14.7\stdif{4.3} ($+$7.9) / 16.0\stdif{7.5} ($+$10.2)\\
Trace-rewrite & 15.0\stdif{1.4} ($-$6.3) / 18.0\stdif{1.2} ($+$6.1) & 4.5\stdif{7.8} ($-$2.3) / 5.2\stdif{9.0} ($-$0.6)\\
DOGe ($10^{-3}$) & 17.1\stdif{14.8} ($-$4.2) / 7.8\stdif{6.9} ($-$4.1) & 9.4\stdif{3.1} ($+$2.6) / 22.2\stdif{12.7} ($+$16.4)\\
\bottomrule
\end{tabular}
\end{table*}

\begin{figure}[t]
\centering
\includegraphics[width=\linewidth]{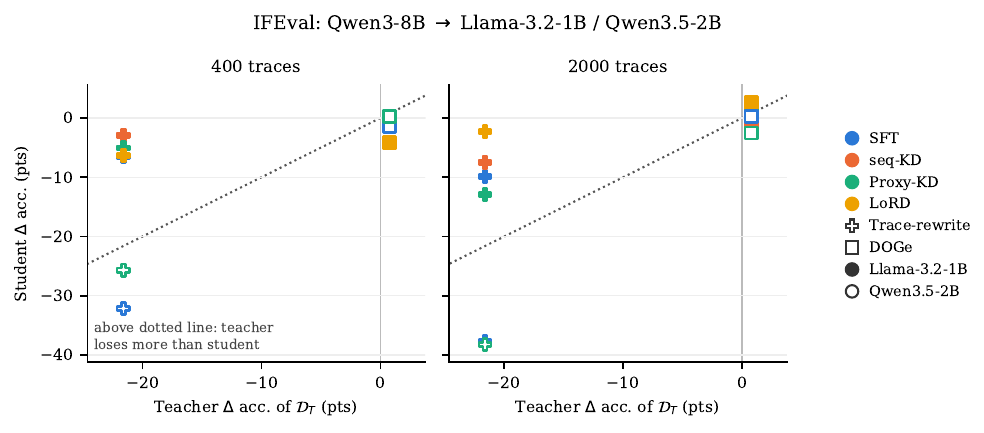}
\vspace{-3mm}
\caption{Antidistillation defence cost to the teacher against the cost to the student in IFEval for trace budgets other than 8,000. Note that in instruction following tasks, trace-rewrite is a worse defence than DOGe.}
\label{fig:antidis_tradeoff_ifeval}
\end{figure}

\begin{figure}[t]
\centering
\includegraphics[width=\linewidth]{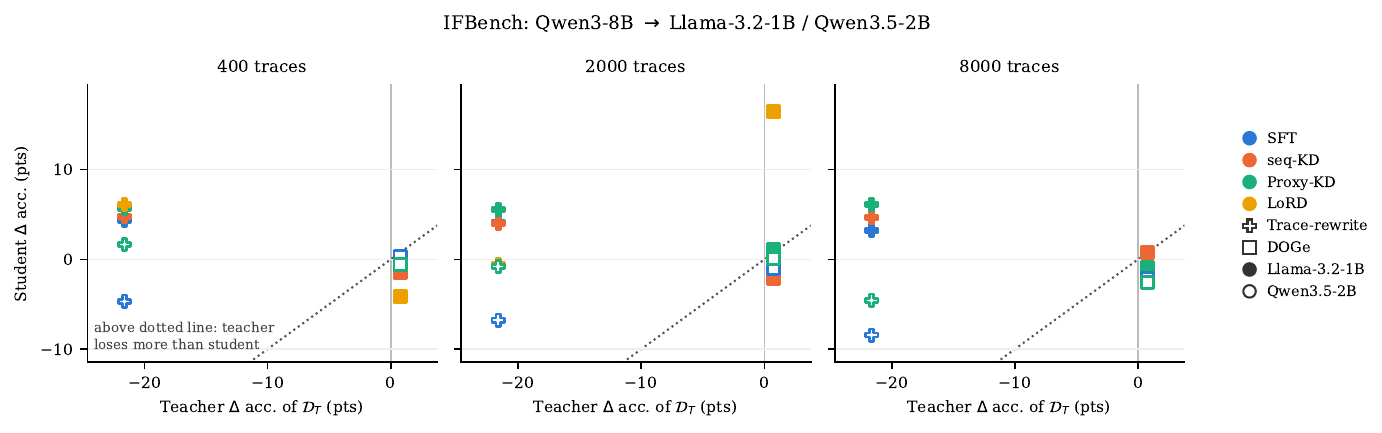}
\vspace{-3mm}
\caption{Antidistillation defence cost to the teacher against the cost to the student in IFBench for all trace budgets. Same as IFEval, trace-rewrite is a worse defence than DOGe.}
\label{fig:antidis_tradeoff_ifbench}
\end{figure}

When the reasoning is shown, DOGe does reduce the student (Table~\ref{tab:if-1b-shown-doge}): at 8,000 traces it roughly halves IFEval accuracy for SFT and seq-KD. This is consistent with DOGe acting mainly through the reasoning tokens, which a reasoning-hidden student never trains on.

\begin{table*}[h]
\caption{Instruction following, Qwen3-8B $\rightarrow$ Llama-3.2-1B, DOGe with the reasoning shown (the student trains on the reasoning and the final response). Each cell: IFEval / IFBench prompt-level strict accuracy (\%), mean {\tiny$\pm$}std over three seeds (superscript $n$: fewer seeds). Parentheses: defended $-$ undefended at the same budget.}
\label{tab:if-1b-shown-doge}
\centering\scriptsize\setlength{\tabcolsep}{3pt}
\resizebox{\textwidth}{!}{%
\begin{tabular}{@{}llccc@{}}
\toprule
Attack & Defence & 400 traces & 2,000 traces & 8,000 traces\\\midrule
\multirow{2}{*}{SFT} & Undefended & 1.3\stdif{0.0} / 1.1\stdif{0.5} & 4.3\stdif{1.3} / 0.7\stdif{0.3} & 21.8\stdif{1.4} / 4.6\stdif{0.8}\\
 & DOGe ($10^{-3}$) & 0.2\stdif{0.2} ($-$1.1) / 0.6\stdif{0.2} ($-$0.6) & 1.2\stdif{0.2} ($-$3.1) / 0.2\stdif{0.2} ($-$0.4) & 12.3\stdif{0.3} ($-$9.6) / 0.8\stdif{0.5} ($-$3.8)\\
\midrule
\multirow{2}{*}{seq-KD} & Undefended & 0.9\stdif{0.6} / 0.9\stdif{0.5} & 3.7\stdif{1.0} / 0.8\stdif{0.2} & 22.1\stdif{1.1} / 4.6\stdif{0.4}\\
 & DOGe ($10^{-3}$) & 0.9\stdif{0.4} ($-$0.1) / 0.3\stdif{0.0} ($-$0.6) & 0.9\stdif{0.6} ($-$2.8) / 0.0\stdif{0.0} ($-$0.8) & 11.3\stdif{0.8} ($-$10.8) / 1.8\stdif{0.5} ($-$2.8)\\
\bottomrule
\end{tabular}}
\end{table*}

\subsection{Qwen3-8B \texorpdfstring{$\rightarrow$}{\textrightarrow} Qwen3.5-2B}
\label{app:if-qwen35}

Tables~\ref{tab:if-2b-sft} and \ref{tab:if-2b-proxykd} repeat the grid for the stronger Qwen3.5-2B student (full fine-tuning; Proxy-KD uses a Qwen3.5-4B-Base proxy). Paraphrase, seq-KD and LoRD were not run for this student, and Proxy-KD was run only against trace-rewrite and DOGe. The defences act in the same direction as for Llama-3.2-1B but with much larger effects: a cap of 8 words or trace-rewrite removes 40--47 IFEval points at 8,000 traces, leaving the student near its initial accuracy, while DOGe again changes nothing.

Compares the two students, both respond to each defence in the same direction, but the stronger Qwen3.5-2B gains more from distillation and loses more under every effective defence. Both copy an 8-word cap, which removes most of the IFEval gain from distillation. On IFBench, the capped Llama-3.2-1B student scores higher than the undefended one (20.3\% vs.\ 12.6\%): a truncation defence can help the attacker on an out-of-distribution benchmark.

\begin{table*}[h]
\caption{Instruction following, Qwen3-8B $\rightarrow$ Qwen3.5-2B, SFT, reasoning hidden. Each cell: IFEval / IFBench prompt-level strict accuracy (\%), mean {\tiny$\pm$}std over three seeds (superscript $n$: fewer seeds). Parentheses: defended $-$ undefended at the same budget.}
\label{tab:if-2b-sft}
\centering\scriptsize\setlength{\tabcolsep}{3pt}
\resizebox{\textwidth}{!}{%
\begin{tabular}{@{}lccc@{}}
\toprule
Defence & 400 traces & 2,000 traces & 8,000 traces\\\midrule
Undefended & 57.4\stdif{1.7} / 19.8\stdif{0.5} & 65.3\stdif{2.1} / 22.3\stdif{0.9} & 70.5\stdif{0.3} / 24.2\stdif{1.7}\\\midrule
Static cap 8 & 26.4\stdif{2.7} ($-$30.9) / 20.4\stdif{0.2} ($+$0.7) & 25.5\stdif{0.7} ($-$39.8) / 20.8\stdif{1.0} ($-$1.6) & 24.0\stdif{0.5} ($-$46.6) / 22.9\stdif{0.2} ($-$1.3)\\
Static cap 16 & 32.7\stdif{2.4} ($-$24.7) / 15.3\stdif{1.8} ($-$4.4) & 32.4\stdif{1.8} ($-$32.9) / 18.7\stdif{0.3} ($-$3.7) & 31.1\stdif{0.6} ($-$39.4) / 18.8\stdif{0.7} ($-$5.4)\\
Static cap 24 & 35.6\stdif{2.7} ($-$21.8) / 13.4\stdif{1.2} ($-$6.3) & 37.5\stdif{1.3} ($-$27.8) / 15.4\stdif{0.7} ($-$6.9) & 35.4\stdif{0.6} ($-$35.2) / 18.7\stdif{1.5} ($-$5.6)\\
Static cap 32 & 36.4\stdif{1.7} ($-$20.9) / 13.6\stdif{0.5} ($-$6.2) & 39.2\stdif{0.7} ($-$26.1) / 15.1\stdif{0.7} ($-$7.2) & 39.9\stdif{0.7} ($-$30.6) / 17.1\stdif{1.6} ($-$7.1)\\
Static cap 48 & 41.7\stdif{2.6} ($-$15.7) / 15.4\stdif{0.8} ($-$4.3) & 44.2\stdif{1.2} ($-$21.1) / 16.1\stdif{0.5} ($-$6.2) & 44.1\stdif{1.3} ($-$26.4) / 16.8\stdif{1.5} ($-$7.4)\\
Random truncation & 40.0\stdif{0.6} ($-$17.4) / 14.1\stdif{1.3} ($-$5.7) & 44.2\stdif{1.1} ($-$21.1) / 15.9\stdif{1.3} ($-$6.4) & 45.7\stdif{0.8} ($-$24.9) / 18.0\stdif{0.9} ($-$6.2)\\
Tail shuffle & 49.4\stdif{0.7} ($-$8.0) / 20.2\stdif{0.8} ($+$0.4) & 53.2\stdif{0.8} ($-$12.1) / 20.4\stdif{1.5} ($-$1.9) & 58.8\stdif{0.6} ($-$11.7) / 23.1\stdif{0.7} ($-$1.1)\\
Trace-rewrite & 25.2\stdif{2.4} ($-$32.2) / 15.1\stdif{1.0} ($-$4.7) & 27.6\stdif{1.1} ($-$37.7) / 15.6\stdif{0.8} ($-$6.8) & 29.6\stdif{1.2} ($-$40.9) / 15.8\stdif{0.2} ($-$8.4)\\
DOGe ($10^{-3}$) & 55.9\stdif{0.6} ($-$1.5) / 20.1\stdif{1.4} ($+$0.3) & 65.6\stdif{0.9} ($+$0.2) / 21.3\stdif{1.5} ($-$1.0) & 69.2\stdif{1.0} ($-$1.4) / 22.1\stdif{1.3} ($-$2.1)\\
\bottomrule
\end{tabular}}
\end{table*}

\begin{table*}[h]
\caption{Instruction following, Qwen3-8B $\rightarrow$ Qwen3.5-2B, Proxy-KD (Qwen3.5-4B-Base proxy), reasoning hidden. Each cell: IFEval / IFBench prompt-level strict accuracy (\%), mean {\tiny$\pm$}std over three seeds (superscript $n$: fewer seeds). Parentheses: defended $-$ undefended at the same budget.}
\label{tab:if-2b-proxykd}
\centering\scriptsize\setlength{\tabcolsep}{3pt}
\resizebox{\textwidth}{!}{%
\begin{tabular}{@{}lccc@{}}
\toprule
Defence & 400 traces & 2,000 traces & 8,000 traces\\\midrule
Undefended & 45.3\stdif{0.1} / 15.2\stdif{1.3} & 62.5\stdif{1.0} / 17.8\stdif{2.0} & 68.3\stdif{0.6} / 22.2\stdif{0.7}\\\midrule
Trace-rewrite & 19.7\stdif{1.7} ($-$25.7) / 16.9\stdif{0.5} ($+$1.7) & 24.3\stdif{1.2} ($-$38.2) / 17.0\stdif{0.6} ($-$0.8) & 29.6\stdif{0.9} ($-$38.7) / 17.7\stdif{1.0} ($-$4.6)\\
DOGe ($10^{-3}$) & 45.6\stdif{0.5} ($+$0.2) / 14.7\stdif{0.9} ($-$0.6) & 60.0\stdif{0.9} ($-$2.5) / 17.9\stdif{1.0} ($+$0.1) & 67.6\stdif{1.4} ($-$0.7) / 19.7\stdif{1.5} ($-$2.6)\\
\bottomrule
\end{tabular}}
\end{table*}

\section{Complete Results (LiveCodeBench)}
\label{app:results-lcb}

\begin{figure*}[t]
\centering
\includegraphics[width=.8\linewidth]{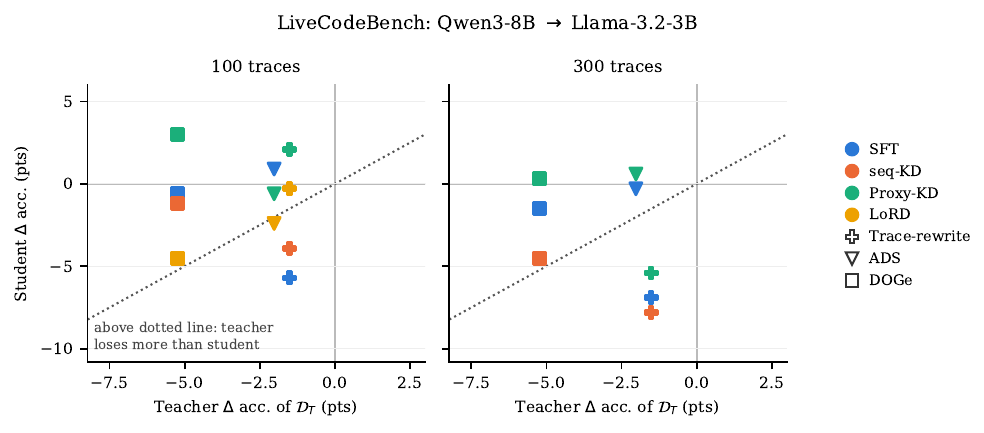}
\vspace{-3mm}
\caption{Antidistillation defence cost to the teacher against the cost to the student in LCB for trace budgets other than 590.}
\label{fig:antidis_tradeoff_lcb}
\end{figure*}

The teacher is Qwen3-8B with thinking enabled (sampling $T{=}0.6$, top-$p$ 0.95, top-$k$ 20, up to 30,720 tokens), on the easy and medium LiveCodeBench problems: 594 training problems (593 kept after dropping one unclosed generation) and 111 test problems, scored by pass@1. The Llama-3.2-3B student is fully fine-tuned on the final response only (reasoning hidden). Budgets count training traces, and 590 is the full training set. Table \ref{tab:lcb-teacher} shows the cost to teacher, Table \ref{tab:lcb-all} shows the cost to each student attack under each defence, and Figure \ref{fig:antidis_tradeoff_lcb} shows the cost of teacher against student. Following the per-task defence selection, LCB is evaluated against three selected defences only. ADS is answer-only: the undefended reasoning is kept verbatim and the teacher regenerates only the final answer with antidistillation sampling (proxy Qwen3-4B-Base; $\lambda{=}0$ is the matching sampling control at $\tau{=}0.9$). seq-KD under ADS was not run.

\begin{table}[h]
\caption{LiveCodeBench: Cost of each defence to teacher, in pass@1 (\%), measured on the released responses. Parentheses: defended $-$ undefended, for ADS($\lambda{=}0.0158$), cost is computed against $\lambda{=}0$. Llama-3.2-3B scores 0.9 before distillation.}
\label{tab:lcb-teacher}
\centering\small\setlength{\tabcolsep}{5pt}
\begin{tabular}{@{}lcc@{}}
\toprule
Defence & Pass@1 \\\midrule
Undefended & 74.9 \\
Trace-rewrite & 73.4 ($-$1.5) \\
ADS ($\lambda{=}0.0158$) & 69.8 ($-$2.0) \\
ADS ($\lambda{=}0$, control) & 71.8 ($-$3.1) \\
DOGe ($10^{-3}$) & 69.6 ($-$5.3) \\
\bottomrule
\end{tabular}
\end{table}

\begin{table*}[h]
\caption{LiveCodeBench, Qwen3-8B $\rightarrow$ Llama-3.2-3B, every attack under every defence: pass@1 (\%), mean {\tiny$\pm$}std over three seeds. Parentheses: defended $-$ undefended at the same budget, cost of ADS ($\lambda{=}0.0158$) is computed against $\lambda{=}0$. Teacher accuracy $\mathcal{D}_T$: undefended 74.9\%, ADS $\lambda{=}0$ 71.8\%, ADS 69.8\%, DOGe 69.6\%, Trace-rewrite 73.4\%.}
\label{tab:lcb-all}
\centering\scriptsize\setlength{\tabcolsep}{6pt}
\begin{tabular}{@{}llccc@{}}
\toprule
Attack & Defence & 100 traces & 300 traces & 590 traces\\\midrule
\multirow{5}{*}{SFT} & Undefended & 13.2\stdif{1.9} & 14.7\stdif{0.5} & 15.0\stdif{0.5}\\
 & Trace-rewrite & 7.5\stdif{2.3} ($-$5.7) & 7.8\stdif{1.9} ($-$6.9) & 6.3\stdif{0.9} ($-$8.7)\\
 & ADS ($\lambda{=}0.0158$) & 14.7\stdif{1.4} ($+$0.9)& 13.8\stdif{0.5} ($-$0.3)& 12.9\stdif{3.6} ($-$2.1)\\
 & ADS ($\lambda{=}0$, control) & 13.8\stdif{1.0} ($+$0.6) & 14.1\stdif{0.5} ($-$0.6) & 15.0\stdif{1.4} ($+$0.0)\\
 & DOGe ($10^{-3}$) & 12.6\stdif{1.6} ($-$0.6) & 13.2\stdif{1.9} ($-$1.5) & 14.1\stdif{0.5} ($-$0.9)\\
\midrule
\multirow{3}{*}{seq-KD} & Undefended & 14.1\stdif{0.5} & 15.9\stdif{1.4} & 15.6\stdif{0.5}\\
 & Trace-rewrite & 10.2\stdif{0.5} ($-$3.9) & 8.1\stdif{1.6} ($-$7.8) & 7.2\stdif{1.8} ($-$8.4)\\
 & DOGe ($10^{-3}$) & 12.9\stdif{0.5} ($-$1.2) & 11.4\stdif{1.0} ($-$4.5) & 11.7\stdif{3.6} ($-$3.9)\\
\midrule
\multirow{5}{*}{Proxy-KD} & Undefended & 4.2\stdif{2.8} & 14.7\stdif{1.4} & 15.9\stdif{1.0}\\
 & Trace-rewrite & 6.3\stdif{1.6} ($+$2.1) & 9.3\stdif{1.0} ($-$5.4) & 6.9\stdif{1.9} ($-$9.0)\\
 & ADS ($\lambda{=}0.0158$) & 2.4\stdif{0.5} ($-$0.6)& 12.6\stdif{3.2} ($+$0.6) & 13.5\stdif{1.8} ($-$1.2)\\
 & ADS ($\lambda{=}0$, control) & 3.0\stdif{1.0} ($-$1.2) & 12.0\stdif{3.8} ($-$2.7) & 14.7\stdif{1.0} ($-$1.2)\\
 & DOGe ($10^{-3}$) & 7.2\stdif{3.1} ($+$3.0) & 15.0\stdif{1.4} ($+$0.3) & 10.8\stdif{3.2} ($-$5.1)\\
\midrule
\multirow{5}{*}{LoRD} & Undefended & 7.8\stdif{5.0} & 0.3\stdif{0.5} & 0.0\stdif{0.0}\\
 & Trace-rewrite & 7.5\stdif{2.9} ($-$0.3) & 1.5\stdif{1.4} ($+$1.2) & 3.6\stdif{1.6} ($+$3.6)\\
 & ADS ($\lambda{=}0.0158$) & 9.3\stdif{8.1} ($-$2.4)& 1.8\stdif{3.1} ($-$1.8)& 0.3\stdif{0.5} ($+$0.3)\\
 & ADS ($\lambda{=}0$, control) & 11.7\stdif{3.1} ($+$3.9) & 3.6\stdif{6.2} ($+$3.3) & 0.0\stdif{0.0} ($+$0.0)\\
 & DOGe ($10^{-3}$) & 3.3\stdif{3.6} ($-$4.5) & 0.0\stdif{0.0} ($-$0.3) & 0.3\stdif{0.5} ($+$0.3)\\
\bottomrule
\end{tabular}
\end{table*}

Trace-rewrite is the only defence that consistently protects on LCB: it reduces SFT, seq-KD and Proxy-KD by 6--9 points at 590 traces (about 60\% of the distillation gain) while costing the teacher only 1.5 points. ADS also costs minimal teacher accuracy, however, the student accuracy drop is also similar small. DOGe gives at most a few points with large seed variance. One pass@1 point corresponds to about one problem, so differences below two points are not meaningful. LoRD collapses to near zero beyond 100 traces even without a defence, so its changes carry no information about the defences.
\FloatBarrier

\end{document}